\documentclass[prd,aps,twocolumn,a4paper,showkeys,nofootinbib,longbibliography,superscriptaddress]{revtex4-1}

\usepackage{graphicx,psfrag}
\usepackage{mathrsfs}
\usepackage{amsmath,amsfonts,amssymb}
\usepackage{multirow}
\usepackage{comment}
\usepackage{hyperref}
\usepackage{enumitem}
\usepackage{tcolorbox}
\usepackage{xspace}

\newcommand{\be}{\begin{equation}}
\newcommand{\ee}{\end{equation}}
\newcommand{\bea}{\begin{eqnarray}}
\newcommand{\eea}{\end{eqnarray}}

\def\non{\nonumber}

\def\Msun{{\rm M_{\odot}}}
\def\Mo{\Msun}

\def\GMc2{{\rm G M_{\odot} c^{-2}}}

\def\i{{\rm i}}

\usepackage{pifont}

\usepackage{color}
\definecolor{cyan}{rgb}{0,0.9,0.9}
\definecolor{orange}{rgb}{0.9,0.5,0}
\definecolor{magenta}{rgb}{1,0,1}
\definecolor{purple}{rgb}{0.8,0.4,0.8}
\definecolor{gray}{rgb}{0.8242,0.8242,0.8242}
\definecolor{light-gray}{gray}{0.95}

\definecolor{teal}{rgb}{0,0.5,0.5}

\newcommand{\affiltpi}{Theoretisch-Physikalisches Institut, Friedrich-Schiller-Universit{\"a}t Jena, 07743, Jena, Germany}
\newcommand{\affilmpiastro}{Max-Planck-Institut f{\"u}r Astronomie, K{\"o}nigstuhl 17, 69117 Heidelberg, Germany}
\newcommand{\igc}{Institute for Gravitation and the Cosmos, The Pennsylvania State University, University Park, PA 16802, USA}
\newcommand{\psuphys}{Department of Physics, The Pennsylvania State University, University Park, PA 16802, USA}
\newcommand{\psuastro}{Department of Astronomy \& Astrophysics, The Pennsylvania State University, University Park, PA 16802, USA}
\newcommand{\unitn}{Dipartimento di Fisica, Università di Trento, via Sommarive 14, 38123 Trento, Italy}
\newcommand{\tifpa}{INFN-TIFPA, Trento Institute for Fundamental Physics and Applications, via Sommarive 14, 38123 Trento, Italy}
\newcommand{\athenak}{\texttt{AthenaK}\xspace}
\newcommand{\athenapp}{\texttt{Athena++}\xspace}
\newcommand{\elliptica}{\texttt{Elliptica}\xspace}
\newcommand{\kokkos}{\texttt{Kokkos}\xspace}
\newcommand{\nurates}{\texttt{bns\_nurates}\xspace}

\newcommand{\dataavailability}[1]{
  \section*{Data Availability}
  #1
}

\begin{document}
\title{Hyper-Accreting Neutrino-Cooled Disk in the Aftermath of a Black-hole--Neutron-star Merger}

\author{Oliver \surname{Steppohn}}
\email{oliver.steppohn@uni-jena.de}
\affiliation{\affiltpi}

\author{Sebastiano \surname{Bernuzzi}}
\affiliation{\affiltpi}

\author{Maximilian \surname{Jacobi}}
\affiliation{\affiltpi}

\author{Luis Felipe Longo Micchi}
\affiliation{\affiltpi}

\author{Maitraya K Bhattacharyya}
\affiliation{\affilmpiastro}

\author{Yi Qiu}
\affiliation{\igc}
\affiliation{\psuphys}

\author{Ruocheng Zhai}
\affiliation{\igc}
\affiliation{\psuastro}

\author{David \surname{Radice}}
\affiliation{\igc}
\affiliation{\psuphys}
\affiliation{\psuastro}

\author{Albino \surname{Perego}}
\affiliation{\unitn}
\affiliation{\tifpa}

\date{\today}

\begin{abstract}
We perform three-dimensional numerical-relativity neutrino-radiation magnetohydrodynamics simulations of black-hole neutron-star mergers, covering the final orbits and up to a hundred milliseconds after merger. The simulations employ a gray two-moment neutrino transport scheme with neutrino number evolution, updated weak interaction rates, and a mesh-refinement criterion that uniformly resolves the accretion disk down to $120\,\mathrm{m}$.
The remnant disk is geometrically thick and hyperaccreting at a rate decreasing from $10$ to $0.1\,M_\odot/\mathrm{s}$ and is characterized by approximately constant specific angular momentum ${\sim}\,8\times10^{16}~\mathrm{cm}^2/\mathrm{s}$.
Its evolution is neutrino-cooling dominated, resulting in a neutron-rich state with electron fraction ${\approx}\,0.1$ and temperatures of a few MeV; a transition to an advective regime is expected beyond the simulated timescales.
At the highest resolution, we resolve MRI turbulence across a significant fraction of the disk and observe amplification of the toroidal magnetic field. The poloidal component however progressively dissipates, and we find no evidence of sustained magnetic buoyancy. Angular momentum transport is dominated by Reynolds rather than Maxwell stresses; the dimensionless horizon magnetic flux thus increases primarily due to the declining accretion rate. A magnetically arrested disk is unlikely to form within the disk lifetime (of order one second), precluding efficient black-hole rotational energy extraction through the Blandford--Znajek mechanism.
\end{abstract}

\maketitle

\section{Introduction}
\label{sec:intro}

The detections of gravitational waves (GWs) from GW200105,
GW200115~\cite{LIGOScientific:2021qlt}, and of GW230529~\cite{LIGOScientific:2024elc}, have established
black-hole--neutron-star (BHNS) mergers as a source of GWs. If the neutron star (NS) is tidally disrupted outside the innermost
stable circular orbit (ISCO) of the black hole (BH), part of its matter stays outside the remnant
BH and forms an accretion disk, a tidal tail and unbound dynamical ejecta~\cite{Lattimer:1974slx,Shibata:2011jka,Foucart:2012nc,Foucart:2018rjc,Foucart:2020ats,Kyutoku:2021icp}.
This makes BHNS mergers promising sources of electromagnetic (EM) counterparts, similar to the observation
of the binary-neutron-star (BNS) merger GW170817~\cite{LIGOScientific:2017vwq,LIGOScientific:2017ync,LIGOScientific:2017zic}.
Two main counterparts are
expected: a kilonova, powered by the radioactive decay of $r$-process nuclei in the ejecta~\cite{Li:1998bw,Metzger:2010sy,Tanaka:2013ana,Kawaguchi:2016ana,Barnes:2016umi,Metzger:2019zeh,Siegel:2019mlp},
and a short gamma-ray burst (GRB), powered by a relativistic jet~\cite{Paczynski:1986px,Eichler:1989ve,Narayan:1992iy,Berger:2013jza,Fong:2015oha}.
The long-duration
GRB~211211A, which was followed by a kilonova, suggests that compact-binary mergers can also produce
GRBs with long prompt emission~\cite{Rastinejad:2022zbg,Troja:2022yya,Gottlieb:2023sja}.

In the tidal-disruption regime, the remnant BH+disk is the central engine of both EM counterparts. Firstly, its
secular outflows can eject as much mass as, or more than, the dynamical ejecta~\cite{Fernandez:2013tya,Fernandez:2014bra,Fernandez:2016sbf,Siegel:2017nub,Fernandez:2018kax,Christie:2019lim,Siegel:2022upa}.
Secondly, its accretion rate and magnetic flux determine whether a relativistic jet can be powered~\cite{Gottlieb:2023est,Gottlieb:2023sja}.
Initially, such disks are neutrino-cooled hyperaccreting flows
(usually referred to as Neutrino-Dominated Accretion Flows, NDAFs) that become neutron-rich through electron degeneracy~\cite{Lee:2005se,Chen:2006rra}.
Both neutrino cooling and absorption therefore control the composition, i.e. the electron fraction, of the outflows, the kilonova color,
and how much mass is unbound~\cite{Fernandez:2013tya,Siegel:2017jug,Just:2021cls}.

Numerical-relativity simulations of BHNS mergers have studied the dynamical ejecta and the early disk
evolution with increasingly realistic microphysics~\cite{Deaton:2013sla,Foucart:2014nda,Foucart:2015vpa,Kyutoku:2017voj,Foucart:2021ikp}.
The long-term evolution of the disk, however, has mostly been followed in separate disk simulations.
These start from equilibrium tori and model angular-momentum transport either with an $\alpha$-viscosity~\cite{Fernandez:2013tya,Fujibayashi:2020qda}
or with general-relativistic magnetohydrodynamics (GRMHD) from a  superposed initial magnetic field~\cite{Siegel:2017nub,Siegel:2017jug,Fernandez:2018kax,Christie:2019lim,Miller:2019dpt}.

In most of these studies neutrinos are treated approximately. Many disk simulations, and
almost all magnetized BHNS merger simulations that include neutrinos use leakage schemes~\cite{Galeazzi:2013mia,Perego:2015agy,Siegel:2017jug,Fernandez:2018kax,Most:2021ytn,Hayashi:2021oxy,Hayashi:2022cdq}.
Leakage estimates local cooling rates from an optical depth, but it cannot transport neutrinos between
regions of the disk, and it treats reabsorption only approximately. Yet reabsorption sets the electron
fraction of the remnant disk and of its secular outflows~\cite{Perego:2014fma,Foucart:2015vpa,Miller:2019dpt,Radice:2021jtw}.
Moment-based and Monte Carlo transport schemes avoid these limitations~\cite{Foucart:2015vpa,Foucart:2016rxm,Foucart:2017mbt,Miller:2019gig,Radice:2021jtw},
but they have so far been combined with magnetized BHNS mergers only in a few cases~\cite{Curtis:2022hjy,Gottlieb:2023vuf}.
In addition,
the set of weak interactions included is often limited. Weak-magnetism corrections to the
charged-current rates, nucleon-nucleon bremsstrahlung, and neutrino-number evolution have not been
included consistently, although they shift the neutrino luminosities, mean energies and the
equilibrium composition~\cite{Hannestad:1997gc,Horowitz:2001xf,Roberts:2016mwj,Foucart:2016rxm,Just:2021cls,Chiesa:2024lnu}.

Besides the neutrino treatment, magnetic fields are a necessary component for a variety of expected
physical processes occurring over longer timescales, such as the production of relativistic jets. Early
GRMHD simulations of BHNS mergers showed that a seed poloidal field extending outside the NS can thread the remnant
BH and launch a Poynting-flux dominated, jet-like outflow through the Blandford--Znajek (BZ) mechanism~\cite{Blandford:1977ds,Tchekhovskoy:2010a,Etienne:2012te,Paschalidis:2014qra,Kiuchi:2015qua,Ruiz:2018wah,Ruiz:2020elr}.
Efficient BZ power is commonly associated with a magnetically arrested disk (MAD),
in which the dimensionless magnetic flux on the horizon saturates~\cite{Narayan:2003by,Tchekhovskoy:2011a}.
Long-term GRMHD simulations of BHNS mergers using
a leakage-based microphysical treatment suggest that the poloidal flux needed for a jet may be generated by a
combination of the
magnetorotational instability (MRI)~\cite{Balbus:1991a} and turbulent dynamo processes~\cite{Hayashi:2021oxy,Hayashi:2022cdq,Most:2021ytn,Izquierdo:2024rbb,Izquierdo:2025tir}.
Large-scale jet
simulations of magnetized equilibrium tori suggest that BHNS remnants might produce long-duration GRBs once the disk
becomes MAD late in its evolution~\cite{Gottlieb:2023est,Gottlieb:2023sja}.

Among the open questions, it remains unclear if and how toroidal field generated by the MRI further develops into large-scale poloidal flux via
dynamos or magnetic buoyancy through the Parker instability~\cite{Parker:1966,Newcomb:1961}.
A large-scale poloidal flux is an essential ingredient to reach a MAD state and sufficiently strong horizon fluxes  must be reached before the disk is depleted.
Furthermore, the extraction of rotational energy from the black hole has not yet been conclusively demonstrated in ab-initio simulations.

In this work, we present three-dimensional numerical-relativity neutrino-radiation GRMHD simulations of a BHNS
merger in which the NS is tidally disrupted. We follow the binary from the last orbits to
${\sim}100\,\mathrm{ms}$ post-merger. Compared with earlier studies we improve on three points.
(i) We use a gray two-moment neutrino transport scheme with neutrino-number evolution~\cite{Radice:2021jtw},
with opacities supplied by the \nurates library~\cite{Chiesa:2024lnu}. These include $\beta$-processes
supplemented by weak-magnetism, and recoil, nucleon-nucleon bremsstrahlung and
pair processes. (ii) We introduce a disk-adapted
refinement criterion that covers most of the disk mass with the finest grid spacing of $120\,\mathrm{m}$.
This lets us resolve the MRI across a large part of the disk and offers the possibility to compare to
a similar disk at lower resolution. (iii) Compared with long-term evolutions, we impose no grid
symmetry, so the magnetic field can break
equatorial symmetry and is not forced to be poloidal on the equatorial plane~\cite{Gutierrez:2025gkx,Cook:2025frw}.
With this setup we compare the state of the
disk against the semi-analytical model for neutrino-cooled accretion disks of~\citet{Chen:2006rra} and
locate the neutrino decoupling surfaces. We also quantify MRI-driven turbulence and the balance of Reynolds and
Maxwell stresses. Furthermore, we test whether the Parker instability is active, and estimate when a MAD state could form. Lastly, we
apply the local criteria of~\citet{Lasota:2013kia} for the generalized Penrose process to test whether energy is extracted from the BH
through the BZ mechanism over the timescales considered.

The paper is organized as follows. Section~\ref{sec:meth} describes the numerical methods used. Section~\ref{sec:dyn}
outlines the global evolution and the remnant properties.
Section~\ref{sec:neutr} discusses the neutrino emission and the neutrino cooling efficiency of the disk
and gives the comparison to a semi-analytical model for neutrino-cooled accretion disks.
Section~\ref{sec:magevo} analyzes the magnetic-field evolution, including the MRI, the Parker instability
and the possibility of a MAD state formation. Section~\ref{sec:ejec} gives a brief overview of the properties
of the ejected material including the nucleosynthesis yields and the resulting kilonova, and Section~\ref{sec:jet} examines energy extraction from the BH.
Section~\ref{sec:concl} summarizes our conclusions. Throughout the paper we set $G=c=1$.

\section{Simulation Method}
\label{sec:meth}

In this section, we describe the numerical methods used
for the simulations. We
outline the initial data creation, the
dynamical evolution, the specific refinement criterion used to reach uniformly
high resolution across the remnant disk, and briefly comment on how to handle the drifting BH.

\subsection{Initial data}
\label{sec:id}

Constraint-satisfying initial data are created with
the open-source pseudospectral code \elliptica~\cite{Rashti:2021ihv,Rashti:2024drr}.
The solver uses the extended conformal thin sandwich formalism~\cite{York:1998hy,Pfeiffer:2002iy},
and the velocity potential method~\cite{Tichy:2012rp} to solve the Hamiltonian and momentum
constraints for the initial slice.
\elliptica uses excision boundary conditions~\cite{Cook:2004kt} for the BH solution, and allows
for either specifying conformally flat or Kerr-Schild type free data. We choose the former and use a
$\mathcal{C}^2$ continuous extrapolation to fill the excised region at the beginning of
the evolution~\cite{Etienne:2007hr}.

Our binary consists of a BH with irreducible mass $M_\mathrm{irr}\approx 4.5\,M_\odot$, and dimensionless spin
$\chi_\mathrm{BH}=0.75$, while the NS has mass $M_\mathrm{NS}\approx 1.45\,M_\odot$ with zero
spin. The binary has mass ratio $q\approx 3.4$. The NS interior
is modeled by the DD2~\cite{Banik:2014qja}
equation of state (EOS). The objects
are initially placed at a separation of
$d\approx40\,\mathrm{km}$.
These binary parameters favor tidal disruption of the NS. The fits
of~\cite{Foucart:2018rjc} predict a remnant disk baryon mass of about
$M_\mathrm{disk}\approx0.25\,M_\odot$, consistent with what we measure in the simulation.

A poloidal magnetic field is initially superposed in the interior of the NS. It is
defined by a purely toroidal vector potential of the form~\cite{Hayashi:2022cdq,Gutierrez:2025gkx}
\be
A_\phi=A_b\mathrm{max}(P/P_\mathrm{max}-10^{-3},0)^{2},
\ee
where the normalization constant $A_b$ is chosen such that the maximum densitized Eulerian magnetic field
$\mathcal{B}^i:=\sqrt{\gamma}B^i$ is $\mathcal{B}_\mathrm{max}=3\times10^{15}\,\mathrm{G}$. This is far
stronger than the surface fields inferred for observed pulsars, but the interior field strengths are
poorly constrained and may be considerably larger. Such strong seeds are commonly adopted to compensate for the unresolved
magnetic field amplification by the Kelvin--Helmholtz instability at merger and to follow the physical amplification
by the MRI once the disk is sufficiently resolved~\cite{Kiuchi:2015qua,Hayashi:2021oxy,Hayashi:2022cdq}.

\subsection{(3+1) Evolution}
\label{sec:evo}
For the dynamical evolution we employ
\athenak~\cite{Stone:2024,Zhu:2024utz,Fields:2024pob}, which uses the block-based adaptive-mesh
refinement (AMR) technique of its predecessor
\athenapp~\cite{Stone:2020}. Interfacing with \kokkos, this allows
running on heterogeneous architectures. The spacetime is evolved with the Z4c formulation of numerical
relativity~\cite{Bernuzzi:2009ex,Hilditch:2012fp} using a moving puncture
gauge~\cite{vanMeter:2006vi,Hannam:2006vv,Brugmann:2008zz}. The GRMHD module solves for the evolution of the matter variables and magnetic
fields~\cite{Fields:2024pob}, using a finite-volume
shock-capturing scheme based on the constrained-transport scheme of Gardiner
and Stone~\cite{Gardiner:2005}. To this end we use the HLLE approximate Riemann solver~\cite{Harten:1983,Einfeldt:1988} and a fifth-order
weighted essentially non-oscillatory reconstruction scheme (WENOZ)~\cite{Borges:2008a}.

We treat neutrinos via an approximate energy-integrated two-moment
scheme with neutrino number evolution (M1 gray+) based on~\cite{Radice:2021jtw} (see Appendix~\ref{app:m1}). The
Minerbo closure, interpolating between the optically thick and thin regimes, is used to close the resulting
system of equations.
Neutrino opacities are supplied by the \nurates library~\cite{Chiesa:2024lnu}. The included reactions are
$\beta$-processes~\cite{Bruenn:1985en,Oertel:2020pcg}, i.e. $\mathrm{e}^-$/$\mathrm{e}^{+}\,$--$\,$captures and nucleon decay, $\mathrm{e}^-\,$--$\,\mathrm{e}^+$
annihilation~\cite{Bruenn:1985en,Pons:1998st}, nucleon-nucleon bremsstrahlung~\cite{Hannestad:1997gc,Fischer:2016boc}, and isoenergetic scattering off nucleons~\cite{Bruenn:1985en,Horowitz:2001xf}.
Energy-integrated opacities are computed by employing equilibrium distribution functions for neutrinos, with an  appropriate correction for optically thin conditions, according to \cite{Foucart:2016rxm,Radice:2021jtw}.
\nurates also includes weak-magnetism, recoil, and phase-space corrections to both the charged-current
$\beta$-processes and neutrino-nucleon
scattering \cite{Horowitz:2001xf}.
The two-moment transport together with this extended set of reactions
allows us to model neutrino emission and reabsorption in the remnant disk,
and hence the composition of the outflows, more accurately than leakage-based
approaches commonly used in magnetized BHNS and remnant disk
simulations~\cite{Siegel:2017nub,Siegel:2017jug,Most:2021ytn,Hayashi:2021oxy,Hayashi:2022cdq}.

To track the BH properties over the course of the simulation, we have implemented an apparent horizon (AH) finder in
\athenak based on the commonly used fastflow-method~\cite{Gundlach:1997us}. Furthermore, we have implemented an
adaptation to the smooth-excision method of~\cite{Daszuta:2026szb}, where the conservative variables are damped
toward the global atmosphere floor inside the excision region. This improves stability close to the BH
and ensures that the matter and neutrino fluxes are purely ingoing at the horizon.

We target the two global resolutions of $\Delta x \approx
240\,\mathrm{m}$ and $\Delta x \approx 120\,\mathrm{m}$ in each
direction and do not impose any grid symmetry. This is important for the magnetic field evolution, since
an imposed reflection symmetry across the orbital plane suppresses turbulence near the equator and prevents
the spontaneous breaking of the field's equatorial symmetry observed in full three-dimensional
simulations~\cite{Gutierrez:2025gkx,Cook:2025frw}.
Both cases use a domain size of $[-6050,6050]^3\,\mathrm{km}^3$. For the lowest resolution, both
the NS and BH are covered by 9 refinement levels, while for the highest resolution they are covered
by one additional level. Based on these configurations, \athenak builds an octree of so-called MeshBlocks (MBs)
adhering to a 2:1-refinement strategy. For proper GPU saturation and load balancing
we choose the number of cells per block
to be $32^3$ and the number of blocks per GPU of the order of $\sim30$ (after refinement; see Sec.~\ref{sec:amr}).

\subsection{AMR refinement for the disk}
\label{sec:amr}

\begin{figure}[t]
  \centering
    \includegraphics[width=\columnwidth]{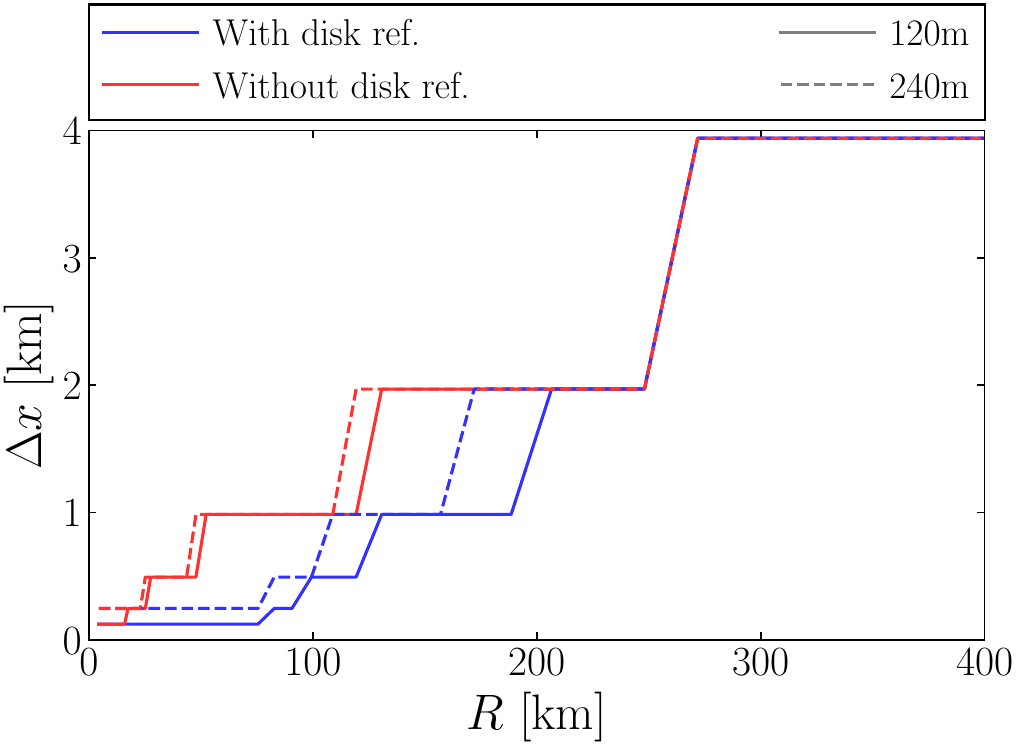}
    \caption{Grid spacing as a function of cylindrical radius for the 120m (solid) and 240m (dashed) setups at $t_{\rm pm}\sim3$~ms,
    with (blue) and without (red) the disk refinement criterion of Sec.~\ref{sec:amr}. The red
    lines correspond to the native AMR grid used in our exploratory runs.}
 \label{fig:diskref}
\end{figure}

During the inspiral and for each resolution, the BH and the NS are covered by the finest refinement level of size
$[-6.65,6.65]^3\,\mathrm{km}^3$, and $[-13.3,13.3]^3\,\mathrm{km}^3$, respectively, and these levels follow
the motion of both
objects. After merger, the native AMR keeps the finest refinement level only in a region of
${\sim}20\,\mathrm{km}$ across, around the remnant, and
the 2:1-refinement strategy makes the resolution decrease quickly with distance from the BH. As a consequence,
only the innermost part of the disk is resolved at the target resolution, while its bulk at cylindrical radius
$R\approx50$--$110\,\mathrm{km}$ is covered with a grid-spacing $\Delta x\approx1\,\mathrm{km}$ at both target resolutions
(red lines in Fig.~\ref{fig:diskref}). This spacing is comparable to or larger than the wavelength of the
fastest-growing MRI mode (Sec.~\ref{sec:mri}). Initially evolving the target resolutions with the native
grid, we indeed found no significant magnetic field amplification in the remnant disk. Moreover, since
the two target resolutions differ only within the innermost ${\sim}25$--$50\,\mathrm{km}$, the native
grid does not allow for a meaningful resolution study of the disk.

We therefore introduce a specific refinement criterion which refines the grid within a cylinder of radius
$R_\mathrm{ref}\approx 75\,\mathrm{km}$
and half-height $z_\mathrm{ref}\approx 15\,\mathrm{km}$ around the remnant. The region inside the cylinder has the
finest resolution; the resolution in the region outside is
automatically induced by the 2:1-refinement strategy. The criterion is activated at
$t_\mathrm{pm}=t-t_\mathrm{merger}\approx 3.2\,\mathrm{ms}$, where
the merger time is defined by the peak of the dominant mode of the gravitational radiation. All results
presented in this work refer to the two simulations (120m and 240m) evolved with this criterion.
Figure~\ref{fig:diskref} (blue lines) shows the resulting grid shortly after activation. At this time
${\sim}60$--$80\%$ of the disk mass lies within $R_\mathrm{ref}$ and is resolved with $\Delta x\approx120\,\mathrm{m}$
and $\Delta x\approx240\,\mathrm{m}$, respectively. Out to $R\approx200\,\mathrm{km}$, the grid spacing is at
least a factor of two finer than with the native grid.
This is in line with other fixed-refinement
approaches~\cite{Hayashi:2021oxy,Hayashi:2022cdq,Izquierdo:2024rbb,Izquierdo:2025tir}.

\subsection{Handling remnant black-hole kick}
\label{sec:kick_ecc}

After merger the BH is kicked with a specific angle and velocity from the origin of the numerical grid due
to the linear momentum carried away by gravitational waves. We estimate the kick
velocity with the hodograph method of \cite{Pollney:2007ss,Bernuzzi:2010ty} by computing the linear momentum fluxes $\dot{P}_x$ and $\dot{P}_y$
from the extracted waveforms and then integrating
them to obtain the kick velocity vector $v^i$.
The kick velocity comes out as $v_\mathrm{kick}\approx97\,\mathrm{km/s}$. This value is in line
with other comparable BHNS configurations and compatible with
the fits of \cite{Gonzalez:2025xba}. Over a timescale of $t_\mathrm{pm}\approx 100\,\mathrm{ms}$ this
leads to a substantial drift of the BH over the grid. Our AMR scheme can handle this drift and follow the BH.
The extraction spheres used for simulation diagnostics are dynamically centered around the BH over
the course of the simulation.

\section{Overview of the dynamics}
\label{sec:dyn}

\begin{figure*}[t]
  \centering
    \includegraphics[width=\textwidth]{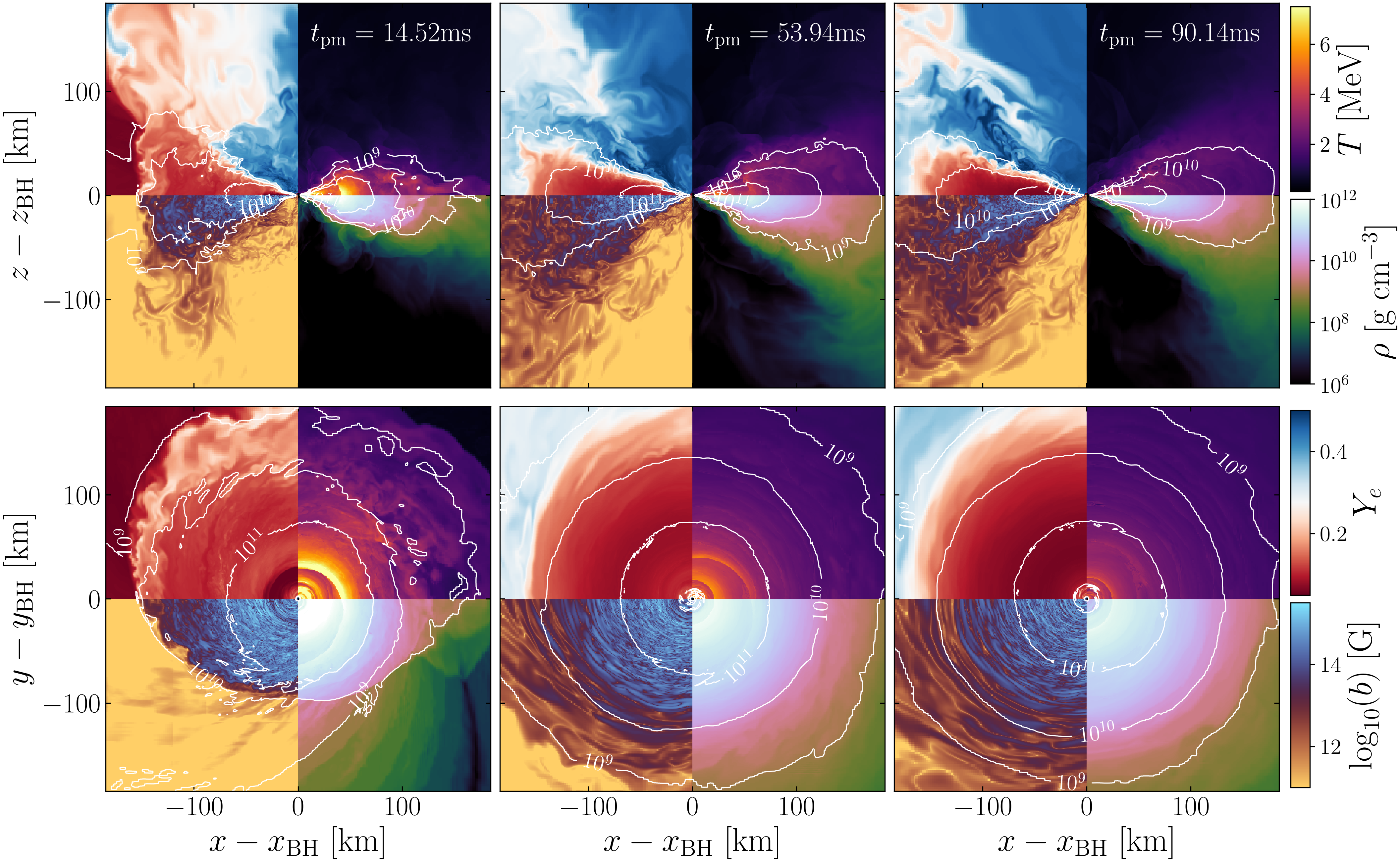}
    \caption{Selected snapshots of the 120m run showing the xz- and xy-plane in the top and bottom row, respectively. Shown are the electron fraction $Y_e$ (top left), the temperature $T$ (top right), the magnitude of the comoving magnetic field $\log_{10}(b)$ (bottom left), and the rest-mass density $\rho$ (bottom right). Density contours are drawn at $(10^9,10^{10},10^{11})\ \mathrm{g\,cm^{-3}}$.}
 \label{fig:globevo2d}
\end{figure*}

\begin{figure}[t]
  \centering
    \includegraphics[width=\columnwidth]{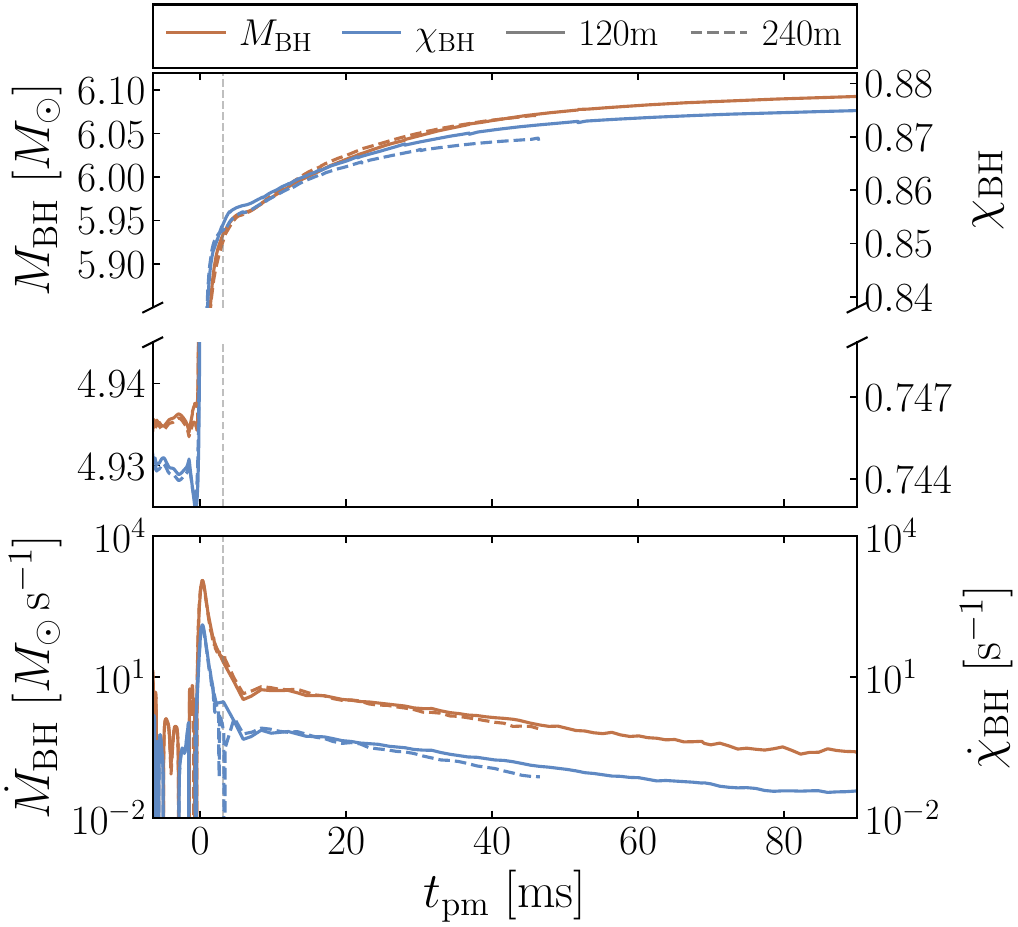}
    \caption{Top: Evolution of the BH mass and spin shown for both global resolutions. Bottom: Rate
    of change of the BH mass and spin. The gray dashed line denotes the point where we turn on the
    disk refinement.}
 \label{fig:horevo}
\end{figure}

\begin{figure}[t]
  \centering
    \includegraphics[width=\columnwidth]{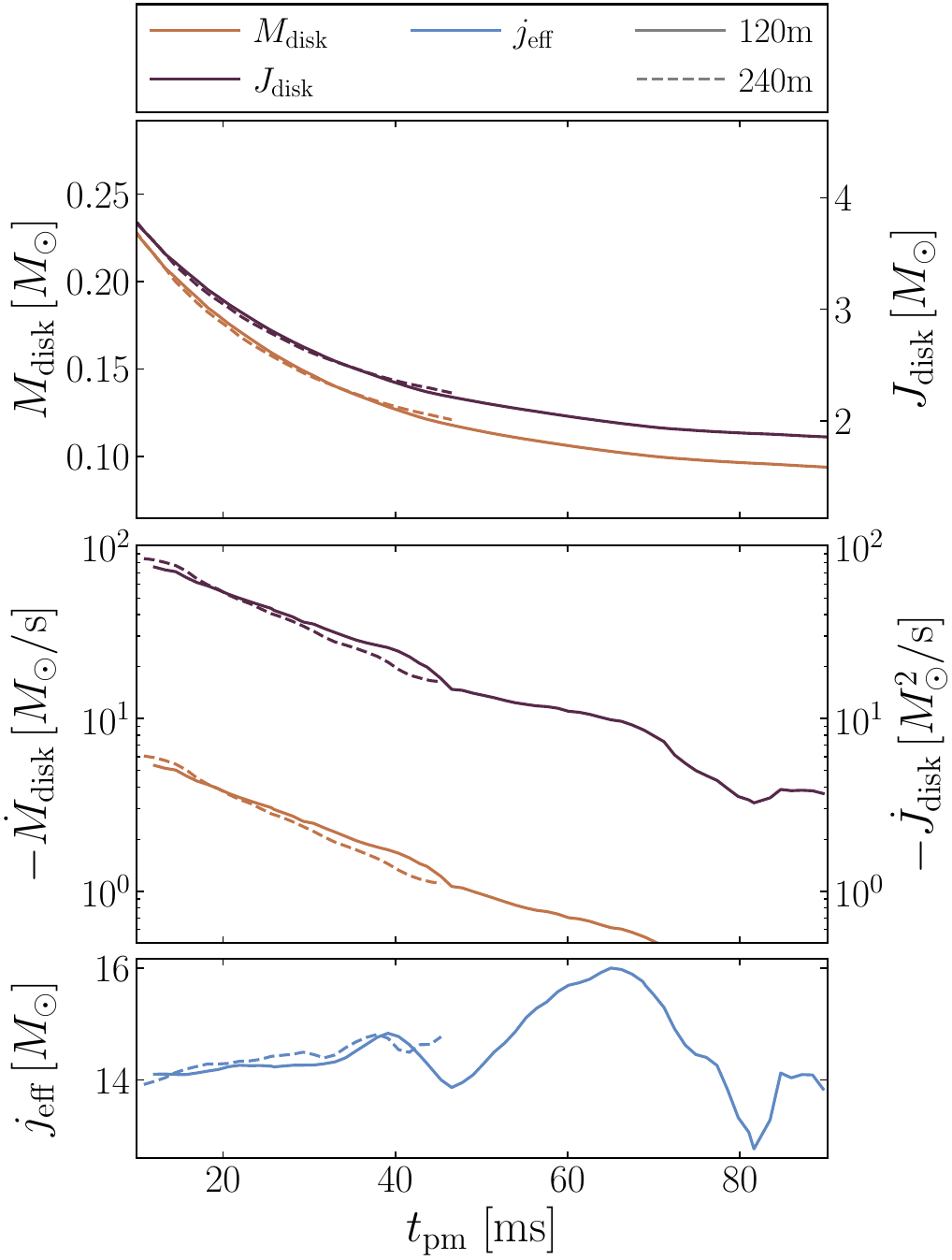}
    \caption{Top: Evolution of the baryon mass and angular momentum of the disk.
    Middle: Rate of change of the disk mass and angular momentum over time.
    Bottom: Ratio between the rate of change of the disk mass and
    angular momentum (see Eq.~\eqref{equ:jeff}).}
 \label{fig:diskevo}
\end{figure}

In this section, we give an overview of the merger and post-merger dynamics of the 120m run. We describe
the tidal disruption and the formation of the disk (Fig.~\ref{fig:globevo2d}), the evolution of the remnant
BH (Fig.~\ref{fig:horevo}), and the global properties of the disk, i.e. its mass and angular momentum budget and
its rotation profile (Fig.~\ref{fig:diskevo}). The neutrino and magnetic-field effects outlined here are
analyzed in detail in Secs.~\ref{sec:neutr} and~\ref{sec:magevo}.

The binary completes ${\sim}3$ orbits before merger. During the last orbit, the NS is tidally
disrupted outside the ISCO of the BH, and its matter forms a tidal tail that wraps around the BH.
Most of the NS matter is accreted promptly, while ${\approx}0.25\,M_\odot$ remain bound in the
forming disk, and ${\approx}0.03$--$0.04\,M_\odot$ of very neutron-rich material is dynamically
ejected from the tip of the tidal tail by tidal torques (Sec.~\ref{sec:ejec}). The gravitational-wave
signal shows the suppressed ringdown characteristic of a disruptive BHNS merger expected for our binary~\cite{Kyutoku:2011vz,Gonzalez:2025xba}.

Figure~\ref{fig:globevo2d} shows the formation and evolution of the remnant disk at $t_\mathrm{pm}\approx15$,
$54$, and $90\,\mathrm{ms}$. At early times, the disk is still non-axisymmetric and wraps the tidal tail into
spiral arms. The inner disk is hot, with $T\approx5$--$7\,\mathrm{MeV}$ within ${\sim}50\,\mathrm{km}$ of the
BH, and very neutron rich, $Y_e\lesssim0.1$. By $t_\mathrm{pm}\approx50\,\mathrm{ms}$, the disk has
become axisymmetric with a dense core of $\rho\gtrsim10^{11}\,\mathrm{g\,cm^{-3}}$ inside
$r\lesssim60\,\mathrm{km}$, and a geometrically thick envelope extending beyond $150\,\mathrm{km}$.
The thick vertical structure in the $xz$-plane already indicates substantial pressure support. The mass-weighted
half-thickness $H$ (Eq.~\eqref{equ:H}) gives $H/R\sim0.15$--$0.35$. This is comparable to the disks of
very asymmetric BNS mergers~\cite{Camilletti:2024otr}, as expected from a tidally dominated merger. 
As the disk cools by neutrino emission, the
temperature drops to $T\approx1$--$2\,\mathrm{MeV}$ in the bulk, and remains high only close to the BH.
The bulk of the disk stays neutron rich, $Y_e\approx0.1$, while neutrino irradiation raises $Y_e$ to
$0.3$--$0.45$ in the polar outflow and in the outer, lower-density regions (Sec.~\ref{sec:neutr}). The comoving
magnetic-field strength $b=\sqrt{b_\mu b^\mu}$ reaches $10^{14}$--$10^{15}\,\mathrm{G}$ in the turbulent
inner disk once the refinement resolves the MRI, while the outer disk and polar funnel remain weakly
magnetized with $b\lesssim10^{12}$--$10^{13}\,\mathrm{G}$ (Sec.~\ref{sec:magevo}).

In Fig.~\ref{fig:horevo}, we show the evolution of the BH's Christodoulou
mass~\cite{Christodoulou:1971pcn} $M_\mathrm{BH}$
and dimensionless spin $\chi_\mathrm{BH}$. Around merger the AH finder does not converge during the
phase of the largest tidal distortion, and the small dip in the mass is an artifact of the finder.
Post-merger BH mass and spin keep increasing over time while the
irreducible mass (not shown in the plot)
grows much more slowly. By the first law of BH mechanics,
$\mathrm{d}M_\mathrm{BH} = 4\kappa M_\mathrm{irr}
\mathrm{d}M_\mathrm{irr} + \Omega_\mathrm{H}\mathrm{d}J$, where
$\kappa$ and $\Omega_\mathrm{H}$ are the surface gravity and the
angular velocity of a corresponding Kerr BH,
about three quarters of the accreted energy for $t_\mathrm{pm}\gtrsim10\,\mathrm{ms}$ go into spinning
up the BH and only one quarter into increasing the horizon area. At $t_{\rm pm}\sim40$~ms, the BH spin
reaches $\chi_{\rm BH}(40)\sim0.87$ and $M_{\rm BH}(40)\sim6.07\Mo$.

To isolate and analyze the disk we apply a time-dependent mask
to the computational domain with the criteria
\be
\mathcal{D}(t)=\{x^i:\ -hu_t\leq
h_\mathrm{min},\ r>r_\mathrm{AH}(t),\ \rho>\rho_\mathrm{cut}\} \non
\ee
where $h_\mathrm{min}$ is the minimum specific enthalpy of the EOS table.
The mask excludes unbound material via the Bernoulli criterion, material that is inside
the AH, and material that has a rest-mass density $\rho$ less than
$\rho_\mathrm{cut}=10^6\,\mathrm{g}\,\mathrm{cm}^{-3}$.
We then define the baryon mass of the disk, and its angular momentum as
\begin{align}
  M_\mathrm{disk}&=\int_{\mathcal{D}}\rho W\sqrt{\gamma}\mathrm{d}^3x,\label{equ:diskmass}\\
  J_\mathrm{disk}&=\int_{\mathcal{D}}\rho hWu_\phi\sqrt{\gamma}\mathrm{d}^3x,\label{equ:Jmass}
\end{align}
where $W$ is the Lorentz factor between Eulerian and fluid frames, $\gamma$ is the determinant of the 3-metric $\gamma_{ij}$ on the hypersurface,
$h$ is the specific enthalpy, and $u_\phi=-yu_x+xu_y$ (about the BH
center) is the azimuthal fluid velocity component. These volume integrals correspond to
Komar conserved charges under the hypothesis of a stationary and axisymmetric spacetime.
We further denote by $\bar{j}_\mathrm{disk}\equiv J_\mathrm{disk}/M_\mathrm{disk}$ the
disk-averaged specific angular momentum, i.e.\ the $\rho W$-weighted average of the local specific
angular momentum $hu_\phi$.

In Fig.~\ref{fig:diskevo}, we show the evolution of the bound disk mass and angular momentum together with
their loss rates. The latter are smoothed by a 5~ms running average to reduce noise and establish clear trends.
After the disk has formed ($t_\mathrm{pm}\gtrsim10\,\mathrm{ms}$), both loss rates decrease monotonically and
correlate with the rate of change of the BH in Fig.~\ref{fig:horevo}. The ratio
\be
  j_\mathrm{eff}=\frac{\dot{J}_\mathrm{disk}}{\dot{M}_\mathrm{disk}},\label{equ:jeff}
\ee
is the specific angular momentum of the material leaving the disk, and it is shown in
the bottom panel of Fig.~\ref{fig:diskevo}. It remains at $j_\mathrm{eff}\simeq14$--$16\,M_\odot$
throughout the simulation. This is close to the specific angular momentum gained by the BH per
unit accreted mass, $j_\mathrm{acc}=\Delta S_\mathrm{BH}/\Delta M_\mathrm{acc}\simeq13.9\,M_\odot$,
and just above the value at the ISCO of a Kerr BH~\cite{Bardeen:1972fi} with $\chi_\mathrm{BH}=0.87$,
$j_\mathrm{ISCO}\simeq 13.3\,M_\odot$. At the same time, $j_\mathrm{eff}$ is well below the disk
average $\bar{j}_\mathrm{disk}\simeq17$--$20\,M_\odot$. Hence, the decrease of $J_\mathrm{disk}$ is not driven
by outflows but mainly reflects the angular momentum accreted onto the BH. Because the accreted gas has
less angular momentum than the disk average, $\bar{j}_\mathrm{disk}$ of the remaining disk grows and the
disk spreads outward, as expected for viscous evolution~\cite{Metzger:2008jt}. The disk is therefore depleted
mainly by accretion onto the BH, which has important implications for the late-time evolution, as is
outlined in Sec.~\ref{sec:MAD}.

Finally, we note that the disk is not Keplerian. As in the BNS remnant disks of~\cite{Camilletti:2024otr},
the local specific angular momentum $hu_\phi$ is nearly independent of the
density and clusters around the disk average $\bar{j}_\mathrm{disk}\simeq17$--$20\,M_\odot\simeq(7.5$--$9)\times10^{16}\,\mathrm{cm^2\,s^{-1}}$. These values are above the $3$--$5\times10^{16}\,\mathrm{cm^2\,s^{-1}}$ found for BNS
disks~\cite{Camilletti:2024otr} and $4$--$7\times10^{16}\,\mathrm{cm^2\,s^{-1}}$
reported for a BHNS disk around a non-spinning BH~\cite{Most:2021ytn,Camilletti:2024otr},
consistent with the larger mass of our central BH.\footnote{The definition
of~\cite{Camilletti:2024otr} uses the advective velocity and differs from
$hu_\phi$ by lapse and shift factors, which change the values by
$\lesssim20\%$ in the bulk of the disk.}
A nearly constant angular-momentum profile, as opposed to
$j\propto r^{1/2}$ for Keplerian rotation, indicates substantial
pressure support in the disk. It closely resembles the constant specific angular momentum tori of~\citet{Fishbone:1976apu} (where $u^tu_\phi=\mathrm{const}$) that
are commonly used as initial data for long-term GRMHD simulations~\cite{Siegel:2017jug,Fernandez:2018kax,Christie:2019lim}.

\section{Neutrino interactions}
\label{sec:neutr}

In this section, we discuss in detail the impact of neutrino interactions on the remnant disk dynamics,
focusing on the highest-resolution run. Specifically, we present
the neutrino luminosities and average energies for the considered species
in Sec.~\ref{sec:nlum}, then characterize the
neutrino cooling efficiency in Sec.~\ref{sec:ncool}, and compare our accretion disk to a semi-analytical model
in Sec.~\ref{sec:belo}.

\subsection{Luminosity and average energies}
\label{sec:nlum}

\begin{figure}[t]
  \centering
    \includegraphics[width=\columnwidth]{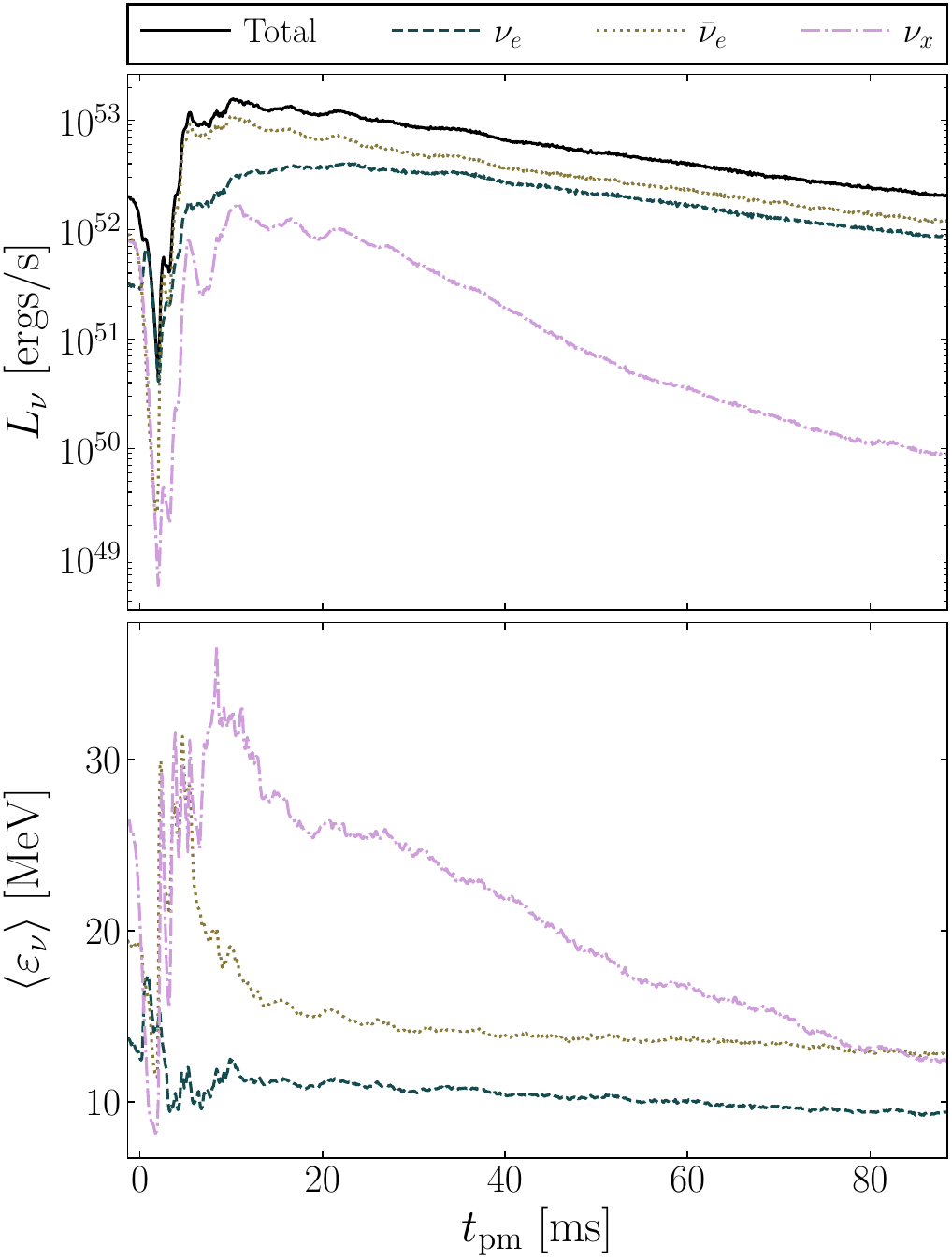}
    \caption{Neutrino luminosity (top) and average neutrino
      energy (bottom) for all considered neutrino species of the 120m run.}
 \label{fig:nlum}
\end{figure}

We evolve four neutrino species, $(\nu_e,\bar\nu_e,\nu_x,\bar\nu_x)$, where $\nu_x$ ($\bar\nu_x$) collectively
describe the muon and tau neutrinos (antineutrinos). Heavy-lepton neutrinos and antineutrinos are produced
in pairs mainly from nucleon-nucleon bremsstrahlung and interact nearly identically with matter. Their
luminosities differ by less than 1\% in our simulations. In the following we therefore combine them
into a single heavy-lepton species $\nu_x\equiv\nu_x+\bar\nu_x$.

Figure~\ref{fig:nlum} shows the neutrino luminosities $L_\nu$ and average neutrino energies
$\langle\varepsilon_\nu\rangle$ extracted at a coordinate sphere of radius
$r\simeq443\,\mathrm{km}$ for the 120m run. Before merger the luminosity drops by more than an
order of magnitude within
${\sim}2\,\mathrm{ms}$. This happens because the BH swallows the dense core of the NS, which dominates
the pre-merger emission. Emission recovers within ${\lesssim}5\,\mathrm{ms}$ once the fallback of the
tidal tail shock-heats the forming disk. After that the total luminosity peaks at
$L_\nu\simeq1.6\times10^{53}\,\mathrm{erg}\,\mathrm{s}^{-1}$ at $t_\mathrm{pm}\simeq12\,\mathrm{ms}$. It then
declines steadily and reaches ${\sim}2\times10^{52}\,\mathrm{erg}\,\mathrm{s}^{-1}$ at $t_\mathrm{pm}=90\,\mathrm{ms}$
for the 120m run.

Over the full evolution, the system radiates ${\sim}5.6\times10^{51}\,\mathrm{erg}$ in
neutrinos. The dominant contribution to the neutrino emission comes from electron antineutrinos,
because the early neutron-rich disk is dominated by positron captures on free neutrons
$n+e^+\leftrightarrow p+\bar\nu_e$. Later the ratio
$L_{\bar{\nu}_e}/L_{\nu_e}$ relaxes to an
approximately constant factor ${\sim}2$, unlike BNS mergers with long-lived remnants, where
$L_{\nu_e}\approx L_{\bar\nu_e}$ on similar timescales~\cite{Cusinato:2021zin}. Heavy-lepton neutrinos contribute only at most ${\sim}10\%$ of
the total luminosity around its peak and at later times the contribution falls below $1\%$.

While all luminosities decline as the disk cools, $L_{\nu_x}$ is much more sensitive to temperature.
Since heavy-lepton neutrinos are produced only by thermal pair processes and nucleon-nucleon
bremsstrahlung, their emissivities scale steeply with temperature ($Q_{e^+e^-}\propto T^9$
for pair annihilation, $Q_{NN}\propto\rho^2T^{11/2}$ for
bremsstrahlung~\cite{Burrows:2004vq,Hannestad:1997gc}), and they lack the charged-current
reactions that keep the electron-flavor emission going in the cooler, neutron-rich bulk of the disk.
As shown in Fig.~\ref{fig:globevo2d}, the inner region of the disk at $t_\mathrm{pm}\simeq15\,\mathrm{ms}$
has a temperature of $T\gtrsim5\,\mathrm{MeV}$, but cools progressively over time. The decline of $L_{\nu_x}$
traces this cooling of the inner disk, where heavy-lepton neutrinos interact with matter (see Sec.~\ref{sec:belo}).
Throughout the post-merger evolution, both
resolutions match each other closely and keep the hierarchy $L_{\bar\nu_e}>L_{\nu_e}>L_{\nu_x}$
until $t_\mathrm{pm}\approx90\,\mathrm{ms}$, in line with previous BHNS remnant
studies~\cite{Deaton:2013sla,Foucart:2014nda,Foucart:2015vpa,Kyutoku:2017voj}.

The mean neutrino energies are ordered hierarchically as
$\langle \varepsilon_{\nu_x}\rangle>\langle
\varepsilon_{\bar\nu_e}\rangle>\langle\varepsilon_{\nu_e}\rangle$ at $t_\mathrm{pm}\gtrsim10\,\mathrm{ms}$.
During the shock-heated circularization phase ($t_\mathrm{pm}\approx5$--$10\,\mathrm{ms}$), the mean energies
peak at $\langle\varepsilon_{\bar\nu_e}\rangle\approx29\,\mathrm{MeV}$, and
$\langle\varepsilon_{\nu_x}\rangle\approx37\,\mathrm{MeV}$. These
channels then relax to
$\langle\varepsilon_{\nu_e}\rangle\simeq10\,\mathrm{MeV}$ and
$\langle\varepsilon_{\bar\nu_e}\rangle\simeq13\,\mathrm{MeV}$
beyond
${\sim}20\,\mathrm{ms}$. As the disk cools, $\langle\varepsilon_{\nu_x}\rangle$ falls from ${\sim}26\,\mathrm{MeV}$ at $t_\mathrm{pm}\simeq20\,\mathrm{ms}$ to
${\sim}12\,\mathrm{MeV}$ at $t_\mathrm{pm}\simeq88\,\mathrm{ms}$, i.e. to the level of
$\langle \varepsilon_{\bar\nu_e}\rangle$
at late times. This happens because the heavy-lepton neutrinos are scattering-dominated and never
thermally decouple within the disk (Sec.~\ref{sec:belo}), so their mean energy tracks the temperature of the
hot inner disk where they are produced. The mean energies of $\nu_e$ and $\bar\nu_e$ instead reflect the
temperature at their decoupling surfaces, set mainly by density, with $\nu_e$ decoupling at lower
densities than $\bar\nu_e$.

\subsection{Cooling efficiency}
\label{sec:ncool}

\begin{figure}[t]
  \centering
    \includegraphics[width=\columnwidth]{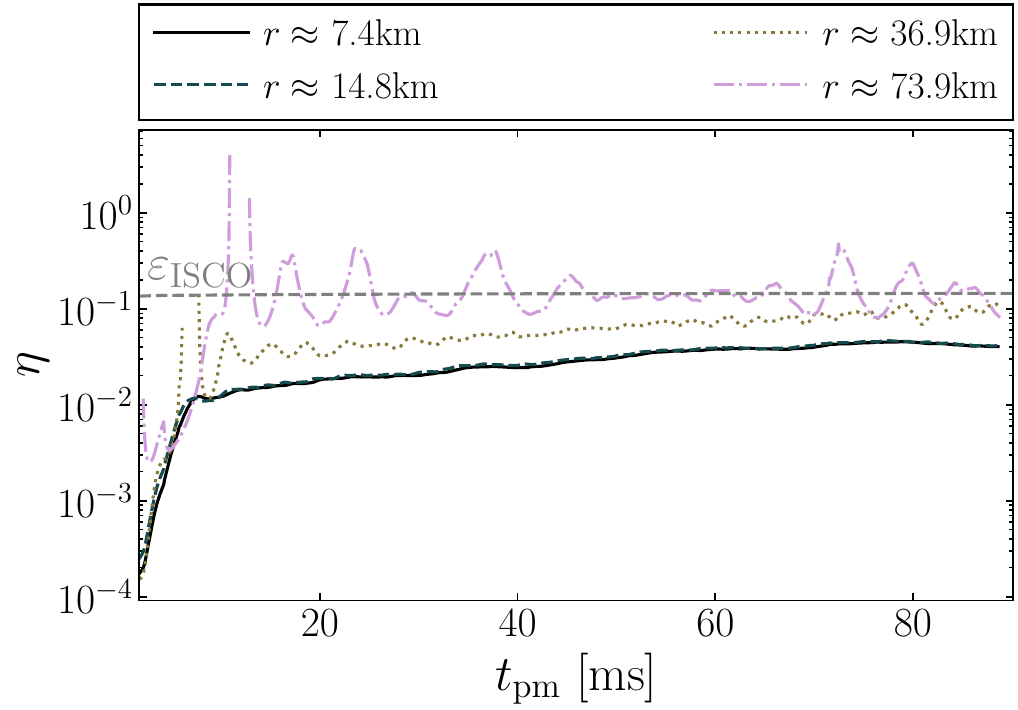}
    \caption{Neutrino cooling efficiency extracted at spheres
        with increasing coordinate radii for the 120m run. The horizontal gray dashed line
    denotes the ISCO binding efficiency $\varepsilon_\mathrm{ISCO}$ of
    a Kerr BH corresponding to our remnant BH. Gaps at the outer
    sphere correspond to times with a net outflow ($\dot{M}<0$; integrated over the sphere).}
 \label{fig:ncool}
\end{figure}

Next, we want to assess whether the disk is in the NDAF or in
the advection-dominated accretion flow (ADAF) regime. For this we evaluate the neutrino cooling efficiency
\be
  \eta = \frac{\langle L_\nu\rangle_{t_{\mathrm{avg}}}(t+r_\nu-r)}{\langle \dot{M}_\mathrm{acc}\rangle_{t_{\mathrm{avg}}}(t)},
  \ee
on a set of spheres at $r\in\{7.4,14.8,36.9,73.9\}\,\mathrm{km}$, where $\langle...\rangle_{t_\mathrm{avg}}$ is
a $5\,\mathrm{ms}$ running average to smooth out the noise. Here, $\dot M_\mathrm{acc}=-\oint\alpha\sqrt{\gamma}\,\rho u^r\,r^2\mathrm{d}\Omega$ is the
net mass flux through the sphere of radius $r$, and $L_\nu$ is the total
luminosity extracted at $r_\nu\simeq443\,\mathrm{km}$
(Sec.~\ref{sec:nlum}), shifted by the light-travel time between both spheres. Therefore, $\eta$ measures the accretion efficiency on the
innermost spheres only, where $\dot{M}_\mathrm{acc}$ approximates the accretion rate onto the BH. On the outer spheres, $\dot{M}_\mathrm{acc}$ can be negative from outgoing
material and artificially increase $\eta$.

To classify the cooling regime, we compare $\eta$ with the maximum efficiency of a geometrically thin disk that
radiates its binding energy locally. The specific binding energy at
the ISCO of a corresponding Kerr BH is
\be
 \varepsilon_\mathrm{ISCO} = 1-
 \frac{x^{3/2}-2x^{1/2} + \chi_\mathrm{BH}}{x^{3/4}\sqrt{x^{3/2}-3x^{1/2} + 2\chi_\mathrm{BH}}}, \non
\ee
where $x=r_\mathrm{ISCO}/M_\mathrm{BH}$ is the prograde ISCO radius of a Kerr BH with mass $M_\mathrm{BH}$ and
dimensionless spin $\chi_\mathrm{BH}$~\cite{Bardeen:1972fi}. For our remnant BH, $\chi_\mathrm{BH}$ grows from
0.849 to 0.875 during the post-merger evolution (see Fig.~\ref{fig:horevo}), such that $r_\mathrm{ISCO}\simeq2.5$--$2.6\,M_\mathrm{BH}$ and $\varepsilon_\mathrm{ISCO}\simeq0.136$--$0.145$. A disk with $\eta\ll \varepsilon_\mathrm{ISCO}$
advects most of its viscously dissipated heat into the BH (ADAF), whereas an efficient NDAF
radiates a substantial fraction of it, $\eta \to \varepsilon_\mathrm{ISCO}$.

In Figure~\ref{fig:ncool} we see that the two innermost spheres
agree closely. There, $\eta$ grows steadily from $\simeq0.01$ to $\simeq0.045$ over the considered window, i.e.
from~7\% to 31\% of $\varepsilon_\mathrm{ISCO}$. The very low values at $t_\mathrm{pm}\lesssim8\,\mathrm{ms}$
coincide with the luminosity dip at merger (Sec.~\ref{sec:nlum}): the BH swallows the dense NS core,
while the fallback material that is shock-heated during the disruption only starts to form the disk, so
that the accretion rate is large and the luminosity small. Even afterwards, the dense inner disk
($\rho\gtrsim10^{11}\,\mathrm{g\,cm^{-3}}$; see contours in Fig.~\ref{fig:globevo2d}) remains optically
thick to electron antineutrinos (see Sec.~\ref{sec:belo}). The emission then originates mainly from the neutrinospheres
further out, at $\rho\sim10^{10}$--$10^{11}\,\mathrm{g\,cm^{-3}}$, while neutrinos produced in the
innermost region are partly trapped and advected into the BH before they can escape. After this transient,
the accretion rate
drops more steeply than the luminosity and hence the disk starts to cool increasingly efficiently. The inner disk
is thus in an intermediate state, in which neutrino cooling is important but remains well below the efficiency
for an ideal NDAF. This is in line with the analysis presented later in Sec.~\ref{sec:MAD}.
As we shall see next, the accretion rate at the end of the longest run
is still well above the ignition rate for neutrino
emission~\cite{Chen:2006rra}; we therefore expect the disk to
become fully advective on timescales $t_{\rm pm} \sim 200\,\mathrm{ms}$.

\subsection{CB07 analysis}
\label{sec:belo}

\begin{figure*}[t]
  \centering
    \includegraphics[width=\textwidth]{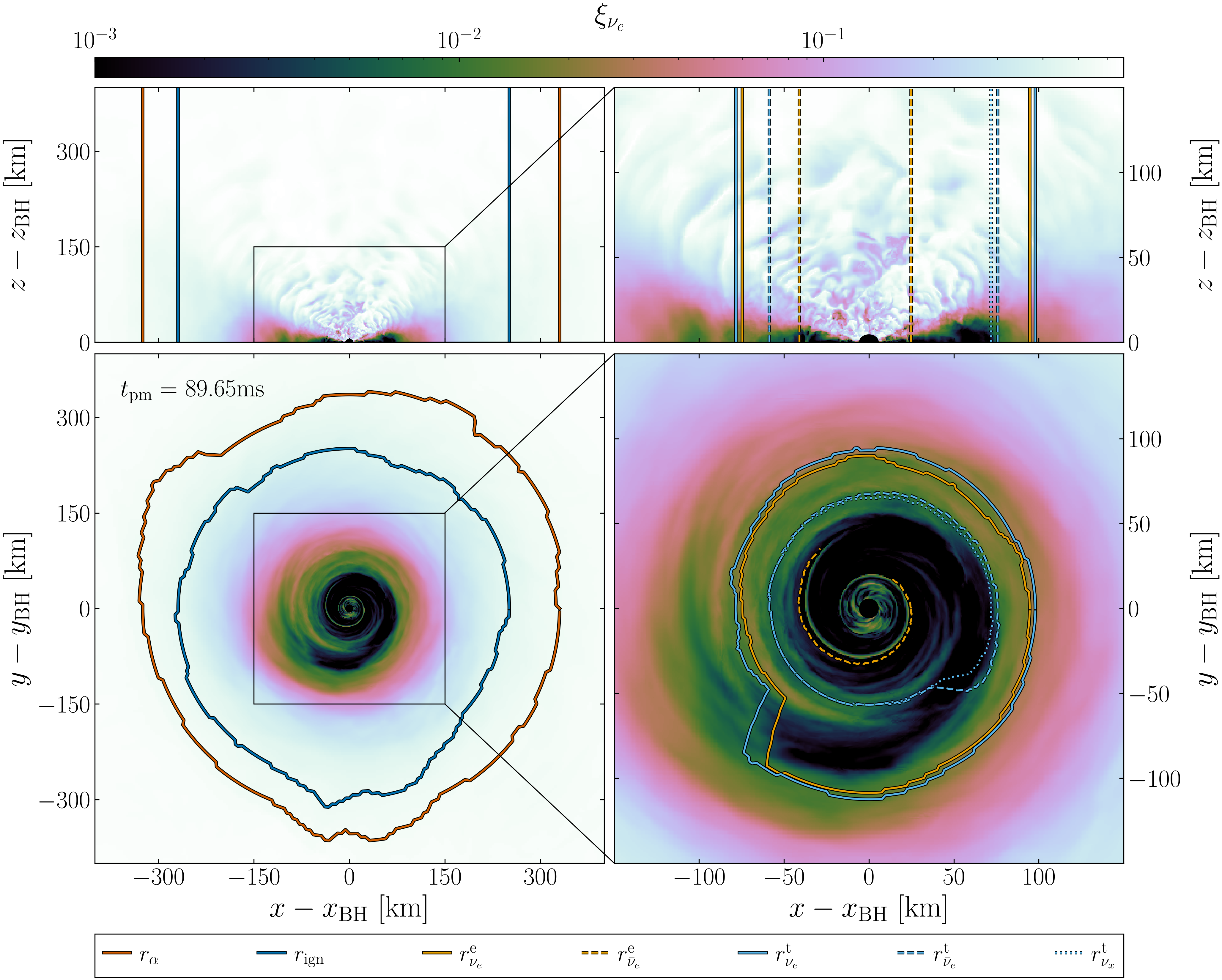}
    \caption{The departure of the disk from the optically thick limit for the 120m run. Shown is the quantity
    $\xi_{\nu_e}=\chi_{\nu_e}-1/3$ denoting the difference of the Eddington factor for electron neutrinos from
    the optically thick regime at $\chi_{\nu_e}=1/3$. The top panel shows the $xz$-plane and the
    bottom panel the $xy$-plane centered on the BH. Furthermore, the left column shows a zoomed-out
    version of the disk, while the right column shows the bulk region. Overlaid are various
    radii defined in the literature.
    See the text below for the definition and description of each radius.}
 \label{fig:belo}
\end{figure*}

Neutrino-cooled accretion disks around Kerr BHs have
been modeled in a variety of works under simplifying assumptions.
We perform an analysis following the self-consistent, relativistic model of~\citet{Chen:2006rra}, hereafter
referred to as CB07. The model assumes steady accretion and
one-dimensional hydrodynamics with an $\alpha$-viscosity parameter~\cite{Shakura:1972te,Page:1974he}.
That ``thin-disk'' approximation neglects terms of order
$\sim(H/R)^2$, where $H$ is the half-thickness of the disk, and assumes that the fluid is in
Keplerian rotation with angular velocity $\Omega_K$. In what follows, we relax these assumptions
by determining the angular velocity profile, $\Omega(R)$, and the
half-thickness profile, $H(R)$, directly from the simulation data and by assuming axisymmetry.

CB07 characterize the disk in terms of a set of radii that distinguish different
regions of the disk. These characteristic radii are ordered from the
outer layers to the inner disk:
\begin{itemize}
\item $r_\alpha$, the radius where 50\% of $\alpha$-particles are decomposed into free nucleons;
\item $r_\mathrm{ign}$, the radius where captures $e^-+p\to n+\nu$ are enabled
and neutrino cooling becomes significant;
\item $r_\mathrm{tr}$, the radius where the neutrino diffusion timescale out of the disk becomes
longer than the accretion timescale, such that neutrinos get trapped and advected into the BH.
\end{itemize}

CB07 also define $r_{\nu,\bar\nu}$ as the radii where the disk becomes opaque to $\nu$ and
$\bar\nu$, respectively.
They are expected to lie between $r_\mathrm{ign}$ and $r_\mathrm{tr}$.
Depending on their precise definition, their location and morphology can differ
drastically.
For this analysis we replace the definition provided in CB07 with the more commonly used neutrinosphere radii, distinguishing between:
\begin{itemize}
\item $r_\nu^\mathrm{t}$, the radius beyond which neutrinos start streaming freely, also referred to as the transport sphere;
\item $r_\nu^\mathrm{e}$, the radius beyond which neutrinos decouple from matter, also referred to as the energy sphere.
\end{itemize}

We list the definitions of all the radii presented here in App.~\ref{app:diskcl}, where
we also address briefly the differences in the neutrinosphere definitions.
To verify the suitability of
these radii, we define $\xi_\nu \equiv \chi_\nu-1/3$ as the deviation from the optically thick limit, where
$\chi\in[1/3,1]$ is the so-called Eddington factor marking the transition between the optically
thick regions $\chi\simeq1/3$, and the optically thin regions
$\chi\simeq1$.
We focus on $\chi_{\nu_e}$ ($\xi_{\nu_e}$), i.e.
the Eddington factor for the electron neutrinos, since $\chi$ only deviates slightly for the other species,
and most of our found surfaces are associated with $\nu_e$ (see below).

Figure~\ref{fig:belo} shows $\xi_{\nu_e}$ overlaid with the radii defined above in the $xz$- (top) and
$xy$-plane (bottom) at $t_\mathrm{pm}\simeq90\,\mathrm{ms}$, on a large scale (left) and zoomed into the
inner disk (right). The outermost transitions are the dissociation of $\alpha$-particles at
$r_\alpha\simeq330\,\mathrm{km}$ and the ignition of neutrino cooling at $r_\mathrm{ign}\simeq255\,\mathrm{km}$.
Their ordering $r_\mathrm{ign}<r_\alpha$ agrees with CB07: efficient cooling by $e^\pm$ captures requires free
nucleons and hence sets in only once most nuclei are dissociated. Both
radii are skewed w.r.t. the origin
because fallback material from the tidal disruption shocks onto the outer disk at $\sim330$--$350\,\mathrm{km}$
and heats it. Inside $r_\mathrm{ign}$, $\nu_e$'s start to stream freely around $\sim80$--$100\,\mathrm{km}$, immediately outside their decoupling surface.
Their precise location is determined by the combined action of quasi-elastic scattering off free nucleons and absorption on the abundant neutrons, $\nu_e+n\to e^-+p$.
The transport spheres of $\bar{\nu}_e$'s and $\nu_x$'s lie further inside and very close to each other, around $\sim55$--$75\,\mathrm{km}$.
The scattering off nucleons is again the dominant opacity source, while the effect of the absorption of $\bar{\nu}_e$'s on the less abundant free protons is compensated by the larger $\nu_x$ mean energies.
$\bar{\nu}_e$'s are in equilibrium with the fluid only in the densest and hottest part of the disk, while $\nu_x$'s do not efficiently thermalize due to insufficiently high densities and due to the pair nature of their absorption processes.
Interestingly, neutrino trapping does not occur anywhere, i.e.~$r_\mathrm{tr}$ does not exist for any flavor. Trapping, according to the CB07 model, should only occur at very high accretion rates,
$\dot{M}_{\rm disk}\approx2$--$9\,M_\odot\,\mathrm{s}^{-1}$, which we only reach at early times where the disk is still forming and highly non-axisymmetric, see Fig.~\ref{fig:mad}. Notably, at $t_\mathrm{pm}\approx90\,\mathrm{ms}$
our disk still shows some non-axisymmetry, which also is reflected in the morphology of the neutrinospheres, so
our assumption is only partly valid.

According to the CB07 analysis, our accretion disk is therefore in an
intermediate accretion regime, where cooling by neutrinos is efficient (see Fig.~\ref{fig:ncool}) and the disk is
opaque to $\nu_e$ and $\bar{\nu}_e$ with the sequence $r_\alpha>r_\mathrm{ign}>r_{\nu_e}^{\mathrm{t,e}}>r_{\bar{\nu}_e}^{\mathrm{t,e}}$, but below the trapping threshold.
The Eddington factor confirms this picture independently. In the midplane, $\xi_{\nu_e}\lesssim10^{-3}$
inside $r_{\nu_e}^{\mathrm{t}}$, i.e. the radiation is isotropic and in equilibrium with matter. Around $r_\mathrm{ign}$ it
reaches $\xi_{\nu_e}\sim0.1$--$0.3$.

In the $xz$-plane, the optically thick region is confined to a thin layer of a few tens of km around the
midplane. Above it the radiation streams freely ($\chi_{\nu_e}\to1$), and the funnel above the BH is
mostly transparent.
Overall, we find good agreement with the model of CB07.

The characteristic radii also follow the density structure of the disk
(cf.~Fig.~\ref{fig:globevo2d}). The outer transitions $r_\alpha$ and $r_\mathrm{ign}$ lie in
the low-density outer disk at $\rho\sim10^{8}\,\mathrm{g\,cm^{-3}}$.
For $\nu_e$, the transport and energy spheres are located at
$\rho\simeq(6$--$8)\times10^{10}\,\mathrm{g\,cm^{-3}}$ and $T\simeq 3\,\mathrm{MeV}$.
For $\bar{\nu}_e$ and $\nu_x$, the transport sphere occurs for $\rho\simeq 2\times10^{11}\,\mathrm{g\,cm^{-3}}$ and $T\simeq 4\,\mathrm{MeV}$, while the energy decoupling of $\bar{\nu}_e$ happens deeper inside, at $\rho\simeq(4$--$5)\times10^{11}\,\mathrm{g\,cm^{-3}}$ and $T\simeq 4$--$5\,\mathrm{MeV}$.

These decoupling conditions can be compared with those found in BNS merger remnants
by~\cite{Endrizzi:2019trv} who use a similar set of reactions computed by \textsc{NuLib} \cite{OConnor:2014sgn}.
The main geometrical features of the radii and their relative locations within the disk are qualitatively consistent with our findings.
Moreover, the maximum density of our disk,
${\sim}(5$--$6)\times10^{11}\,\mathrm{g\,cm^{-3}}$, stays well below the heavy-lepton
equilibrium density of~\cite{Endrizzi:2019trv}, consistent with the absence of a $\nu_x$
energy sphere in our disk.
However, by considering the BH+disk remnant obtained in the equal-mass BNS merger simulation featuring the SLy4 EOS, \cite{Endrizzi:2019trv} found that
the transport surfaces of all species are located around $\rho\sim 1$--$2 \times 10^{11}\,\mathrm{g\,cm^{-3}}$ with
$T\simeq5$--$6\,\mathrm{MeV}$ at $20\,\mathrm{ms}$ after merger, while the energy surfaces for $\nu_e$ and $\bar{\nu}_e$ correspond to $\rho\sim 5$--$6 \times 10^{11}\,\mathrm{g\,cm^{-3}}$ and
$T\simeq6$--$7\,\mathrm{MeV}$.
Differences in the decoupling temperatures reflect the hotter conditions reached in BNS merger remnants, further amplified by the difference in post-merger time. Similarly, the smaller
matter density recorded at the $\nu_e$ energy spheres (and conversely the larger one for $\bar{\nu}_e$'s) reflects the different disk composition, characterized by the smaller $Y_e$ observed at late times in BHNS post-merger systems.

Lastly, neutrino-cooled disks are expected to regulate themselves to a characteristic state in which the
electrons are mildly degenerate, $Y_e\sim0.1$, and the pressure is dominated by neutrons~\cite{Chen:2006rra,Siegel:2017jug}.
The self-regulation arises because a higher degeneracy suppresses
positron captures and drives the gas neutron rich, while the reduced electron pressure lowers the degeneracy.
Our disk is consistent with this picture: the bulk of the disk settles at $Y_e\approx0.1$ (Fig.~\ref{fig:globevo2d}).

\section{Magnetic-field dynamics}
\label{sec:magevo}

In this section, we investigate the magnetic-field
dynamics in the remnant. Due to the large initial
magnetic field seed and the higher resolution, we expect an initial magnetic field amplification, which
we discuss in Sec.~\ref{sec:magfields}. This is directly connected to the question of whether we can
resolve the MRI in
Sec.~\ref{sec:mri}. An important mechanism transporting magnetic flux to the poles of the BH
is the Parker instability, which we discuss in Sec.~\ref{sec:parker}. Lastly, we address whether
the current state of the disk can reach a state similar to a MAD disk in
Sec.~\ref{sec:MAD}.

\subsection{Energetics and amplification}
\label{sec:magfields}

\begin{figure}[t]
  \centering
    \includegraphics[width=\columnwidth]{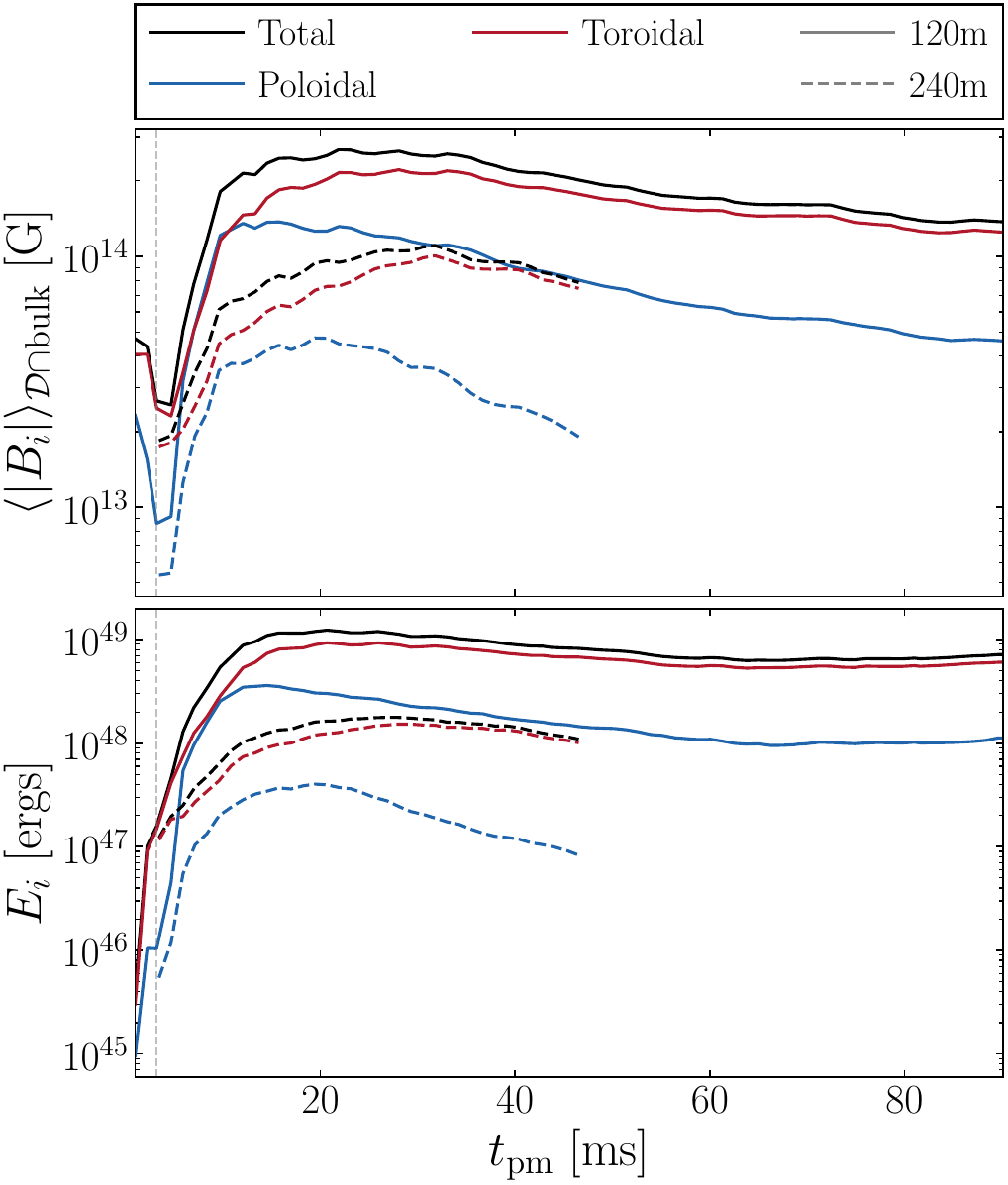}
    \caption{The evolution of the magnetic field strength for different components averaged over
    the bulk of the disk mass (top) and the components of the magnetic energy (bottom). As before,
    the gray dashed line denotes the point of refinement.}
 \label{fig:magf}
\end{figure}

As stated before, with the native grid structure after merger there is no transient phase of magnetic field amplification,
because the resolution across the disk is insufficient. However, using the refinement criterion outlined in
Sec.~\ref{sec:amr} we can achieve sufficient resolution across the bulk of the disk to mitigate
this problem. To this end we define $\langle...\rangle_{\mathcal{D}\cap\mathrm{bulk}}$ to be the
average over the disk masked by $\mathcal{D}$ (see Sec.~\ref{sec:dyn}) and the bulk of the disk, i.e.
the region of the disk where 75\% of the mass lies~\cite{Izquierdo:2025tir}.

Figure~\ref{fig:magf} shows how the magnetic field in the bulk of the remnant disk evolves. The volume-averaged
field strength is split into total, poloidal, and toroidal parts (top panel) and similarly for the
corresponding magnetic energies (bottom panel). Once the tidal tail has wrapped into a torus, both runs start from
about the same state $\langle|B|\rangle_\mathrm{bulk}\approx 2\times10^{13}\,\mathrm{G}$ and
$E_B\approx1.5\times10^{47}\,\mathrm{erg}$. Once the disk refinement is switched on, the field grows
exponentially. With the finer grid, the fastest-growing MRI wavelengths in the bulk of the disk are
resolved by enough cells that the instability can operate. On the native post-merger grid they are not, so it
is suppressed numerically (see Sec.~\ref{sec:mri}).
In the 120m run, $E_B$ grows by almost two orders of magnitude, over roughly
$10\,\mathrm{ms}$. Saturation is reached after that at $E_B\approx 1.2\times10^{49}\,\mathrm{erg}$, and
$\langle|B|\rangle_{\mathcal{D}\cap\mathrm{bulk}}\approx2.6\times 10^{14}\,\mathrm{G}$. During the amplification
phase the poloidal and toroidal components grow together. Winding of the seed field by differential rotation
can only produce toroidal field from poloidal field, so the poloidal growth points to turbulent amplification
by the MRI~\cite{Balbus:1991a, Balbus:2003xh, Siegel:2013nrw}.

The amplification depends strongly on resolution. In the 240m run saturation is reached
slightly later with $E_B$ being roughly an order of magnitude smaller compared to the 120m run. This indicates
that at this resolution we under-resolve the fastest-growing MRI modes, as we show below. After saturation
the toroidal component of the field dominates. At the highest resolution, the poloidal field decays by
a factor of three by $t_\mathrm{pm}=90\,\mathrm{ms}$. The total magnetic energy falls to ${\sim} 6\times10^{48}\,\mathrm{erg}$
by $t_\mathrm{pm}\approx 60\,\mathrm{ms}$ and then stays roughly constant, while the disk mass drops from
$0.25$ to $0.09\,M_\odot$ through accretion and outflows. As a result,
the mean magnetization $\beta^{-1}=b^2/(2P)$ (where $b$ is the comoving magnetic field strength and
$P$ the gas pressure) of the disk
keeps increasing, with $\langle\beta^{-1}\rangle_{\mathcal{D}\cap\mathrm{bulk}}$ growing from ${\sim}5\times 10^{-3}$
to ${\sim}10^{-2}$. Our saturated field strengths fall in the range reported by earlier high-resolution
BHNS simulations~\cite{Kiuchi:2015qua, Hayashi:2021oxy, Hayashi:2022cdq} and GRMHD disk
simulations~\cite{Siegel:2017jug, Christie:2019lim}.

\subsection{Magnetorotational Instability}
\label{sec:mri}

\begin{figure}[t]
  \centering
    \includegraphics[width=\columnwidth]{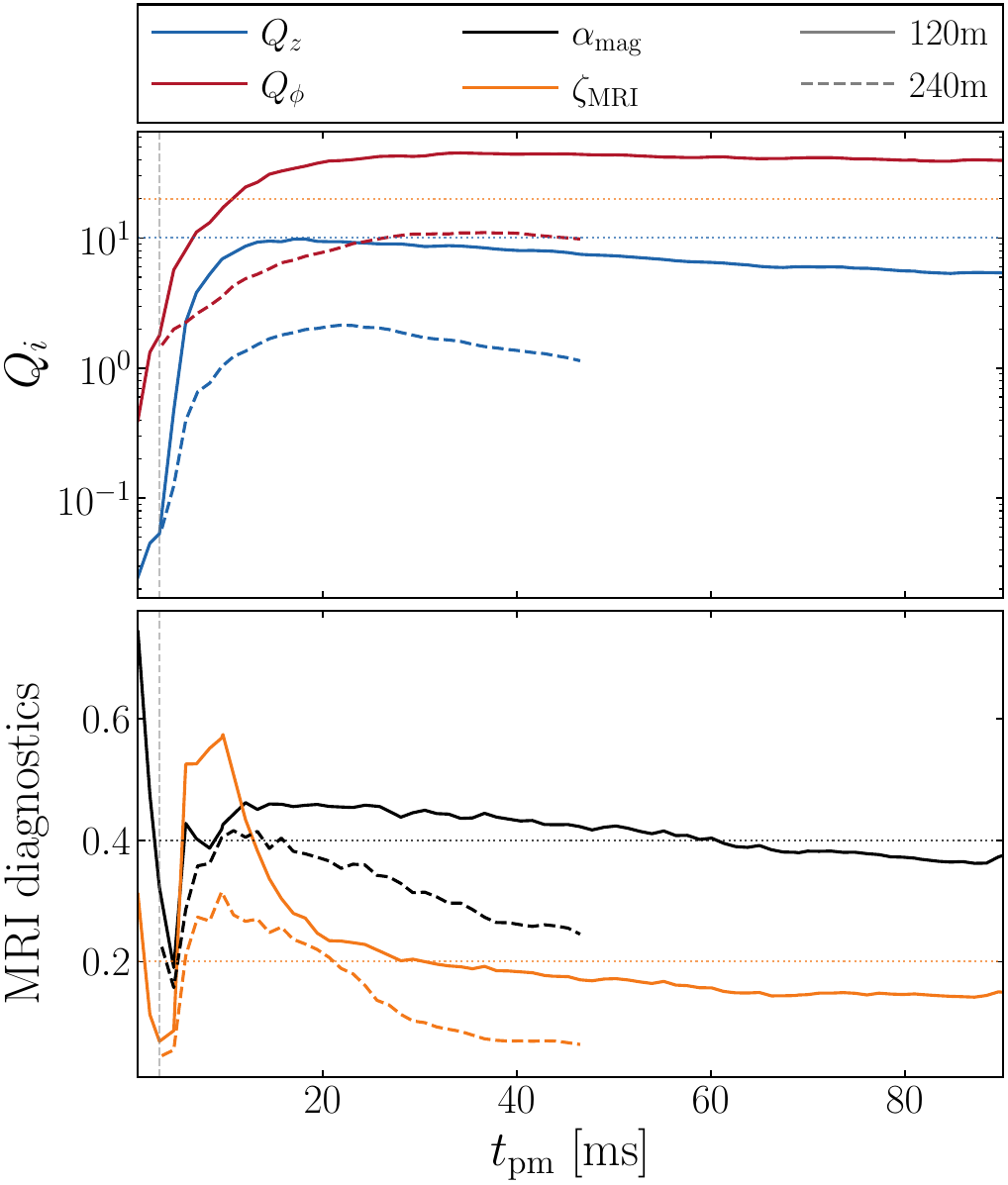}
    \caption{Top: Mass-weighted MRI quality factors $Q_z$ (blue),
    and $Q_\phi$ (red) for both resolutions. Bottom: Turbulence diagnostics
    $\alpha_\mathrm{mag}$ (black) and $\zeta_\mathrm{MRI}$
    (orange); see text below for the definitions. The colored horizontal lines mark the threshold values
    characteristic of resolved
    MRI turbulence for each quantity~\cite{Hawley:2011tq,Hawley:2013lga}. As before, the dashed vertical line denotes the point
    of refinement.}
 \label{fig:mri}
\end{figure}

To assess whether the MRI is captured, we follow~\cite{Hawley:2011tq,Sorathia:2011uk,Hawley:2013lga} and
determine how well the wavelength of the fastest-growing MRI mode is resolved, together with diagnostics
of the turbulent field geometry. The fastest-growing mode along direction $i\in\{z,\phi\}$ is given by
\be
  \lambda_{\mathrm{MRI},i}=\frac{2\pi}{\Omega}\frac{|b_i|}{\sqrt{\rho h+b^2}},
\ee
where $b_z$ and $b_\phi=(-yb_x+xb_y)/R$ are the comoving magnetic field components, $\Omega=(xv^y-yv^x)/R^2$
is the local coordinate angular velocity, and $R$ is the cylindrical radius. The quality factors are defined
as $Q_i=\langle\lambda_{\mathrm{MRI},i}/\Delta
x\rangle_{\mathcal{D}_\mathrm{MRI}}$, with $\Delta x$ being the local
grid spacing and $\langle...\rangle_{\mathcal{D}_\mathrm{MRI}}$ the mass-weighted
average over the MRI active domain,
\be
{\mathcal{D}_\mathrm{MRI}}=\mathcal{D}\cap\{\partial_R\Omega<0\}.\non
\ee
We complement the quality factors with the ratio of the Maxwell stress to the magnetic pressure
\be
\alpha_\mathrm{mag}=-\frac{2\langle B_RB_\phi\rangle_{\mathcal{D}_\mathrm{MRI}}}{\langle B^2\rangle_{\mathcal{D}_\mathrm{MRI}}},
\ee
and the ratio $\zeta_\mathrm{MRI}=\langle B_R^2
\rangle_{\mathcal{D}_\mathrm{MRI}}/\langle
B_\phi^2\rangle_{\mathcal{D}_\mathrm{MRI}}$~\cite{Hawley:2011tq,Sorathia:2011uk},
where $B^i$ is the undensitized Eulerian magnetic field,
with $B_R$ and $B_\phi$ its cylindrical components. For a resolved MRI turbulence, local and global studies
(such as high-resolution shearing box simulations) find $\alpha_\mathrm{mag}\approx 0.4$ and
$\zeta_\mathrm{MRI}\approx 0.2$~\cite{Hawley:2011tq,Hawley:2013lga}.

Figure~\ref{fig:mri} summarizes the diagnostics defined above. In the 120m run, $Q_z$ peaks at $\approx 10$
after the transient magnetic field amplification phase. It then declines slowly, and reaches $\approx 5.4$
at $t_\mathrm{pm}\approx90\,\mathrm{ms}$, while $Q_\phi\simeq40$ from $t_\mathrm{pm}\approx20\,\mathrm{ms}$
onward. Although $Q_z$ stays at or below the nominal threshold, a well-resolved azimuthal direction with
$Q_\phi\gtrsim25$ has been shown to compensate for a lower vertical quality
factor~\cite{Sorathia:2011uk,Hawley:2013lga}. The decline of $Q_z$ does not reflect a lack of resolution
(since the grid stays unchanged), but rather points to the evolution of the vertical field itself, see
Fig.~\ref{fig:magf}. The field becomes increasingly toroidal which is confirmed by the turbulence
diagnostics.

After the field amplification and until $t_\mathrm{pm}\approx 60\,\mathrm{ms}$, we find $\alpha_\mathrm{mag}\gtrsim 0.4$,
and $\zeta_\mathrm{MRI}\gtrsim 0.2$
until $t_\mathrm{pm}\leq 30\,\mathrm{ms}$, in agreement with the values for resolved MRI turbulence. The 240m run,
on the other hand, never exceeds $Q_z\approx 2.1$ and $Q_\phi\approx 11$. After a brief amplification phase it reaches
$\alpha_\mathrm{mag}\lesssim 0.37$ and quickly decays thereafter. We therefore consider the 120m run to be
MRI resolved until $t_\mathrm{pm}\lesssim40\,\mathrm{ms}$ when all the diagnostics are aligned and only
marginally resolved afterward. Since the field decays faster in the 240m run, numerical dissipation is a
likely explanation for the late-time decay of the poloidal field, and the late-time field strengths
of the 120m run should be regarded as lower limits.

For comparison, the model Q4B3e15 of~\cite{Hayashi:2022cdq} uses the same field strength on a coarser grid.
It reaches comparable quality factors at much later times. Their increase at later times reflects an amplification phase that is prolonged  by the coarser grid, whereas our magnetic field
saturates within ${\sim}10\,\mathrm{ms}$ with disk refinement.

\begin{figure}[t]
  \centering
    \includegraphics[width=\columnwidth]{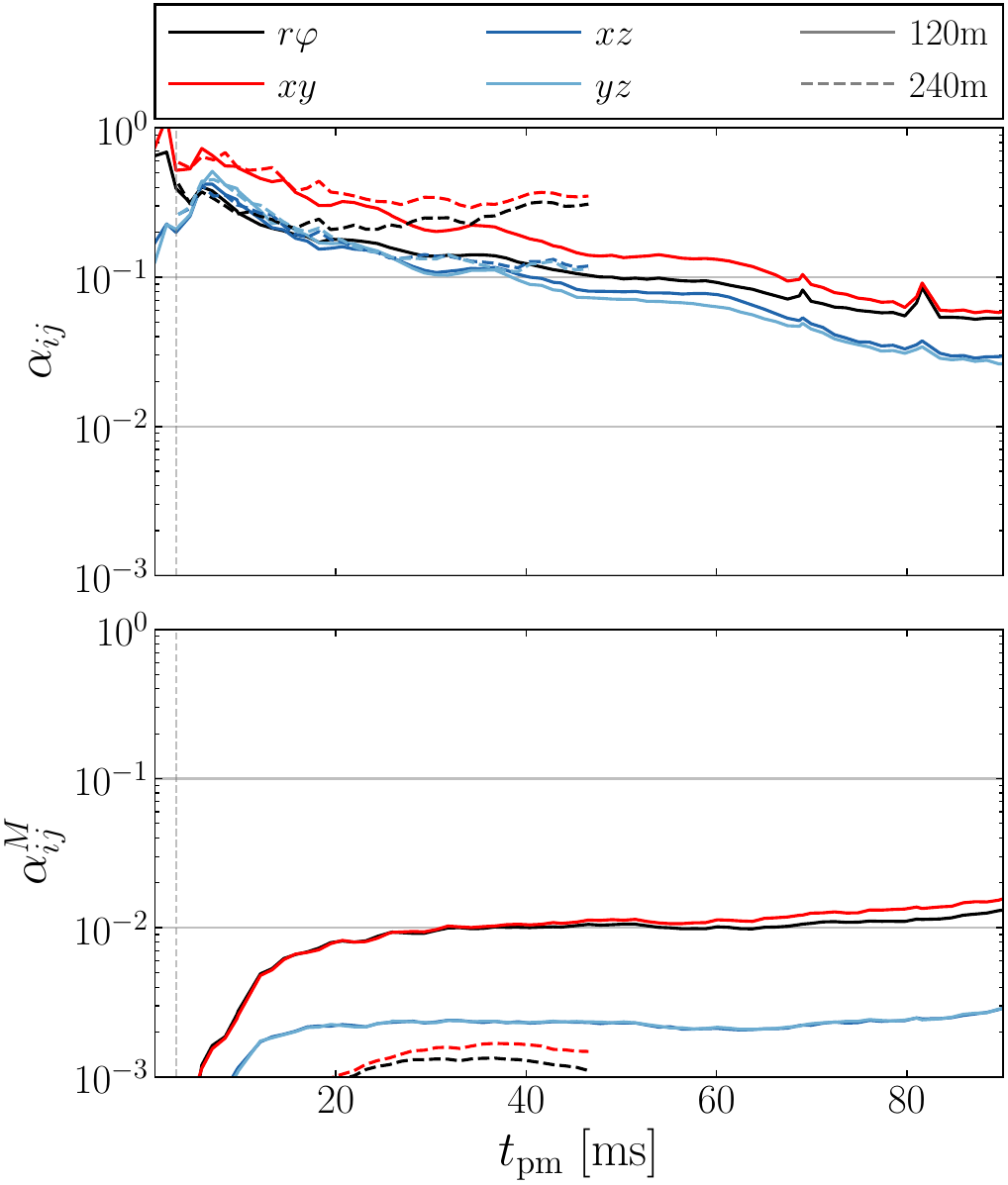}
    \caption{Evolution of the effective viscosity parameters for the 120m (solid) and 240m (dashed) runs.
    Top: Components $\alpha_{ij}$ of the total anisotropic stress, normalized by the gas pressure.
    Bottom: Maxwell contribution $\alpha_{ij}^M$. Colors denote the components $ij\in\{r\varphi,xy,xz,yz\}$.
    As before, the dashed vertical line denotes the point of refinement.}
 \label{fig:effvisc}
\end{figure}

Similar to~\cite{Hayashi:2022cdq}, we analyze the effective viscosity tensor defined by
\be\label{equ:alphaRphi}
  \alpha_{ij}:=\left\langle \left|\frac{\rho h\hat{u}_i\hat{u}_j-b_ib_j}{P}\right| \right\rangle_{\mathcal{D}},
\ee
i.e. the ratio of the magnetohydrodynamical anisotropic stress to the pressure, as well as the ratio
of the Maxwell stress to the pressure
\be
  \alpha_{ij}^M:=\left\langle\left|\frac{b_ib_j}{P}\right|\right\rangle_{\mathcal{D}},
\ee
where $P$ is the gas pressure, and $b_i$ is the comoving magnetic field component. The fluctuations $\hat{u}_i$
associated with turbulent motion in~\cite{Hayashi:2022cdq} were defined by subtracting the time-averaged mean flow, where here instead we choose a
mass-weighted azimuthal average in cylindrical coordinates which is equivalent for a statistically
axisymmetric, quasi-stationary disk (a fixed point $(R,\phi,z)$ samples every azimuthal phase of the
turbulence within one orbit; a time average of orbital period $T$ then equals the azimuthal average
at the same $(R,z)$). In our case the definition becomes $\hat{u}_a=u_a-\bar{u}_a(R,z/R)$ for
$a\in\{R,\hat{\phi},z\}$ with
\begin{align}
  u_R&=\frac{xu_x+yu_y}{R},\\
  u_{\hat{\phi}}&=\frac{-yu_x+xu_y}{R},\\
  u_z&=u_z,\\
  \bar{u}_a(R_k,\zeta_l)&=\frac{\sum_{c\in B_{kl}\cap \mathcal{D}}\rho W\sqrt{\gamma}\Delta V u_a}{\sum_{c\in B_{kl}\cap \mathcal{D}}\rho W\sqrt{\gamma}\Delta V},
\end{align}
where $B_{kl}$ are logarithmic bins in $R$, and $\zeta=z/R\in[-1,1]$ linear bins. The Cartesian fluctuations
follow from a pointwise rotation. $\langle...\rangle_{\mathcal{D}}$ is the average over
the defined disk region above.

In Fig.~\ref{fig:effvisc} we show the evolution of the components $ij\in\{r\varphi, xy, xz, yz\}$ for
both $\alpha_{ij}$ and $\alpha_{ij}^M$. Ref.~\cite{Hayashi:2022cdq} discusses that in the phase where the disk
is still in a non-axisymmetric state, the value of $\alpha_{ij}$ cannot be evaluated properly. While for their
long-term simulations, unphysical values $\alpha_{ij}>\mathcal{O}(0.1)$ persist up to ${\sim}100\,\mathrm{ms}$
post-merger, our values cross this threshold much earlier around $t_\mathrm{pm}\approx 40\,\mathrm{ms}$. At this
point we reach values that compare to the usually used alpha-viscous parameter in accretion
disk models~\cite{Shakura:1972te,Hawley1998,Chen:2006rra}. In contrast to~\cite{Hayashi:2022cdq}, we find the
Reynolds part of the stress to dominate over the Maxwell stress. We want to emphasize that this is not a
direct contradiction. The late-time trend of $\alpha_{ij}^M$ indicates an increase in the Maxwell stress while
simultaneously the Reynolds stress decreases. Our magnetic field seed matches their weakest model which
takes around
${\sim}200\,\mathrm{ms}$ at lower resolution for magnetic field amplification to kick in. In our case we
reach an MRI-resolved regime due to the increased resolution at the same seed (see Sec.~\ref{sec:mri}), but not
enough time has passed for the Maxwell stress to become the dominant contribution.

\subsection{Parker instability}
\label{sec:parker}

\begin{figure}[t]
  \centering
    \includegraphics[width=\columnwidth]{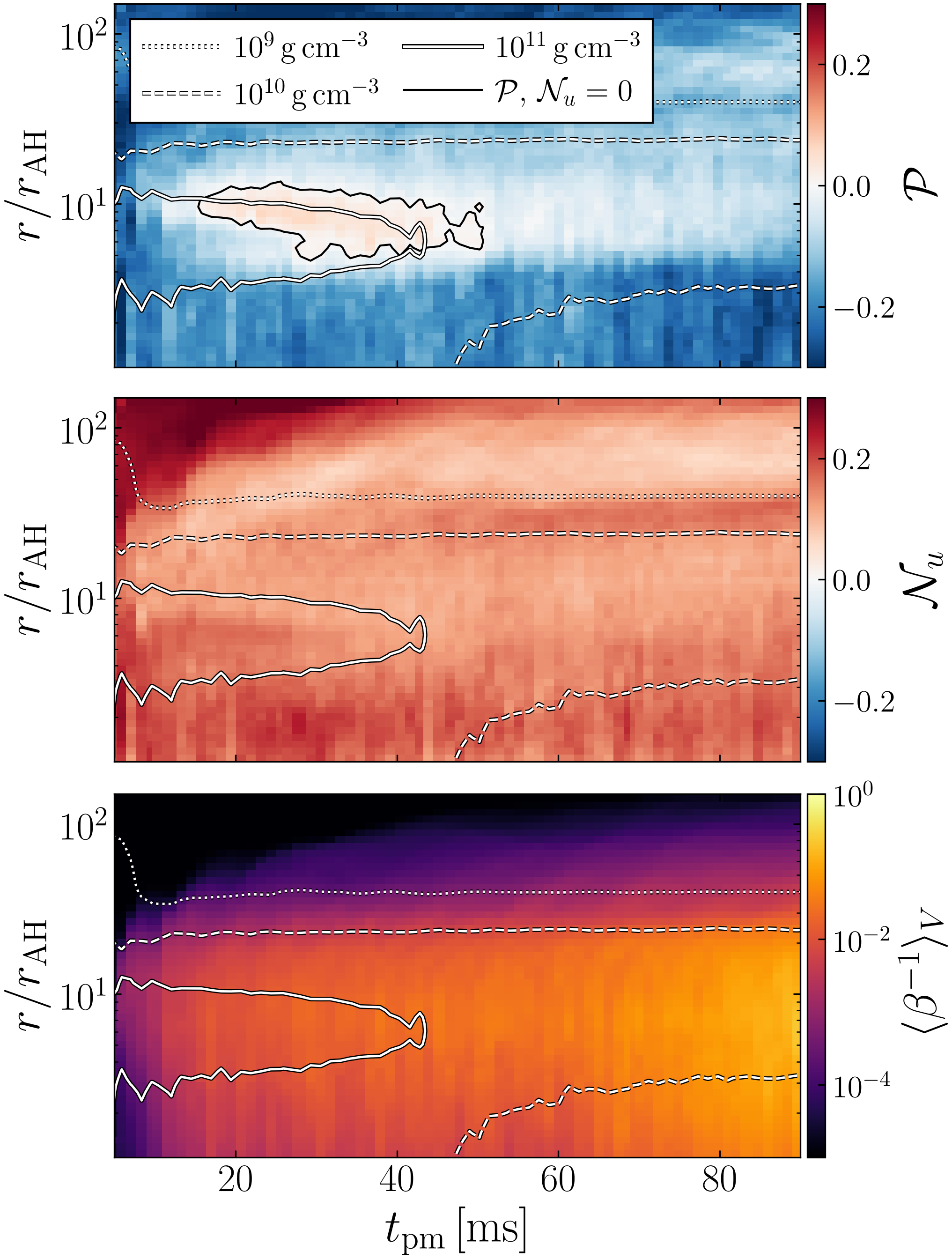}
    \caption{Spacetime diagrams of the Parker criterion $\mathcal{P}$ (top) and the undular Newcomb
    criterion $\mathcal{N}_u$ (middle), shown as proper-volume-weighted medians in spherical shells around the BH
    over all polar angles. The bottom panel shows the volume-averaged inverse plasma beta parameter $\langle\beta^{-1}\rangle_V$
    in the same shells. The radius is given in units of the coordinate radius of the apparent horizon $r_\mathrm{AH}$.
    Both criteria indicate instability when negative. Black lines mark $\mathcal{P}=0$ and $\mathcal{N}_u=0$.
    White lines are the shell-averaged rest-mass density contours at $10^9$, $10^{10}$, and $10^{11}\,\mathrm{g\,cm^{-3}}$.}
 \label{fig:parker}
\end{figure}

Following the saturation of the MRI, the field in the disk is predominantly toroidal
(Sec.~\ref{sec:magfields}), and a
horizontal field that carries part of the weight of a stratified atmosphere is unstable to the undular
Parker instability~\cite{Parker:1966,Newcomb:1961}. The instability lifts loops of toroidal flux out of
the midplane into the corona~\cite{Miller:1999ix}, where they can be advected onto the BH or open up into a
magnetically dominated funnel. This converts toroidal into poloidal field and reorganizes the large-scale
magnetic field structure. In long-term simulations of binary neutron star merger remnants~\cite{Jiang:2025ijp}
the onset of the Parker instability was identified as the precursor of the emergence of a magnetically
dominated polar outflow. Here we test whether the remnant disk of our simulation is Parker unstable.

Following~\cite{Jiang:2025ijp}, we evaluate the Parker criterion
\be
  \mathcal{P}=\Gamma_\mathrm{bg}-1-\frac{\beta^{-1}\left(1+2\beta^{-1}\right)}{2+3\beta^{-1}},\qquad
  \Gamma_\mathrm{bg}=\frac{\partial_n\ln P}{\partial_n\ln\rho},\label{equ:parker}
\ee
where $\beta$ is the plasma beta parameter and $\partial_n=\mathrm{sgn}(z)\,\hat{z}\cdot\nabla$ is
the derivative away from the disk midplane. The plasma is unstable where $\mathcal{P}<0$. Eq.~\eqref{equ:parker}
is Parker's result for an isothermal atmosphere with uniform $\beta$~\cite{Parker:1966}, in which the
adiabatic index of the perturbation is replaced by the logarithmic slope $\Gamma_\mathrm{bg}$ of the
background. The two coincide only for an isothermal, uniform-$\beta$ background. For $\Gamma_\mathrm{bg}<1$,
the criterion indicates instability even for negligible magnetic field strengths. It is therefore necessary
to complement $\mathcal{P}$ with the general local criterion of~\citet{Newcomb:1961}.

The criterion of \citet{Newcomb:1961} applies to undular modes in a
plane-parallel atmosphere with a horizontal field of fixed direction
and arbitrary profiles of
$\rho$, $P$, and $b$ under adiabatic perturbations with $\Gamma_1=(\partial\ln P/\partial\ln\rho)_s$. These modes
are unstable where the density falls more slowly with height than that of an adiabatically displaced
parcel. Assuming magnetohydrostatic
balance, we can write the criterion as
\be
  \mathcal{N}_u=\frac{A-G}{|A|+|G|},\quad A=-\partial_n\ln\rho,\quad
  G=-\frac{\partial_n\left(P+b^2/2\right)}{\Gamma_1\,P},\label{equ:newcomb}
\ee
so that $\mathcal{N}_u\in[-1,1]$ and the plasma is unstable for $\mathcal{N}_u<0$. For $b\to0$,
Eq.~\eqref{equ:newcomb} reduces to the Schwarzschild criterion for
convection~\cite{Schwarzschild:1906,Kippenhahn:2012}.  A field that carries part of
the weight increases $G$, which allows instability in a convectively
stable gas.

We evaluate both criteria
cell-by-cell after smoothing the fields over $3^3$ cells. We then compute proper-volume-weighted
medians in spherical shells around the BH,
and indicate them with $\langle...\rangle_V$. Volume weighting is beneficial here, because mass-weighting
would be dominated by the midplane, where $\partial_n\ln\rho\to0$.

Figure~\ref{fig:parker} shows the spacetime-diagram of the criteria $\mathcal{P}$ and $\mathcal{N}_u$, as well as
$\langle\beta^{-1}\rangle_V$. It is evident that $\mathcal{P}$ alone indicates instability almost everywhere in
the diagram. As discussed above, this is not of magnetic origin. Looking at $\langle\beta^{-1}\rangle_V$ confirms
this, since $\mathcal{P}<0$ even at low values of the inverse plasma beta parameter $\beta^{-1}$. The vertical structure of the
disk offers an explanation: between spherical shells with radii $20$ and $90\,\mathrm{km}$ from the BH, we find
$\Gamma_\mathrm{bg}\approx0.85$--$0.95$, so the first term of Eq.~\eqref{equ:parker} is negative
independently of the magnetic field. There is only one region inside the dense core where $\mathcal{P}\gtrsim0$,
and where consequently $\Gamma_\mathrm{bg}\approx1$.

The Newcomb criterion, on the other hand, tells a different
story. It indicates that most of the disk is convectively stable at all times and radii, because
$\Gamma_\mathrm{bg}\approx0.9$ lies well below $\Gamma_1\approx1.37$--$1.40$. There is a certain fraction
that has $\mathcal{N}_u<0$, which however stays constant in time and radius, although the inverse plasma beta
parameter $\beta^{-1}$ is increasing. It therefore likely reflects turbulence and the departure from the
hydrostatic balance rather than magnetic buoyancy.

An estimate of the magnetization required for
instability supports the last conclusion. Writing $\partial_n(b^2/2)=\kappa\,\beta^{-1}\partial_n P$,
Eq.~\eqref{equ:newcomb} becomes negative for $\kappa\beta^{-1}\gtrsim\Gamma_1/\Gamma_\mathrm{bg}-1\approx0.5$,
i.e. $\beta^{-1}\gtrsim0.5$ for $\kappa\sim1$. In our case, the bulk of the disk stays about an order
of magnitude below that threshold and we can conclude that the disk is Parker stable during the
entirety of the simulation. We note that both criteria are local, Newtonian, and derived for a
plane-parallel, non-rotating atmosphere in magnetohydrostatic equilibrium. They neglect rotation and
shear, which modify the growth rates and the unstable wavelengths of the undular modes~\cite{Foglizzo:1994tr,
Foglizzo:1995zt},
as well as the curvature of the field lines and relativistic corrections close to the BH. In addition, the
turbulent disk is only approximately in hydrostatic balance. Nevertheless, these criteria still provide
robust indicators of whether magnetic buoyancy is present in the remnant disk.

The absence of the Parker instability has direct consequences for the later analysis. Without buoyant transport,
no fresh magnetic flux is supplied from the disk to the polar regions of the BH. As we show below, this is
reflected in a constant magnetic flux (Sec.~\ref{sec:MAD}) and in a baryon-loaded weakly magnetized funnel (Sec.~\ref{sec:jet}).

\subsection{Can the disk reach a MAD state?}
\label{sec:MAD}

\begin{figure}[t]
  \centering
    \includegraphics[width=\columnwidth]{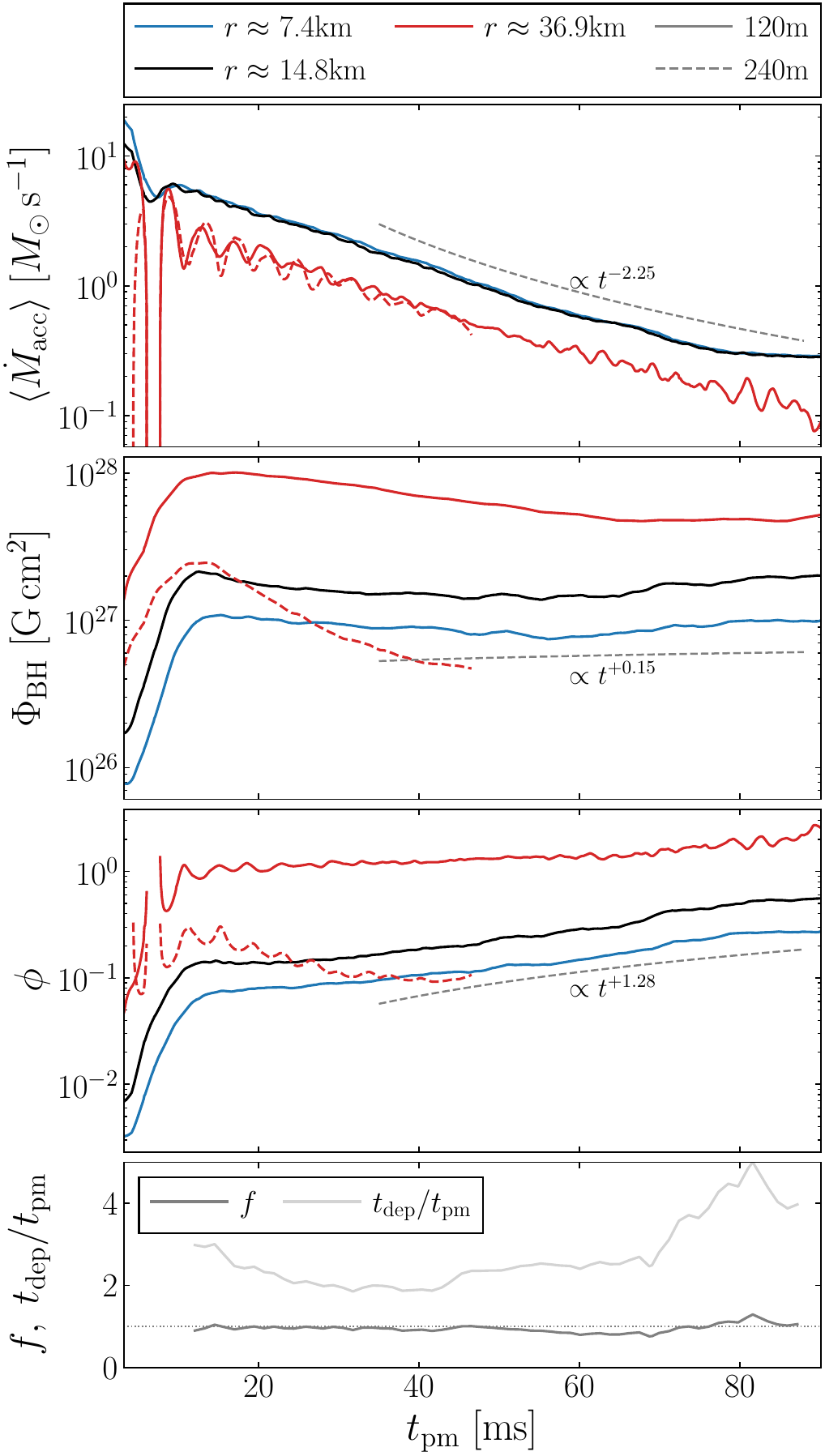}
    \caption{MAD analysis at extraction radii $r\in\{7.4,14.8,36.9\}\,\mathrm{km}$ for both resolutions.
    Quantities are smoothed with a $5\,\mathrm{ms}$ running mean. First row: Average accretion rate through the
    surfaces. Second row: Magnetic flux through the BH horizon. Third row: Dimensionless magnetic flux.
    Fourth row: Accretion fraction $f=\dot{M}_\mathrm{BH}/|\dot{M}_\mathrm{disk}|$ and the ratio of the
    disk-depletion time and the post-merger time $t_\mathrm{dep}/t_\mathrm{pm}$ for
    the 120m run at the innermost surface ($\sim7.4\,\mathrm{km}$).}
 \label{fig:mad}
\end{figure}

Past studies have indicated the possibility of reaching a MAD state over long-enough
timescales~\cite{Hayashi:2022cdq,Izquierdo:2025tir}. Since the dynamical evolution of the remnant disk
is determined by the interplay between cooling, neutrino absorption and GRMHD instabilities and turbulence, we investigate if these arguments hold up.
We measure the magnetic flux threading the coordinate radii $r\in\{7.4,14.8,36.9\}\,\mathrm{km}$
centered on the BH, defined by
\be
  \Phi_\mathrm{BH} = \frac{1}{2}\oint |B^r|\sqrt{\gamma}\,\mathrm{d}A,
\ee
together with the dimensionless magnetic flux
\be
  \phi=\frac{\Phi_\mathrm{BH}}{\sqrt{\dot{M}_\mathrm{BH}r_g^2}},\label{equ:phi}
\ee
where $\dot{M}_\mathrm{BH}=\langle \dot{M}_\mathrm{acc}\rangle$ is the accretion rate through the same sphere
and $r_g=GM_\mathrm{BH}/c^2=M_\mathrm{BH}$
in the adopted geometric units. While our evolution uses Heaviside--Lorentz units for the magnetic field,
we report $\Phi_\mathrm{BH}$ and $\phi$ in Gaussian units, i.e.
$\Phi_\mathrm{BH}^\mathrm{G}=\sqrt{4\pi}\,\Phi_\mathrm{BH}^\mathrm{HL}$, to allow for a direct comparison with
the literature. In these units a MAD state corresponds to $\phi\gtrsim\phi_\mathrm{MAD}\approx50$~\cite{Tchekhovskoy:2011a}.
Both quantities, including the accretion rate are smoothed with a $5\,\mathrm{ms}$
running mean to establish trends.

Simulations of post-merger accretion disks consistently find that the BH accumulates the available large-scale
flux within $\sim10$--$20\,\mathrm{ms}$ after merger, after which $\Phi_\mathrm{BH}$ remains approximately
constant~\cite{Christie:2019lim,Hayashi:2022cdq,Gottlieb:2023est,Gottlieb:2023sja,Izquierdo:2025tir}. The
dimensionless flux then grows only because the accretion rate declines, $\phi\propto \dot{M}_\mathrm{BH}^{-1/2}$
until it saturates at $\phi_\mathrm{MAD}$~\cite{Christie:2019lim,Gottlieb:2023est}. As shown in Fig.~\ref{fig:mad},
the 120m run follows the same pattern. Once the disk becomes axisymmetric, $\Phi_\mathrm{BH}$ stays roughly
constant and $\phi$ only grows because the accretion rate onto the BH drops. This is consistent with the
Parker instability analysis of Sec.~\ref{sec:parker}. Without buoyant transport from the disk, no fresh
flux is advected onto the BH. The central question therefore is: how much of
the disk is accreted once the disk reaches the MAD state?

\begin{figure}[t]
  \centering
    \includegraphics[width=\columnwidth]{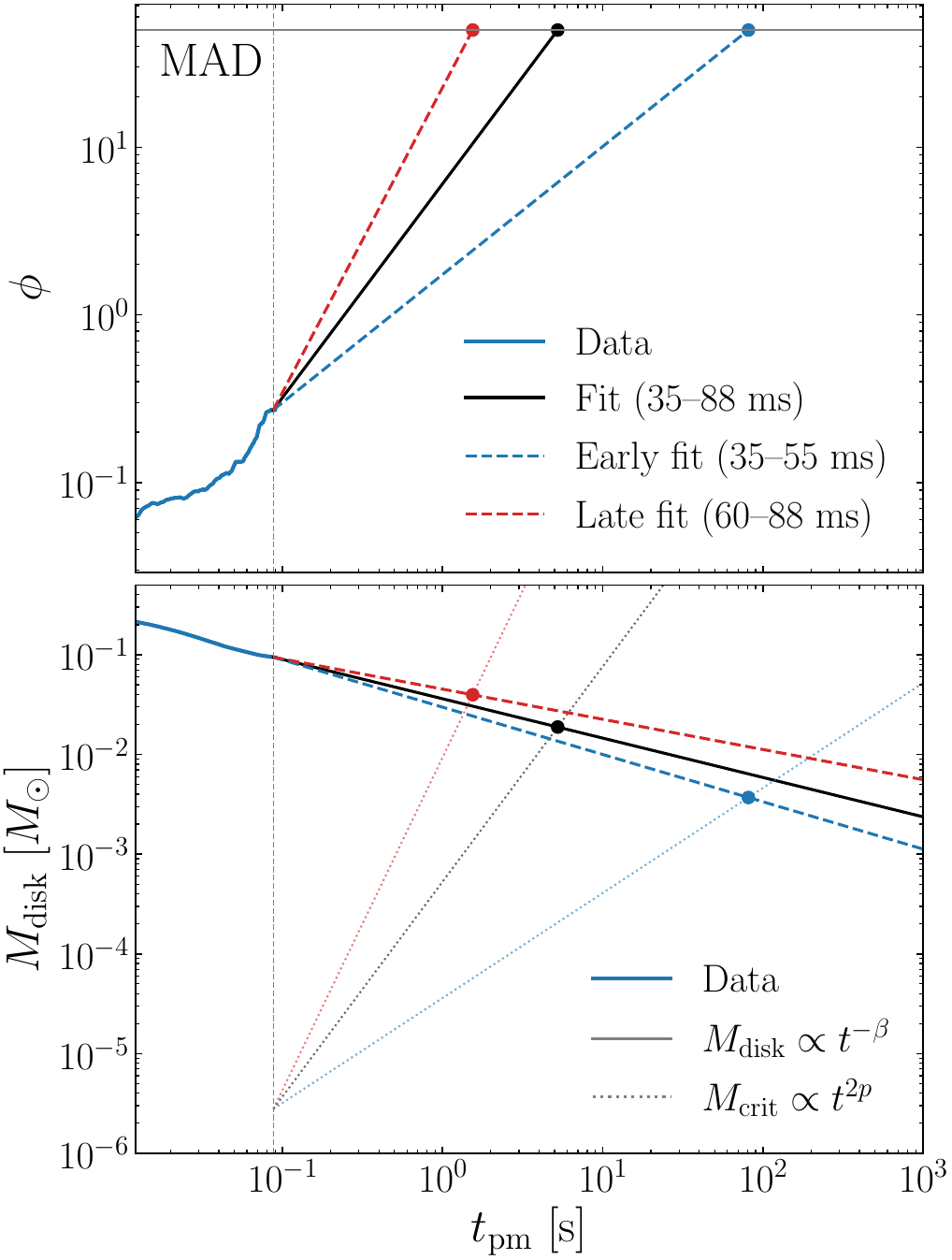}
    \caption{Extrapolation of the dimensionless magnetic flux and the disk mass using different fitting windows.
    Top: Evolution of the dimensionless magnetic flux over time continued from the data. Bottom: Similar
    evolution for the disk mass. Dotted lines denote the critical mass evolution. Where disk and
    critical mass cross, a MAD state is reached. The gray dashed vertical line in both panels denotes
    the anchor point.}
 \label{fig:madext}
\end{figure}

To answer this question, we fit power laws $\Phi_\mathrm{BH}\propto t^{a}$, $\dot{M}_\mathrm{BH}\propto t^m$,
and $M_\mathrm{disk}\propto t^{-\beta}$~\cite{Metzger:2008av} over the quasi-stationary phase
$t_\mathrm{pm}=35$--$88\,\mathrm{ms}$, after the disk has become axisymmetric (see Sec.~\ref{sec:dyn}).
Substituting these relations into Eq.~\eqref{equ:phi} reveals the scaling $\phi\propto t^{q}$ with $q=a-m/2$,
and anchoring this at the last
available data point $(t_0,\phi_0,M_0)$ gives
\begin{align}
  t_\mathrm{MAD}&=t_0\left(\frac{\phi_\mathrm{MAD}}{\phi_0}\right)^{1/q},\label{equ:tmad}\\
  M_\mathrm{disk}(t_\mathrm{MAD})&=M_0\left(\frac{\phi_0}{\phi_\mathrm{MAD}}\right)^{\beta/q}.
\end{align}
These relations follow from a simple proportionality argument that links $\phi$ to the disk mass, its
depletion time, and the accreted fraction of the disk mass loss. We derive them in App.~\ref{app:mad},
together with the critical disk mass below which a MAD state becomes possible. With $t_0=87.7\,\mathrm{ms}$,
$\phi_0=0.27$, and $M_0=0.094\,M_\odot$ (slightly before the end of the simulation due to the running mean),
the fit gives $t_\mathrm{MAD}\approx5\,\mathrm{s}$ and $M_\mathrm{disk}(t_\mathrm{MAD})\approx 0.019\,M_\odot$,
see Fig.~\ref{fig:madext}. A strictly constant flux $\Phi_\mathrm{BH}$ as found in the literature, gives
$t_\mathrm{MAD}\approx9\,\mathrm{s}$. Restricting the fitting window to $35$--$55\,\mathrm{ms}$ or
$60$--$88\,\mathrm{ms}$ brackets $t_\mathrm{MAD}\approx 1.5$--$80\,\mathrm{s}$ and
$M_\mathrm{disk}(t_\mathrm{MAD})\approx 0.004$--$0.04\,M_\odot$, i.e. $\approx2$--$16\%$ of the initial disk mass
(Fig.~\ref{fig:madext} and Table~\ref{tab:mad}).

These estimates assume that the disk keeps losing mass mostly through accretion, which for our simulations is the
case, see bottom panel of Fig.~\ref{fig:mad}. With the scaling for the accretion rate, however, the
accretion rate drops below the ignition rate of neutrino cooling, $\sim10^{-2}$--$10^{-1}\,M_\odot\,\mathrm{s}^{-1}$~\cite{Chen:2006rra}
(see Sec.~\ref{sec:belo}), at $t_\mathrm{pm}\approx0.2$--$0.3\,\mathrm{s}$ well
before $t_\mathrm{MAD}$ in all cases.
The disk then becomes fully advective, and outflows unbind a substantial fraction of the remaining
mass~\cite{Metzger:2008jt,Fernandez:2013tya,Siegel:2017jug,Fernandez:2018kax}. This lowers the accreted fraction
and accelerates the growth of $\phi$ (App.~\ref{app:mad}), but only because less of the disk reaches the
BH. A MAD state, if it forms, would thus develop only after most of the disk has been accreted or
ejected.

Note that $\langle\beta^{-1}\rangle_V$ (Fig.~\ref{fig:parker}) keeps increasing, because the disk loses mass while the
magnetic energy stays roughly constant (Sec.~\ref{sec:magfields}). If this trend continues, the
disk may become Parker unstable on timescales of $\mathcal{O}(\mathrm{s})$. This would provide a
channel for fresh flux to reach the horizon and could shorten $t_\mathrm{MAD}$. These timescales
are comparable with prior studies reporting the emergence of a polar Poynting
flux~\cite{Hayashi:2021oxy,Hayashi:2022cdq} and with the breakout times found for BNS
remnants~\cite{Jiang:2025ijp}.

\section{Ejecta}
\label{sec:ejec}

\begin{figure*}[t]
  \centering
    \includegraphics[width=\textwidth]{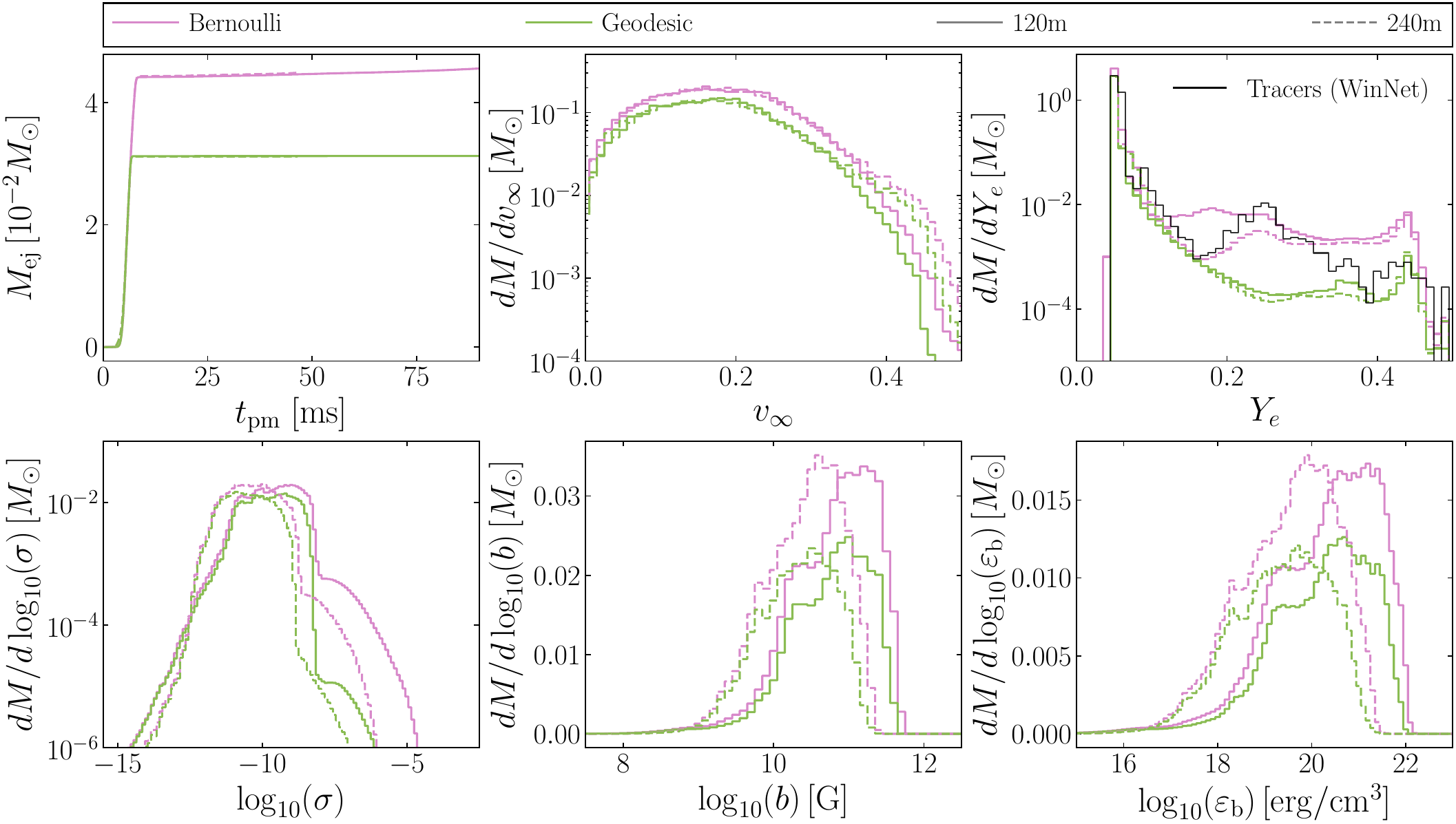}
    \caption{Ejecta analysis based on the Bernoulli (pink) and geodesic (green) criteria for both resolutions.
    Top left: Cumulative ejecta mass scaled by a factor of $10^{-2}$.
    Top middle: Mass histogram as a function of the ejecta velocity.
    Top right: Mass histogram as a function of the electron fraction $Y_e$. The black line shows the tracer 
    histogram for the 120m run (Bernoulli-unbound; $Y_e$ from \texttt{WinNet} at the last outward crossing of the extraction sphere).
    Bottom left: Mass histogram as a function of the magnetization.
    Bottom middle: Mass histogram as a function of the comoving magnetic field strength.
    Bottom right: Mass histogram as a function of the magnetic energy density.
    In all mass histograms, the terminal
    time is different, i.e. $t_\mathrm{pm}\approx 45\,\mathrm{ms}$, and $t_\mathrm{pm}\approx 90\,\mathrm{ms}$
    for the 240m and 120m run, respectively. Since there is only little mass driven by winds, the difference
    between times is negligible.}
 \label{fig:ejec}
\end{figure*}

Around ${\sim}10^{-2}\,M_\odot$ of mass gets unbound at merger via dynamical mass ejection. We start by  
investigating the properties of the ejected mass in Sec.~\ref{sec:prop}. Using \texttt{WinNet}, we then characterize the 
nucleosynthesis yields and compare the results with the abundances of some metal-poor stars in Sec.~\ref{sec:nucleo}. 
Lastly, we compute the kilonova light curves in Sec.~\ref{sec:kilo}.

\subsection{Outflow properties}
\label{sec:prop}
Figure~\ref{fig:ejec} summarizes the properties of the matter that becomes unbound through a coordinate sphere at
$r\approx 443\,\mathrm{km}$. We flag a fluid element as unbound with two commonly used criteria:
the geodesic criterion $u_t<-1$, and the Bernoulli criterion $hu_t<-h_\mathrm{min}$ which still
includes enthalpy that can be converted into kinetic energy~\cite{Kastaun:2014fna,Foucart:2021ikp}.
Almost the entire outflow is of
dynamical nature, i.e. from the tidal ejection during the disruption phase~\cite{Foucart:2014nda,
Kyutoku:2015gda,Kawaguchi:2016ana,Kruger:2020gig}. By the geodesic criterion
we find a cumulative ejecta mass of $M_\mathrm{ej}\simeq3.1\times10^{-2}\,M_\odot$, and by the
Bernoulli criterion $M_\mathrm{ej}\simeq4.4\times10^{-2}\,M_\odot$ at $t_\mathrm{pm}=10\,\mathrm{ms}$ (see
top left panel of Fig.~\ref{fig:ejec}). The difference between both criteria comes from the fact that the
Bernoulli criterion also includes the marginally bound part of the tidal tail that has the potential
to become unbound. After the dynamical phase, i.e. after $t_\mathrm{pm}\geq 10\,\mathrm{ms}$ the cumulative
ejecta levels off, which based on the geodesic criterion is the case until the end of the simulation. The
Bernoulli criterion however shows a slight increase in mass crossing the extraction sphere, which can
be attributed to secular, magnetically and neutrino-driven outflow. After the dynamical phase until the
end of the simulation for the 120m run, the secular ejecta add $\sim1\times 10^{-3}\,M_\odot$
to the total ejecta mass. Longer simulations would be required to observe stronger secular outflows.

The middle and rightmost panels in the upper row of Fig.~\ref{fig:ejec} depict the mass histogram as a
function of the
asymptotic ejecta velocity and the electron fraction $Y_e$, respectively. The former is defined by
\be
  v_\infty = \sqrt{1-\Gamma_\infty^{-2}},
\ee
where $\Gamma_\infty=-hu_t/h_\mathrm{min}$ is the terminal Lorentz factor assuming that the entirety of
the internal energy is converted into kinetic energy of the ejecta in the far-zone. The velocity distribution
peaks at mildly relativistic speeds, with a mass-weighted mean of $\langle v_\infty\rangle\approx 0.18$, and a tail
extending from $v_\infty\approx0.3$ up to ${\approx}0.5$ that contains
${\approx}(4$--$5)\times10^{-3}\,M_\odot$, i.e.\ ${\sim}10\%$ of the
Bernoulli ejecta. We attribute the differences between resolutions at velocities
$v_\infty\geq 0.35$ to spurious ejecta that are ejected at merger mainly as neutron-rich material.

As shown in previous studies, the electron-fraction distribution
is very neutron-rich, where here it peaks around $\langle Y_e\rangle\approx0.06$, as expected
for a tidal tail that never passes through hot remnant matter~\cite{Foucart:2014nda,Kyutoku:2017voj,
Hayashi:2022cdq}. More than 98\% of the mass
has $Y_e<0.25$. Since the two simulations have different evolution lengths, we can attribute the additional
mass between $0.1<Y_e<0.3$ for the 120m run evaluated with the Bernoulli criterion to the late-time outflows
of processed material, part of which is counted more than once at the extraction sphere (see below). 
Refs.~\cite{Hayashi:2021oxy,Hayashi:2022cdq} showed that over longer timescales
there is significant mass that crosses the extraction spheres due to secular ejecta of processed
material.

The tracers of Sec.~\ref{sec:nucleo} provide an independent check of the $Y_e$ distribution. 
The black line in the top right panel of Fig.~\ref{fig:ejec} shows the mass histogram of the 
Bernoulli-unbound ejecta tracers for the 120m run at their last outward crossing of the extraction sphere, with 
$Y_e$ taken from the nuclear reaction network \texttt{WinNet}. It should be directly compared with the solid pink line in the same panel. 
The low-$Y_e$ peak agrees with the surface analysis, whereas the tracers carry less mass at $0.12\lesssim Y_e\lesssim 0.22$ 
and $Y_e\gtrsim0.3$. Three differences contribute. First, part of the slow tidal ejecta falls back, is shocked at the disk 
edge and is re-ejected. The surface analysis counts this matter at every crossing, the tracers only once. 
These re-ejected tracers form the small peak at $Y_e\approx0.1$ next to the main peak. They leave the extraction sphere 
for the last time only ${\sim}50\,\mathrm{ms}$ after merger, and by then the $\beta$-decays of the newly formed nuclei, which 
\texttt{WinNet} includes but the simulation does not, have raised their $Y_e$.
Second, the tracers are classified as unbound at the end of their track rather than at the sphere. Third, 
\texttt{WinNet} evolves $Y_e$ independently of the M1 scheme. In the latter, the pair-annihilation 
rates assume that the partner antineutrinos are in equilibrium with the matter (Sec.~\ref{sec:evo}), 
which does not hold in the optically thin outflow. $\nu_e$'s then annihilate with a fictitious $\bar\nu_e$ population, 
which spuriously raises $Y_e$. Post-processing the tracers with \nurates without pair processes removes this shift. The 
$Y_e$ of the high-$Y_e$ tail, mostly secular disk-wind ejecta, is therefore likely overestimated, while the bulk 
of the dynamical ejecta is unaffected.

Additionally, the bottom panels of Fig.~\ref{fig:ejec} show ejecta mass histograms as a function of the magnetization
$\sigma=b^2/\rho$, the comoving magnetic field strength $b$, and the magnetic energy density $\varepsilon_b$.
Across both criteria, we find that the higher resolution run carries more magnetized dynamical ejecta compared
to the lower resolution. This can be explained by the shear layer where the tidal tail wraps around itself,
being better resolved in the simulation with the higher resolution. As a result, magnetic field amplification is larger and the ejecta carry a
larger magnetic field. Over longer timescales this can have an impact on the thermalization of the ejecta and
can possibly affect the nucleosynthesis yields~\cite{Barnes:2016umi,Barnes:2020nfi}.

\subsection{Nucleosynthesis}
\label{sec:nucleo}

We compute the nucleosynthesis in the ejecta of the 120m run by post-processing Lagrangian tracer particles with the nuclear reaction network \texttt{WinNet}~\cite{Winteler:2012hu,Reichert:2023xqy}.
The tracers are integrated backward in time through the velocity field stored on spherical shells between $r\approx220$ and $6050\,\mathrm{km}$~\cite{Jacobi:inprep}.
They are seeded by Monte Carlo sampling of the mass flux through the sphere at $r\approx5900\,\mathrm{km}$ and of the mass between $r\approx300$ and $5900\,\mathrm{km}$ at the final time, $4\times10^4$ tracers in total.
At $r\approx443\,\mathrm{km}$ the tracers reproduce the surface analysis of Fig.~\ref{fig:ejec}, and their net outflow agrees with the geodesic ejecta to $0.3\%$.
As ejecta we select the tracers that are unbound by the Bernoulli criterion at the end of their track.

The simulation temperature of the cold tidal ejecta is not reliable.
The EOS table is interpolated in the total energy density, which is dominated by the rest mass.
In cold matter the interpolation error is therefore as large as the thermal energy.
In the tidal tail the temperature scatters by several GK around $3\,\mathrm{GK}$.
This corresponds to a spurious thermal energy of a few tenths of an MeV per baryon, which is enough to unbind marginally bound matter.
For the cold tidal ejecta, which carry ${\approx}96\%$ of the ejecta mass, we therefore replace the simulation temperature by that of the DD2 isentrope through the first point of the track.
This lowers the Bernoulli ejecta mass to $4.2\times10^{-2}\,M_\odot$.
Excluding a further $1\times10^{-3}\,M_\odot$ that moves inward at the end of its track leaves 30\,945 ejecta tracers with $4.1\times10^{-2}\,M_\odot$.

Along each tracer, \texttt{WinNet} takes the density and the neutrino number fluxes and mean energies of the M1 scheme.
It evolves the temperature itself, including the nuclear energy release and the neutrino losses.
The electron fraction is taken from the simulation only at the start of the track.
We start in nuclear statistical equilibrium (NSE) and switch to the full network below $7\,\mathrm{GK}$.
The tidal ejecta are already colder than this at the innermost shell.
We therefore extend their tracks backward in time by a homologous isentropic compression up to NSE densities.
The entropy of this isentrope follows from the dumped temperature, with a mass-weighted median of $3.6\,k_\mathrm{B}$ per baryon.
Since the tidal ejecta are not shocked, this value is an upper bound.
Starting instead from $s=1\,k_\mathrm{B}$ per baryon changes the final abundances by less than $0.1\,\mathrm{dex}$.
After the end of each track, the network follows a homologous expansion, $\rho\propto t^{-3}$~\cite{Korobkin:2012uy}, up to $1\,\mathrm{Gyr}$.

The network contains 6757 nuclei up to Rg ($Z=111$) with the JINA REACLIB rates and nuclear masses~\cite{Cyburt:2010a}, theoretical weak rates, neutrino absorption on nucleons and neutrino-induced reactions on heavy nuclei~\cite{Sieverding:2018rdt}, and electron screening~\cite{Kravchuk:2014xsa}.
The rates of neutron-induced fission are taken from \citet{Panov:2009yu}, those of $\beta$-delayed fission from \citet{Mumpower:2022jpj}, and those of spontaneous fission from the semi-empirical formula of \citet{Khuyagbaatar:2020vuy}.

Fission fragment distributions and $\beta$-decay rates both affect the ratio of actinides to lanthanides~\cite{Holmbeck:2018xet,Wanajo:2022jgw}.
We therefore compare two sets of nuclear inputs.
The base set uses the fission fragments of \citet{Panov:2001rus} and the $\beta$-decay rates of the REACLIB database, and it is run on all ejecta tracers.
The updated set uses the fragment distributions of \citet{Mumpower:2019uid} for neutron-induced and $\beta$-delayed fission and of \citet{Kodama:1975aff} for spontaneous fission.
It also replaces the REACLIB $\beta$-decay rates by the theoretical rates of \citet{Marketin:2015gya}.
The updated set is run on a representative random subset of 386 tracers.
Two further sets on the same subset separate the effects of the individual inputs (see below).
All four sets will be available in the next release of \texttt{WinNet}, version 1.2.0.

\begin{figure}[t]
  \centering
    \includegraphics[width=\columnwidth]{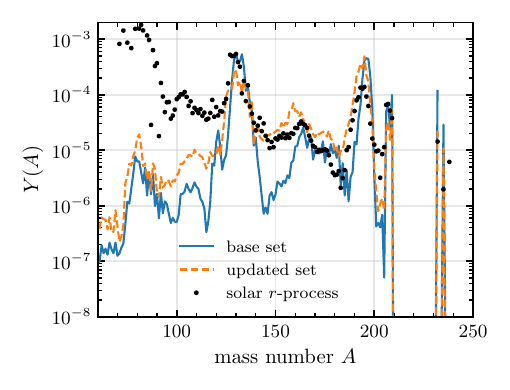}
    \caption{Mass-weighted final abundances of the dynamical ejecta of the 120m run, $1\,\mathrm{Gyr}$ after the merger, for the base set of nuclear inputs (all ejecta tracers) and for the updated set with the fission fragments of~\citet{Mumpower:2019uid} and the $\beta$-decay rates of~\citet{Marketin:2015gya}.
    Black dots show the solar $r$-process abundances of~\citet{Prantzos:2020a}, scaled to the base set on $120\leq A\leq210$.}
 \label{fig:nucleo_A}
\end{figure}

Figure~\ref{fig:nucleo_A} shows the final abundances.
The tidal ejecta are very neutron rich ($\langle Y_e\rangle\approx0.06$).
The $r$-process therefore reaches the fissioning nuclei, and $96$--$97\%$ of the ejecta mass ends in nuclei with $A\geq120$.
The first $r$-process peak is missing.
Both sets produce the second and third peaks, but they differ strongly in between.
The base set leaves the regions $90\lesssim A\lesssim125$ and $140\lesssim A\lesssim160$ up to two orders of magnitude below the solar pattern.
This limits the lanthanide mass fraction to $X_\mathrm{lan}=0.05$.
The base set also puts the actinides almost an order of magnitude above the solar pattern.
The broad fragment distributions of the updated set fill the region below the rare-earth peak, lower the second peak by a factor of ${\sim}2$, and raise the lanthanide fraction to $X_\mathrm{lan}=0.17$.
In addition, the low-mass side of the third peak rises, and Th and U become four times less abundant.
The rise of the third peak comes from the $\beta$-decay rates.
They change the competition between neutron captures and $\beta$ decays during the freeze-out, when this peak takes its final shape~\cite{Mendoza-Temis:2014mja,Eichler:2014kma}.

\begin{figure}[t]
  \centering
    \includegraphics[width=\columnwidth]{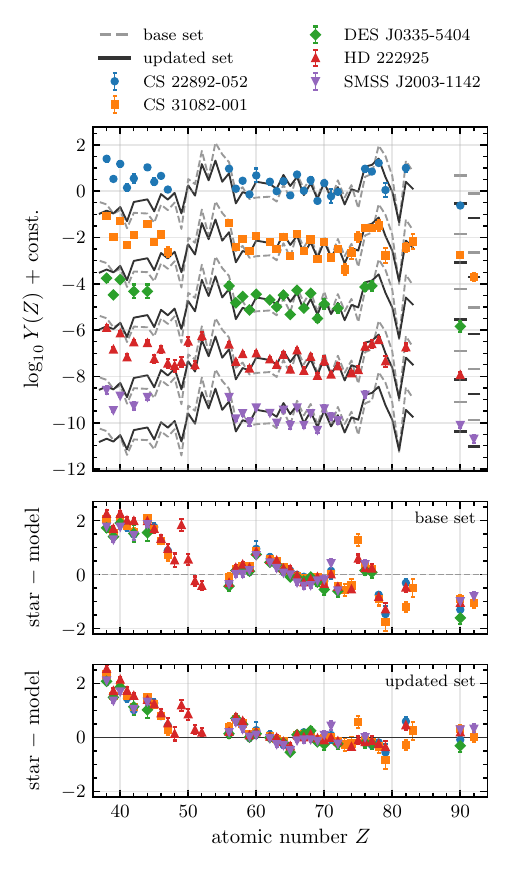}
    \caption{Elemental abundances of the ejecta of the 120m run $13\,\mathrm{Gyr}$ after the merger compared with five $r$-process-enhanced metal-poor stars.
    Top: logarithmic stellar abundances (symbols, shifted vertically) and the model patterns with the base (dashed) and the updated (solid) set of nuclear inputs on the same 386 tracers, each scaled to the star on $56\leq Z\leq79$.
    Horizontal bars mark the model Th and U.
    Middle and bottom: star minus scaled model for the two sets.}
 \label{fig:nucleo_stars}
\end{figure}

In Fig.~\ref{fig:nucleo_stars} we compare the elemental pattern with five $r$-process-enhanced metal-poor stars, CS~22892-052~\cite{Sneden:2003zq}, CS~31082-001~\cite{Mello:2012nr}, DES~J033523-540407~\cite{2018ApJ...856..138J}, HD~222925~\cite{2022ApJS..260...27R}, and SMSS~J2003-1142~\cite{Yong:2021nkh}.
These stars are thought to carry the yields of one or a few $r$-process events~\cite{Sneden:2008pbv}.
The comparison therefore tests whether a single BHNS merger like this one could account for their pattern.
Here and in the following, a ratio of two elements such as Th/Eu denotes the linear ratio of their abundances, summed over all isotopes.
CS~31082-001 and SMSS~J2003-1142 have large ratios of $\mathrm{Th/Eu}=0.55$ and $0.79$ and are thus actinide-boost stars~\cite{Hill:2002jk,2002ApJ...579..626S,2014A&A...569A..43M,Holmbeck:2018xet}.
With the model scaled to each star on $56\leq Z\leq79$, the root-mean-square deviation over the measured elements in this range drops from $0.35$--$0.59\,\mathrm{dex}$ with the base set to $0.26$--$0.33\,\mathrm{dex}$ with the updated set.
The updated set more than halves the deviations for the rare earths from Nd to Gd ($Z=60$--$64$) and in the third peak ($Z=76$--$79$).
Both sets underproduce the light elements from Sr to Nb ($Z=38$--$41$) by more than an order of magnitude.
In these stars, the light elements must therefore come from less neutron-rich material, such as the secular disk outflows that our simulation does not follow~\cite{Holmbeck:2019xnd}.

The actinides depend even more strongly on the nuclear inputs.
We evaluate all model ratios at $13\,\mathrm{Gyr}$.
The base set gives $\mathrm{Th/Eu}=13$, more than an order of magnitude above all five stars, which range from $0.14$ to $0.79$.
\citet{Holmbeck:2018xet} found a similar overproduction in very neutron-rich ejecta with symmetric fission fragments.
\citet{Wanajo:2022jgw} showed that such simple fragment distributions underproduce Eu by about an order of magnitude and therefore overestimate Th/Eu.
To isolate this effect, the second set changes only the fragment distributions with respect to the base set.
It raises Eu by a factor of ${\sim}12$ and leaves Th ($Z=90$) unchanged, which lowers Th/Eu to $1.1$.
This is still a factor of $1.4$ to $2$ above the two actinide-boost stars.
With realistic fragment distributions, \citet{Wanajo:2022jgw} found a smaller excess for BHNS ejecta, at the level of CS~31082-001.
In the updated set, the $\beta$-decay rates of \citet{Marketin:2015gya} lower Th by a further factor of ${\sim}5$ and bring Th/Eu to $0.23$.
This lies within the range $0.14$--$0.36$ of the three stars without an actinide boost.
With these rates the ejecta are thus not actinide boosted, in contrast to the result of \citet{Wanajo:2022jgw}.
\citet{Holmbeck:2018xet} found the same response to these rates.
The fourth set combines the fragment distributions of the second set with the nuclear masses and neutron-capture rates of the FRDM2012 mass model~\cite{Moller:2015fba} and the $\beta$-decay rates of \citet{Moller:2019jib}, as used by \citet{Kuske:2025ffp}.
It changes Eu and Th by less than $25\%$ relative to the second set and gives $\mathrm{Th/Eu}=0.85$.
With these inputs the ejecta are actinide boosted, at the level of SMSS~J2003-1142.
The ratio of U ($Z=92$) to Th is less sensitive.
We find $\mathrm{U/Th}=0.16$ and $0.23$ for the base and the updated set.
The two stars in which U is measured, CS~31082-001~\cite{Hill:2002jk} and SMSS~J2003-1142, have $0.12$ and $0.25$.
The actinide excess of the base set is thus a property of the nuclear inputs and not of the ejecta.

Apart from the lighter elements, which require an additional, less neutron-rich source, a single BHNS merger like this one matches the pattern of these stars from Ba to U to within ${\approx}0.3\,\mathrm{dex}$ with the updated set.
However, even the three sets with detailed fragment distributions differ in Th/Eu by a factor of ${\sim}5$.
The choice among them decides whether the ejecta are actinide boosted.
The comparison with individual stars is therefore limited by the nuclear inputs as much as by the merger model~\cite{Goriely:2013eua,Eichler:2014kma,Kullmann:2022xuj}.

\subsection{Kilonova}
\label{sec:kilo}
Lastly, we compute kilonova light curves for the highest-resolution run with a three-dimensional ray-by-ray approach based on
\texttt{kNECnn}~\cite{Morozova:2015bla,Wu:2021ibi,Magistrelli:2024zmk}, in which
nuclear heating is added by an analytical fitting formula for 
\texttt{SkyNet}~\cite{Lippuner:2017tyn} trajectories, in a set-up similar to that of the 3D simulations of~\cite{Micchi:2026aid}.
The initial data is built from the $30\,945$ ejecta tracers of Sec.~\ref{sec:nucleo}.
Tracers that crossed the extraction sphere at $r\approx5900\,\mathrm{km}$ before the end of the \athenak simulation, $t_f$, are extended to $t_f$ assuming homologous
expansion at constant velocity, $\rho\propto r^{-3}$, constant $Y_e$, and constant entropy,
with the temperature obtained from the Helmholtz equation of state~\cite{Timmes:2000a}.
As the system displays an approximate mirror symmetry about the $z=0$ plane, we selected only data
above the equatorial plane to minimize the cost of the simulation.
We then mapped the tracer data onto a spherical grid of
$N_\theta\times N_\phi=6\times20$ rays ($\Delta\theta=15^\circ$, $\Delta\phi=18^\circ$).
As the ejecta are concentrated close to the equatorial plane in tidal arms,
we focus our resolution in the $\phi$ coordinate.
The data is set up such that each ray is mapped onto 500 radial points.
Each ray is then evolved independently for 30 days as a spherically symmetric
outflow with the isotropic-equivalent mass $4\pi\,m/(\Delta\phi\,\Delta\!\cos\theta)$ on 300
mass shells, including the gravity of the remnant, and in the gray opacity approximation. 
The luminosity seen by an
observer in the direction $\hat{n}$ is the sum over the rays of their isotropic-equivalent
luminosities weighted by the flux factors
$f_k(\hat{n})=\pi^{-1}\int_{\Delta\Omega_k}\max(0,\hat{n}\cdot\hat{q})\,\mathrm{d}\Omega$,
where $\hat{q}$ is the unit vector in the direction of the solid-angle element $\mathrm{d}\Omega$.
Relativistic corrections such as the Doppler shift are neglected.

\begin{figure}[t]
	\includegraphics[width=\columnwidth]{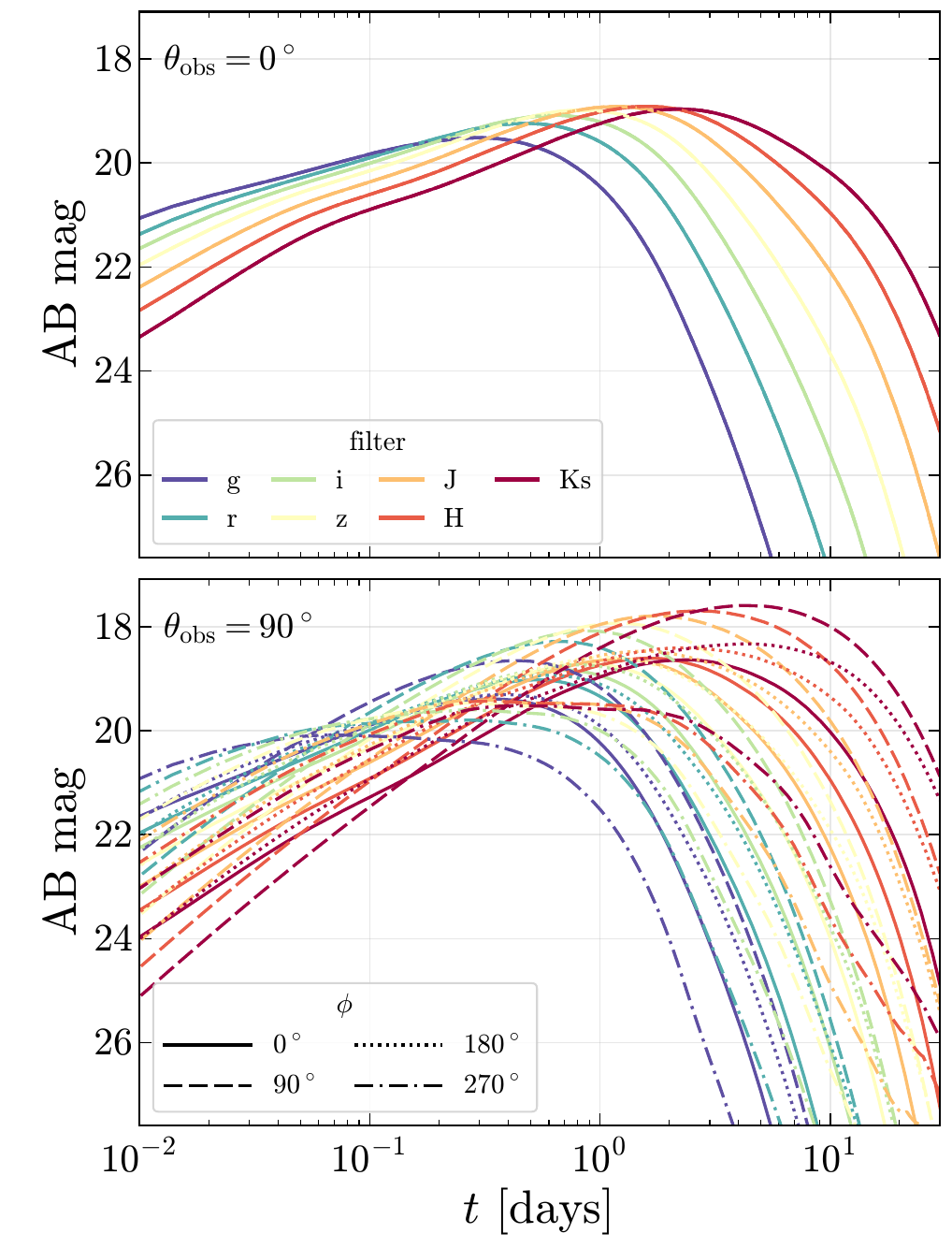}
	\caption{Kilonova light curves for the 120m run. Shown are the AB magnitudes in different photometric 
  bands as a function of time after merger. Top: face-on observer ($\theta=0^\circ$). Bottom: 
  edge-on observers ($\theta=90^\circ$) at different azimuthal angles $\phi$.}
 \label{fig:KN}
\end{figure}

Figure~\ref{fig:KN} shows the resulting light curves in different photometric bands and for different
viewing angles. The emission in the blue bands is short-lived. The $g$ and $r$ bands peak within
${\lesssim}0.5\,\mathrm{days}$ and fade within a few days. The near-infrared bands peak later, at
${\sim}2$--$4\,\mathrm{days}$, and decline much more slowly. This follows from the ejecta composition.
Almost the entire outflow consists of cold, lanthanide-rich tidal ejecta with
$\langle Y_e\rangle\approx0.06$ (Sec.~\ref{sec:prop}). A long-lived blue component usually requires
less neutron-rich material, $Y_e\gtrsim0.3$, as found in neutrino-irradiated polar and disk-wind outflows.
Such secular outflows contribute only ${\sim}10^{-3}\,M_\odot$ within our simulation time.
The light curves also depend strongly on the viewing angle. For edge-on observers ($\theta=90^\circ$),
the peak magnitudes vary by up to ${\sim}2\,\mathrm{mag}$ with the azimuth $\phi$, which reflects the
non-axisymmetric distribution of the tidal ejecta. The observer at $\phi=90^\circ$ sees the brightest
emission in all bands. The face-on observer ($\theta=0^\circ$) is fainter than most edge-on directions.
Overall, the kilonova of our model is red and peaks in the near infrared. Since secular disk winds can
eject considerably more mass on timescales of seconds~\cite{Hayashi:2021oxy,Hayashi:2022cdq}, the blue
and early-time emission of our model should be regarded as a lower limit.

\section{Energy extraction from the BH}
\label{sec:jet}

Whether, and under which conditions, a BHNS remnant can extract rotational energy from the remnant BH is
important to its role as a central engine of short GRBs. A well-studied candidate is the
BZ mechanism~\cite{Blandford:1977ds}, in which large-scale magnetic flux threading
the horizon is twisted by the frame dragging of the spinning BH and carries energy away as a Poynting
flux. For this mechanism to operate, magnetic flux must thread the horizon at high latitudes, and the
polar region must be sufficiently magnetized. In long-term BHNS simulations~\cite{Hayashi:2021oxy,Hayashi:2022cdq},
the emergence of a jet was identified with a collimated, Poynting-flux-dominated outflow above the BH.
Although our simulations do not reach these timescales, we can already test whether energy is extracted from
the BH, using the stricter, horizon-based criteria of the generalized Penrose process of~\cite{Lasota:2013kia}.

One mechanism that can supply the polar regions with magnetic flux is the Parker instability. As shown in
Sec.~\ref{sec:parker}, the disk remains Parker stable throughout our simulation, so the horizon flux stays
roughly constant (Sec.~\ref{sec:MAD}). Therefore, we do not expect energy extraction at the current stage, but
we can quantify how far the system is from it.

\begin{figure*}[t]
  \centering
    \includegraphics[width=\textwidth]{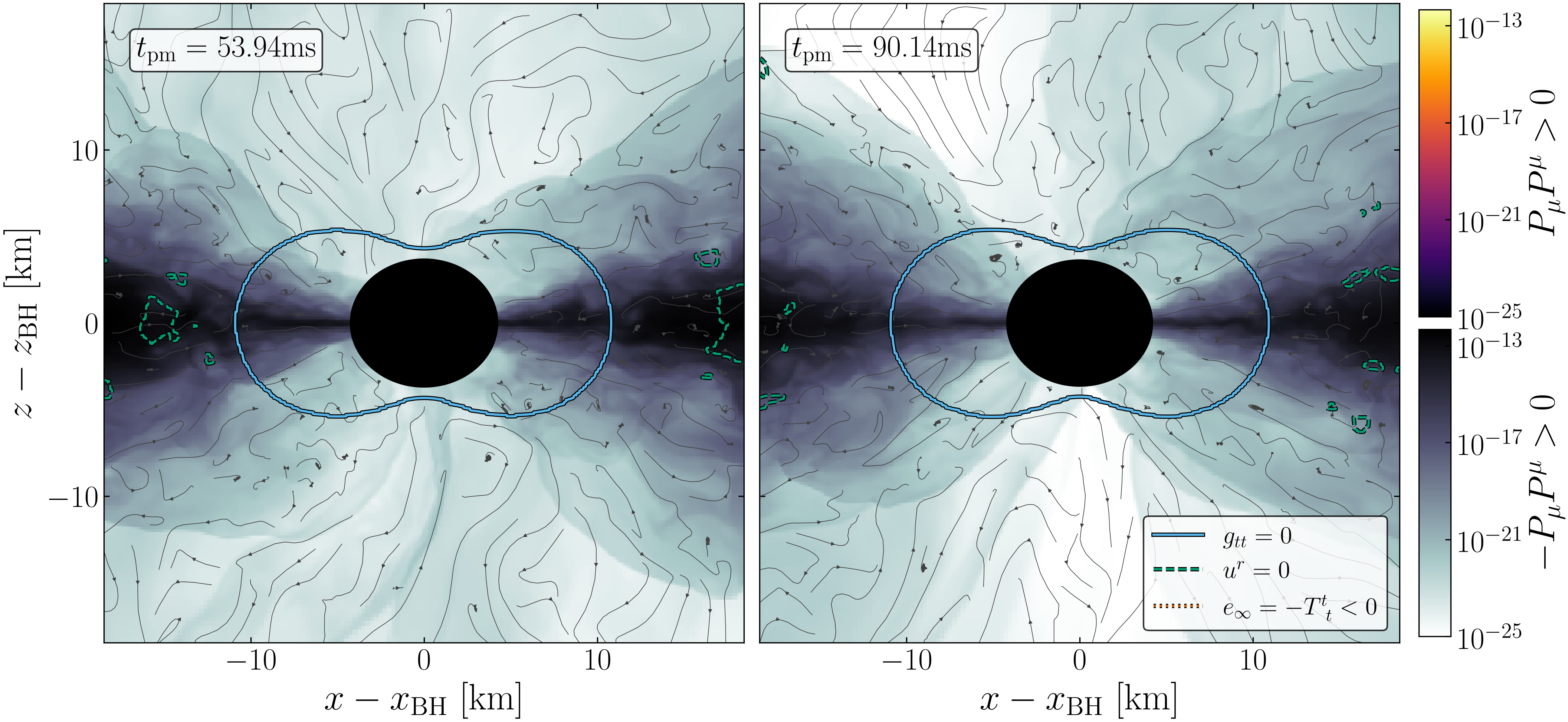}
    \caption{Norm of the Noether energy current, $P_\mu P^\mu$ (code units), in the $xz$-plane through
    the BH for the 120m run at $t_\mathrm{pm}=53.94\,\mathrm{ms}$ (left) and
    $t_\mathrm{pm}=90.14\,\mathrm{ms}$ (right). Gray shades denote a timelike current ($P_\mu P^\mu<0$),
    warm colors denote a spacelike current ($P_\mu P^\mu>0$). The blue solid line marks the ergosphere
    $g_{tt}=0$, the green dashed line the stagnation surface $u^r=0$, and the black region the apparent horizon.
    Regions with negative Killing energy density $e_\infty=-T^t_{\ t}<0$  would be outlined by an orange dotted line.
    Streamlines show the poloidal magnetic field. Neither snapshot contains a cell outside the horizon
    with $P_\mu P^\mu>0$ or $e_\infty<0$.}
 \label{fig:noeth}
\end{figure*}

In general, rotational energy can be extracted from a Kerr BH via the Penrose process~\cite{Penrose:1969pc}.
A particle falls into the ergoregion and splits into two separate particles.
One particle crosses the horizon on an orbit of negative Killing energy, and the other escapes to infinity
with more energy than the initial particle carried. This works because the Killing vector associated
with stationarity $\eta^\mu=(\partial_t)^\mu$ becomes spacelike inside the ergosphere, so that the
Killing energy $-p_\mu\eta^\mu$ of a future-directed particle can be negative there. Lasota et al.~\cite{Lasota:2013kia}
generalized this argument for arbitrary matter and fields described by a
stress-energy tensor $T^{\mu\nu}$. They showed that the BZ mechanism~\cite{Blandford:1977ds} is one
realization of such a generalized Penrose process, as had also been suggested from the 3+1 electrodynamics
of BH magnetospheres and from force-free and MHD simulations~\cite{Komissarov:2004ms,Komissarov:2005wj}.
The key advantage of the formalism in \cite{Lasota:2013kia} is that energy
extraction becomes a local criterion that
can be evaluated directly on the horizon of a numerical spacetime, without assuming a particular field
geometry or force-free conditions.

Following~\cite{Lasota:2013kia}, we use the two Killing vectors $\eta^\mu=(\partial_t)^\mu$ and
$\xi^\mu=(\partial_\phi)^\mu$ of the (approximately) stationary and axisymmetric remnant to define
the Noether currents of energy and angular momentum,
\be
  P^\mu=-T^\mu_{\ \nu}\,\eta^\nu,\qquad \mathcal{J}^\mu=T^\mu_{\ \nu}\,\xi^\nu.
\ee
For a conserved stress-energy tensor $\nabla_\mu T^{\mu\nu}=0$ both currents are divergence-free, i.e.
$\nabla_\mu P^{\mu}=\nabla_\mu\mathcal{J}^\mu=0$. The energy and angular momentum absorbed by the BH per unit time,
together with the rest-mass accretion rate, are then the fluxes through a surface $S$ enclosing the BH,
\begin{align}
  \dot{E}_S &=\oint_S\sqrt{-g}\,T^r_{\ t}\,\,\mathrm{d}\theta\,\mathrm{d}\phi, \label{equ:EH}\\
  \dot{J}_S &=-\oint_S\sqrt{-g}\,T^r_{\ \phi}\,\,\mathrm{d}\theta\,\mathrm{d}\phi, \label{equ:JH}\\
  \dot{M}_S &=-\oint_S\sqrt{-g}\,\rho\,u^r\,\mathrm{d}\theta\,\mathrm{d}\phi,
\end{align}
where the subscript $S$ denotes the surface of integration, and all three fluxes are defined to be positive
for inflow. Evaluated on the horizon, $S=H$, they give the energy, angular momentum, and rest mass
absorbed by the BH per unit time. Note that $\dot{M}_H$ is the rest-mass accretion rate, identical to
$\dot{M}_\mathrm{BH}$ of Sec.~\ref{sec:MAD}, and should not be confused with the rate of change of the BH mass,
which is given by  $\mathrm{d}M_\mathrm{BH}/\mathrm{d}t=\dot{E}_H$.
Lastly, $T^{\mu\nu}=(\rho h+b^2)u^\mu u^\nu+(P+b^2/2)g^{\mu\nu}-b^\mu b^\nu$ is the ideal-MHD stress-energy tensor,
which we split into a matter part and an electromagnetic (EM) part. We neglect the contribution of the neutrino radiation field to $T^{\mu\nu}$. This is justified,
since the neutrino luminosity amounts to only $L_\nu/\dot{M}_H\approx0.01$--$0.045$ of the accreted
rest-mass energy (see Sec.~\ref{sec:ncool}), and only a fraction of it crosses the horizon.

The central result of~\cite{Lasota:2013kia} follows from evaluating
these fluxes on the horizon itself, i.e.~$S\equiv H$.
Its null generator is $\ell^\mu=\eta^\mu+\Omega_H\xi^\mu$, where $\Omega_H$ is the angular velocity of the horizon.
The null energy condition $T_{\mu\nu}\ell^\mu\ell^\nu\ge0$ then implies
\be
  \dot{E}_H\ \ge\ \Omega_H\,\dot{J}_H. \label{equ:nec}
\ee
Energy can therefore only be extracted from the BH ($\dot{E}_H<0$) if angular momentum is extracted at the same
time ($\dot{J}_H<0$), which means that rotational energy is extracted. Moreover, $\dot{E}_H$ is the horizon
integral of $-P_\mu\ell^\mu$. For a future-directed causal current $P_\mu\ell^\mu\le0$, so energy
extraction requires that, somewhere on the horizon, $P^\mu$ is either
(i) spacelike, i.e. $P_\mu P^\mu>0$, or
(ii) past-directed, i.e. carries negative Killing energy density $e_\infty\equiv P^t=-T^t_{\ t}<0$.
Condition (ii) is the analog of the negative-energy particles of the mechanical Penrose process while
condition (i) is realized in the BZ mechanism, where the EM part of $P^\mu$ is spacelike on the horizon~\cite{Lasota:2013kia}.
Both conditions can only be met inside the ergoregion, which is where the energy
extraction actually takes place~\cite{Komissarov:2004ms}, since outside $\eta^\mu$ is
timelike, and the dominant energy condition guarantees that $P^\mu$ is future-directed and causal. Note
that $P_\mu P^\mu<0$ alone does not exclude energy extraction, since a past-directed timelike current also satisfies
it. Both conditions must therefore be checked.

For the ideal-MHD stress-energy tensor the norm of the energy
current reads
\be
  P_\mu P^\mu = -\left(w^2-2wP_\mathrm{tot}\right)u_t^2 + P_\mathrm{tot}^2\,g_{tt} + \left(b^2-2P_\mathrm{tot}\right)b_t^2
\ee
with $w=\rho h + b^2$ and $P_\mathrm{tot}=P+b^2/2$. Finally, the efficiency of converting accreted rest mass
into energy at infinity is
\be
  \eta_\mathrm{L}=\frac{\dot{M}_H - \dot{E}_H}{\dot{M}_H}=1-e_H, \qquad e_H\equiv\frac{\dot{E}_H}{\dot{M}_H},
\ee
so that energy extraction ($\dot{E}_H<0$) is equivalent to $\eta_\mathrm{L}>1$, or $e_H<0$. We also define
the specific angular momentum accreted by the BH,
$\ell_H\equiv\dot{J}_H/(\dot{M}_H M_\mathrm{BH})$. Without
energy extraction, $e_H$ and $\ell_H$ are simply the specific energy and angular momentum carried across
the horizon. For a geometrically thin disk truncated at the ISCO, they equal the ISCO values
$E_\mathrm{ISCO}(\chi_\mathrm{BH})$ and $\ell_\mathrm{ISCO}(\chi_\mathrm{BH})$~\cite{Bardeen:1972fi,Page:1974he}.

We evaluate Eqs.~\eqref{equ:EH}--\eqref{equ:JH} on coordinate spheres of radius
$r\approx7.4\,\mathrm{km}$ and $14.8\,\mathrm{km}$ centered on the BH, rather than on the apparent horizon
at $r\approx3.7\,\mathrm{km}$. Because $P^\mu$ and $\mathcal{J}^\mu$ are conserved, the fluxes through any
two surfaces enclosing the BH differ only by the rate of change of the energy and angular momentum stored
between them. In a quasi-stationary state they are therefore independent of the extraction radius and equal
to the horizon fluxes. The data confirms this, i.e. $e_H$ and $\ell_H$ at the two radii agree to within
$\lesssim0.5\%$ throughout the evolution. The inner sphere lies mostly inside the coordinate ergoregion where
$g_{tt}>0$, and therefore can directly assess whether conditions (i) and (ii) are fulfilled. The outer sphere
lies completely outside the ergoregion.

Strictly speaking, the derivation of Eq.~\eqref{equ:nec} assumes a stationary BH with a null Killing
horizon. On the other hand, our BH accretes steadily and its AH is a dynamical horizon, which is
spacelike, and $\eta^\mu$ is only an approximate Killing vector. We therefore quantify how much the AH
deviates from a null surface. On each slice we write the AH as the level set $F=|x^i-x^i_\mathrm{BH}(t)|-h(t,\theta,\phi)=0$
around the BH position $x^i_\mathrm{BH}(t)$. Its world tube is then generated by $V^\mu=\alpha\,(n^\mu+v\,s^\mu)$, where
$n^\mu$ is the unit normal to the slice and $s^i=\gamma^{ij}\partial_jF/|\partial F|$, with
$|\partial F|=\sqrt{\gamma^{ij}\partial_iF\,\partial_jF}$, is the outward unit normal to the AH within
the slice~\cite{Gourgoulhon:2005ng,Gourgoulhon:2006uc}. Requiring that $V^\mu$ maps the AH onto itself,
$V^\mu\partial_\mu F=0$, gives
\be
  v=\frac{\partial_t h+(\dot{x}_\mathrm{BH}^i+\beta^i)\,\partial_iF}{\alpha\,|\partial F|}.
\ee
The world tube is spacelike, null, or timelike for $v>1$, $v=1$, or $v<1$. Apart from the first
${\approx}5\,\mathrm{ms}$ after merger, we find $|v-1|\lesssim10^{-3}$, dropping to ${\sim}10^{-4}$ at late times,
which is comparable to our numerical accuracy. The AH is therefore null to a very good approximation, and
Eq.~\eqref{equ:nec} applies.

\begin{figure}[t]
  \centering
    \includegraphics[width=\columnwidth]{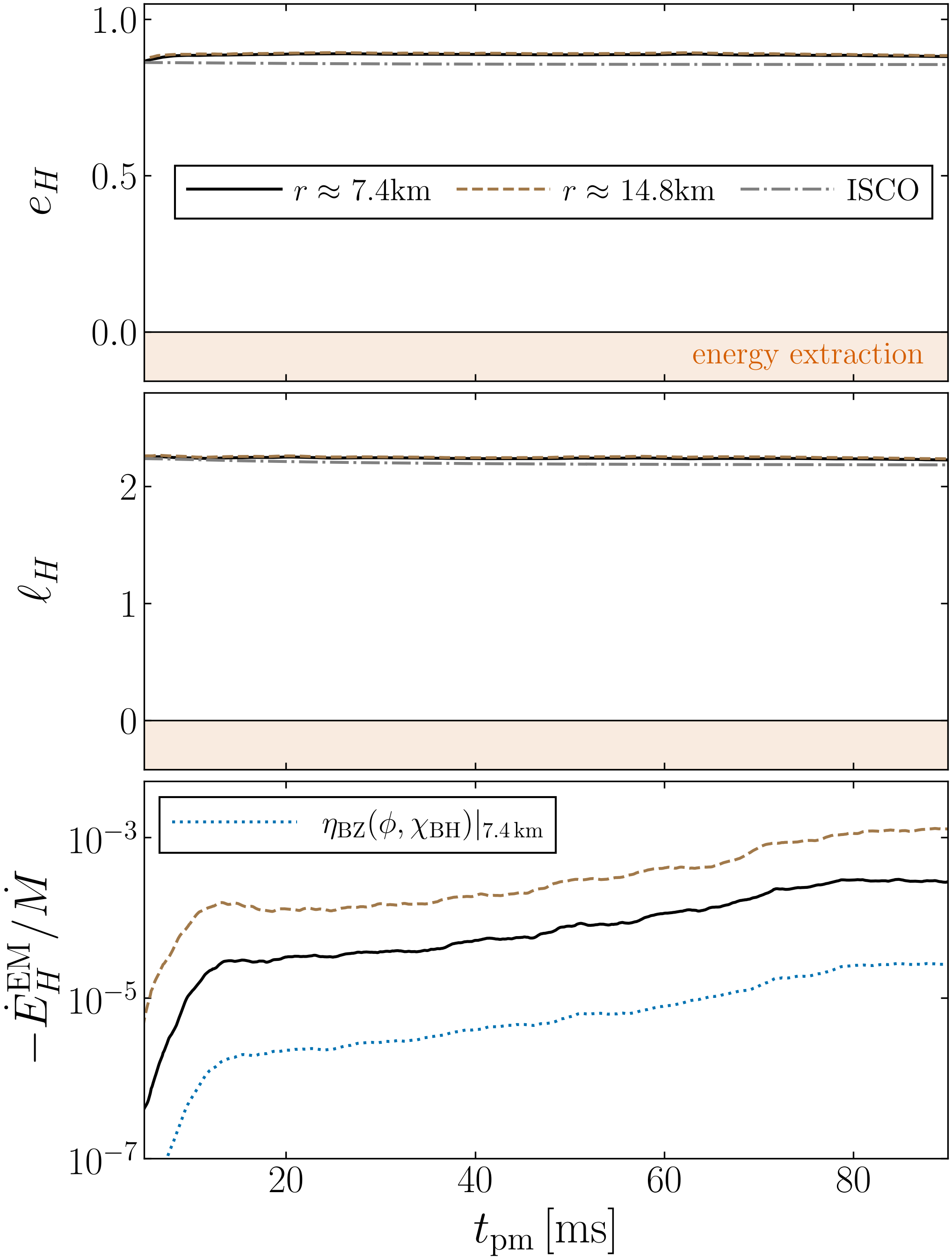}
    \caption{Horizon fluxes of the 120m run on coordinate spheres at $r\approx7.4\,\mathrm{km}$ (solid)
    and $14.8\,\mathrm{km}$ (dashed), smoothed with a $5\,\mathrm{ms}$ running mean as before. Top:
    specific energy accreted by the BH. Middle: specific angular momentum accreted by the BH. Gray dash-dotted
    lines show the corresponding values at the ISCO for the current BH spin. Energy extraction through the
    generalized Penrose process defined in the text requires $e_H<0$ and $\ell_H<0$ (shaded region). Bottom:
    outgoing EM energy flux through the spheres normalized to the accretion rate, compared to the BZ efficiency
    of Eq.~\eqref{equ:etabz} computed with the dimensionless magnetic flux through the inner sphere (dotted).}
 \label{fig:penflux}
\end{figure}

Figure~\ref{fig:noeth} shows the norm of the Noether current in the $xz$-plane at
$t_\mathrm{pm}\approx54\,\mathrm{ms}$ and $t_\mathrm{pm}\approx90\,\mathrm{ms}$. The energy current is timelike
everywhere outside the horizon, including the entire ergoregion, and the Killing energy density is positive
everywhere ($e_\infty>0$). Neither condition (i) nor (ii) is fulfilled. The magnitude of $P_\mu P^\mu$ is
mainly determined by the inertia of the matter ($\propto (\rho h)^2u_t^2$). It is largest in the disk and in
the dense inflow inside the ergoregion and decreases significantly in the polar funnel. Although the
snapshots do not show any negative-energy states inside the ergosphere, there is a small fraction of cells
on the inner sphere of ${\sim}5\times10^{-4}$ where both conditions are fulfilled. As expected, $P^\mu$ is
never spacelike outside the ergoregion and the Noether current in general remains future-directed and timelike
everywhere except in a negligible fraction of the near-horizon
region. In contrast, the MAD disk simulations of~\cite{Lasota:2013kia}
show that the ergoregion is entirely filled with states satisfying both conditions.
Furthermore, it is expected for a stagnation surface to form where $u^r=0$, i.e. where an energy
counterflow is realized: matter is falling inwards, while energy is moving outwards.

The horizon fluxes in Fig.~\ref{fig:penflux} confirm this picture. Both $e_H$ and $\ell_H$ stay positive at
all times and are far from the energy-extraction regime. The corresponding efficiency is
$\eta_\mathrm{L}=1-e_H\approx0.11$--$0.12$, and it lies below $1-E_\mathrm{ISCO}\approx0.14$ for
our BH spin~\cite{Page:1974he}. Likewise, $\ell_H$ exceeds $\ell_\mathrm{ISCO}\approx2.23$--$2.18$. Matter
therefore arrives at the horizon with slightly more energy and angular momentum than a test particle
plunging from the ISCO. This is expected for geometrically thick disks with a plunging region that is not
well-modeled by a thin Keplerian disk. The BH grows through accretion, i.e. it gains mass and spin at the
rates set by the ISCO values, see also Sec.~\ref{sec:dyn}. It is evident that only the accretion flow
provides rotational energy, while the BH provides none and spins up further.

In the BZ mechanism it is the EM part of the energy flux that carries energy out of the BH. On both spheres, the
EM energy flux is directed outward at all times, but is negligibly small (bottom panel of Fig.~\ref{fig:penflux}).
For comparison, the BZ efficiency in terms of the dimensionless magnetic flux $\phi$ of Eq.~\eqref{equ:phi} is~\cite{Tchekhovskoy:2010a,Tchekhovskoy:2011a}
\be
  \eta_\mathrm{BZ}=\frac{\kappa}{4\pi}\,\phi^2\,\omega_H^2\,f(\omega_H),\qquad \omega_H=\frac{\chi_\mathrm{BH}}{2\left(1+\sqrt{1-\chi_\mathrm{BH}^2}\right)},\label{equ:etabz}
\ee
with $f(\omega_H)\approx1+1.38\,\omega_H^2-9.2\,\omega_H^4$ and $\kappa\approx0.05$ depending on the field
geometry. Using the measured $\phi\approx0.08$--$0.27$ (Sec.~\ref{sec:MAD}), Eq.~\eqref{equ:etabz} predicts
$\eta_\mathrm{BZ}\sim10^{-6}$--$10^{-5}$, about an order of magnitude below the outgoing EM flux.

Although the flux is outgoing it is likely not powered by energy
extraction from the BH. First, the time-averaged angular profiles
on the inner sphere show that the outgoing EM flux is confined to the equatorial plane
$75^\circ\lesssim\theta\lesssim105^\circ$, i.e. to the inner disk and the plunging region. Over the poles,
where the field lines thread the horizon, the EM energy flux is directed into the BH. Second, the angular
velocity of the poloidal field lines in the polar region, $\Omega_F=(u^\phi b^r-u^rb^\phi)/(u^tb^r-u^rb^t)$, is
$\Omega_F/\Omega_H\lesssim0.1$. This is well below the value $\Omega_F\approx \Omega_H/2$ for an efficient
BZ outflow, and the polar field lines are therefore barely dragged by the BH. Third, the outgoing EM flux
increases with radius between the two spheres. This should not happen for energy supplied at the horizon and is
powered by magnetic stresses that transport energy to the field between the spheres. The small outgoing EM
flux is therefore a property of the magnetized accretion flow and not of the BH.

Equation~\eqref{equ:etabz} also demonstrates when the current state can change. If the BH launches a BZ
outflow on top of the accretion flow, the net energy flux into the BH is $\dot{E}_H\simeq\dot{M}\,(e^\mathrm{MA}_H-\eta_\mathrm{BZ})$, where $e^\mathrm{MA}_H$ is the specific energy delivered by matter. Net energy
extraction $e_H<0$ thus requires $\eta_\mathrm{BZ}>e^\mathrm{MA}_H$. With our measured $e^\mathrm{MA}_H\approx0.89$ and $\chi_\mathrm{BH}\approx0.87$, Eq.~\eqref{equ:etabz} gives $\phi\approx48$--$53$ (for varying $\kappa$), which is close to the saturation value of a MAD $\phi_\mathrm{MAD}\approx50$. This
agrees with GRMHD simulations of MADs around rapidly spinning BHs, which are the only configurations found to
reach $\eta>1$~\cite{Tchekhovskoy:2011a}. In other words, a generalized Penrose process that extracts net
energy requires the MAD state. As shown in Sec.~\ref{sec:MAD}, our extrapolation places this state at
$t_\mathrm{MAD}\sim1.5$--$80\,\mathrm{s}$ when only $\approx0.004$--$0.04\,M_\odot$ of the disk remains.
Before then, the BH acts as a sink of energy and angular momentum rather than as a source.

Furthermore, in our simulation a magnetically dominated polar funnel has not formed by
$t_\mathrm{pm}\approx90\,\mathrm{ms}$. The funnel is threaded by a weak, disordered field and remains
heavily mass-loaded with $b^2/\rho\sim10^{-6}$, and the EM luminosity per solid angle above the BH,
$\mathrm{d}L_\mathrm{EM}/\mathrm{d}\Omega=-r^2\sqrt{-g}\,T^r_{\ t}\big|_\mathrm{EM}\approx-10^{44}\,
\mathrm{erg\,s^{-1}\,sr^{-1}}$, is directed inward. A significant outgoing Poynting flux of
$\mathrm{d}L_\mathrm{EM}/\mathrm{d}\Omega\sim10^{48}$--$10^{49}\,\mathrm{erg\,s^{-1}\,sr^{-1}}$ is only
found in the disk and its corona at intermediate latitudes. A polar flux of similar magnitude was
reported in~\cite{Hayashi:2021oxy} at $t\approx0.5$--$1\,\mathrm{s}$, along ordered field lines
anchored on the horizon with $b^2/\rho\sim10$--$100$ and $\phi\sim1$--$5$, and was identified as a
BZ-powered jet. Our results show that an outgoing Poynting flux alone does not uniquely
identify energy extraction from the BH, since it can also be produced by the magnetized accretion
flow. Based on the analysis above, we therefore distinguish two levels of energy extraction:
\begin{itemize}
  \item Local extraction: an outgoing EM energy flux on field lines threading the horizon
  in the polar region, which rotate with $0<\Omega_F<\Omega_H$, together with a spacelike Noether
  current $P_\mu P^\mu>0$ on the horizon.
  \item Net extraction: $e_H<0$, i.e. the BH loses more energy than the accretion flow
  delivers, which by Eq.~\eqref{equ:etabz} requires $\phi\sim\phi_\mathrm{MAD}$.
\end{itemize}
Our simulation fulfills neither criterion for $t_\mathrm{pm}\lesssim90\,\mathrm{ms}$.

\section{Conclusion}
\label{sec:concl}

We performed ab-initio numerical-relativity simulations of a BHNS merger with GRMHD, a gray two-moment neutrino transport scheme with neutrino number evolution and updated weak rates using the GPU-accelerated code \athenak.
We targeted a binary representative of electromagnetically bright mergers, producing significant counterparts through tidal disruption and remnant-disk formation.
The simulations employ a lower control resolution of ${\sim}240\,\mathrm{m}$ and a higher resolution of ${\sim}120\,\mathrm{m}$, which were evolved up to
${\sim}45\,\mathrm{ms}$ and $90\,\mathrm{ms}$ post-merger, respectively. To resolve
the remnant disk, we constructed a dedicated cylindrical refinement criterion that covers the disk
at the highest resolution.

The
merger results in a hyperaccreting remnant disk around a rapidly
spinning BH with $\chi_\mathrm{BH}\approx0.87$.
Due to the large accretion rate,
the disk quickly depletes mass and angular momentum which get transferred to the BH.
The disk is not Keplerian and has approximately constant specific angular momentum $\bar{j}_\mathrm{disk}\simeq(7.5$--$9)\times10^{16}\,\mathrm{cm^2\,s^{-1}}$ during the evolution.
The remnant BH
gains mass and spins up until the accretion rate drops to a value of ${\sim}0.1\,M_\odot/\mathrm{s}$ by the end of the simulation.
At the same time, the neutrino luminosity declines more slowly than
the accretion rate.
Larger parts of the remnant disk therefore become increasingly
neutrino-cooled as time advances.
The inner disk is neutrino-cooling dominated, but its efficiency reaches only ${\approx}30\%$ of the ISCO
binding efficiency of an ideal NDAF. This is independently confirmed by comparing the state of the remnant
disk against the semi-analytical model of~\citet{Chen:2006rra}. Neutrino cooling ignites at
$r_\mathrm{ign}\simeq255\,\mathrm{km}$, in the low-density outer disk at $\rho\sim10^{8}\,\mathrm{g\,cm^{-3}}$, i.e.\
far outside the dense bulk of the disk ($\rho\gtrsim10^{11}\,\mathrm{g\,cm^{-3}}$ within $r\lesssim60\,\mathrm{km}$).
The disk becomes opaque to $\nu_e$ and $\bar\nu_e$, but neutrino trapping does not occur.
The $\nu_e$ transport sphere is located at $r^\mathrm{t}_{\nu_e}\simeq80$--$100\,\mathrm{km}$, where
$\rho\simeq(6$--$8)\times10^{10}\,\mathrm{g\,cm^{-3}}$ and $T\simeq3\,\mathrm{MeV}$. The transport spheres of
$\bar\nu_e$ and $\nu_x$ nearly coincide further inside, at
$r^\mathrm{t}_{\bar\nu_e}\approx r^\mathrm{t}_{\nu_x}\simeq55$--$75\,\mathrm{km}$, where
$\rho\simeq2\times10^{11}\,\mathrm{g\,cm^{-3}}$ and $T\simeq4\,\mathrm{MeV}$. The $\nu_e$ sphere lies furthest out,
since in the neutron-rich disk ($Y_e\simeq0.1$) the $\nu_e$ opacity is enhanced by absorption on the abundant neutrons.

Accretion onto the BH is driven by turbulent angular-momentum transport through the MRI, while
neutrino cooling removes the dissipated heat and keeps the disk bound and geometrically thin enough
to accrete rather than to unbind material. Neutrino absorption counteracts this cooling only partially.
Once the disk refinement
resolves the fastest-growing modes, the MRI also leads to magnetic field amplification until a saturated
state is reached. After saturation, the effective viscosity reaches
values typical for $\alpha$-disk models
and the magnetic field is predominantly toroidal.
We investigated whether magnetic buoyancy can turn the toroidal field into poloidal flux with global vertical structure.
Combining the Parker and Newcomb criteria, we find the disk to be Parker stable throughout the simulation. The
consequence is that no fresh flux reaches the BH and the magnetic flux stays roughly constant. As a result, the
dimensionless magnetic flux only grows because the accretion rate declines.

Extrapolating the accretion rate, it will drop below the ignition rate for neutrino cooling at
$t_\mathrm{pm}\approx0.2$--$0.3\,\mathrm{s}$, after which the disk becomes advective and secular outflows
unbind a substantial fraction of the remaining mass. Extrapolating the magnetic flux under the assumption
that the disk keeps losing mass mainly by accretion yields a MAD onset only at
$t_\mathrm{MAD}\sim1.5$--$80\,\mathrm{s}$, when ${\sim}0.004$--$0.04\,M_\odot$ of the disk would remain, in
line with Refs.~\cite{Hayashi:2021oxy,Hayashi:2022cdq}. A MAD state would therefore likely only form
after most of the disk has been accreted or after a good fraction of it becomes unbound in secular outflows.

Reaching the MAD state is particularly important for launching a relativistic jet via the BZ mechanism.
We probed the extraction of rotational energy from the remnant BH by applying the local criteria for the generalized Penrose process of~\citet{Lasota:2013kia}. To our knowledge, this is the first time this analysis has been applied in the context of compact binary mergers.
Consistent with the neutrino and magnetic field analysis,
we however find that there are no negative-energy states inside the ergosphere and that there is no energy counterflow
outside it.
Therefore, no energy extraction is taking place during the simulation time.
We conclude that such extraction is unlikely before, or without, reaching the MAD state, even in the presence of Poynting-flux-dominated outflows.

Our results seem to disfavor BHNS mergers as effective engines for
jet launching, but obvious caveats apply.
Although our simulations employ higher resolution than those in~\cite{Hayashi:2021oxy,Hayashi:2022cdq}, we also adopt comparatively weaker initial magnetic fields. Robustly resolving the turbulent dynamo and related effects may therefore require even larger simulations and/or more accurate numerical schemes~\cite{Tariq:2026unk}. Likewise, extending the simulations to longer timescales, as in~\cite{Hayashi:2021oxy,Hayashi:2022cdq}, is necessary to establish a more robust picture of the transition to ADAF and eventually MAD states. Building on the improved microphysical treatment and analysis presented here, future work will address these limitations through longer-term, higher-resolution simulations.

\begin{acknowledgments}
  The authors thank Boris Daszuta, Raffaele Ferrari, and Fabio Magistrelli for the useful discussions
  and their work related to \nurates.

  OS, SB, DR, and RZ acknowledge support by the Deutsche Forschungsgemeinschaft (DFG) - BE 6301/8-1 (project number 563106943) and the National Science Foundation (NSF) - PHY-2512802 under the DFG-NSF Physics ``Multimessenger Astronomy of Neutron Star
  Mergers with Numerical Relativity''.
  SB and LFLM acknowledge the EU Horizon under ERC Consolidator Grant no. InspiReM-101043372.
  SB and MJ acknowledge support from the Deutsche Forschungsgemeinschaft (DFG) project MEMI (BE 6301/2-1 
Projektnummer: 443239082).
  DR acknowledges support from the U.S. Department of Energy, Office of
  Science, Division of Nuclear Physics under Award Numbers DE-SC0024388
  and DE-SC0026818, from the National Aeronautics and Space
  Administration under Grant No. 80NSSC25K213, and from the National
  Science Foundation under Grants PHY-2407681, PHY-2512802, PHY-2621752,
  and PHY-2623480.

  Computations were performed on GCS Supercomputer SuperMUC-NG Phase 2 at Leibniz Supercomputing Centre and on the LEONARDO supercomputer hosted by CINECA.
  The authors gratefully acknowledge the Gauss Centre for Supercomputing e.V. (www.gauss-centre.eu) for funding this project by providing computing time on the GCS Supercomputer SuperMUC-NG Phase 2 at Leibniz Supercomputing Centre (www.lrz.de) through projects pn67xo and pn76li.
  We acknowledge ISCRA for awarding this project access to the LEONARDO supercomputer, owned by the EuroHPC Joint Undertaking, hosted by CINECA (Italy) through projects IsCc8\_MERLIN0 and IsB31\_MERLIN1.
  Performance and scaling tests for \texttt{AthenaK} were performed on
  Aurora at the Argonne Leadership Computing Facility, which is a DOE
  Office of Science User Facility supported under Contract
  DE-AC02-06CH11357. An award of computer time was provided by the INCITE
  program. Additional scaling and performance calculations were performed
  on Perlmutter, at the National Energy Research Scientific Computing
  Center (NERSC), a Department of Energy User Facility, using NERSC award
  ER-CAP0031370.

  Computations were also performed on the ARA and Draco clusters at
  Friedrich Schiller University Jena and on the {\tt Tullio} INFN
  cluster at INFN Turin. The ARA cluster is funded in part by DFG
  grants INST 275/334-1 FUGG and INST 275/363-1 FUGG, and ERC Starting
  Grant, grant agreement no. BinGraSp-714626.

  Claude Code assisted with code
  development, analysis of the results, figure preparation,
  and revising the manuscript. The authors take full responsibility for the results and their interpretation.
\end{acknowledgments}

\dataavailability{The post-processed data that support the findings of this article are available 
from the authors upon reasonable request. Raw simulation data is not publicly available due to its size.}

\appendix

\section{Conserved quantities}
\label{sec:con}

\begin{figure}[t]
  \centering
    \includegraphics[width=\columnwidth]{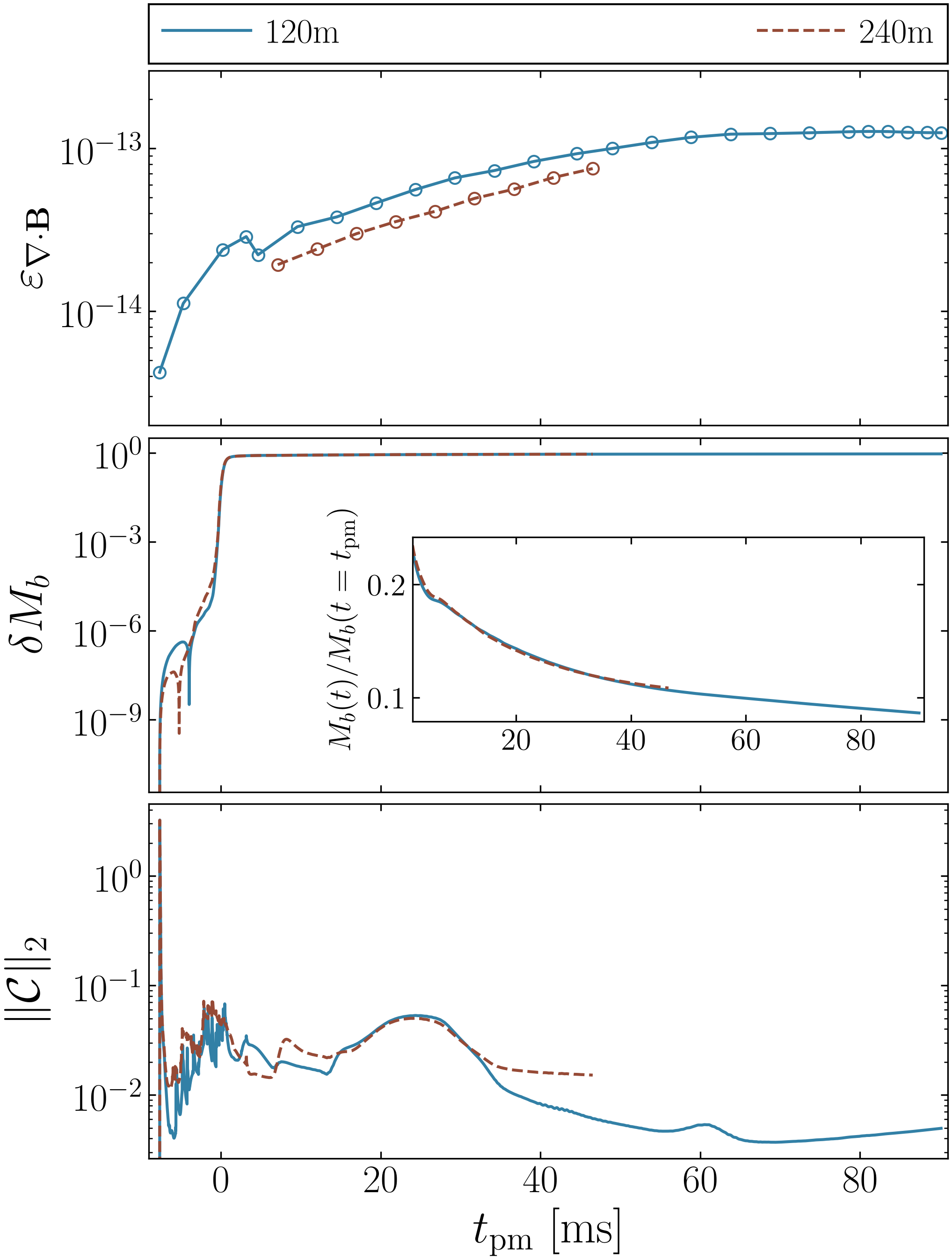}
    \caption{Control diagnostics. Top: violation of the divergence-free condition of the magnetic field
    $\varepsilon_{\nabla\cdot\mathbf{B}}=\| \nabla\cdot \mathbf{B} \|_1/\| \mathbf{B}/\Delta x \|_1$.
    Middle: baryon-mass conservation $\delta M_b = |M_b(t) -
    M_b(t=0)|/|M_b(t=0)|$. The inset shows the post-merger baryon mass on the grid.
    Bottom: $L_2$ norm of the Z4c constraint monitor $\mathcal{C}$.}
 \label{fig:con}
\end{figure}

Figure~\ref{fig:con} shows conserved quantities for both simulations. The constrained transport
scheme of~\cite{Gardiner:2005} keeps the violation of
$\nabla\cdot\mathbf{B}=0$ at $10^{-13}$. The slightly larger, but insignificant, violation
at the higher resolution can be attributed to the larger amplification (and
gradients) obtained.

During the inspiral, baryon mass is conserved to $\delta M_b\lesssim4\times10^{-7}$ up to
$t_\mathrm{pm}\approx-3\,\mathrm{ms}$; the small early violations are connected to shock-heated material
at the NS surface, in agreement with~\cite{Daszuta:2026kpf}. Around merger, $\delta M_b$ rises to
${\approx}0.8$ within ${\sim}2\,\mathrm{ms}$. This is due to the majority of the NS matter being
swallowed by the BH, and the rest being ejected as dynamical ejecta (see Sec.~\ref{sec:ejec}). Afterwards, the
baryon mass on the grid decreases smoothly from ${\approx}0.3\,M_\odot$ to $0.14\,M_\odot$ at
$t_\mathrm{pm}=90\,\mathrm{ms}$, following the accretion of the disk onto the BH (Sec.~\ref{sec:dyn}).

For the spacetime we monitor the norm of the Z4c constraint monitor $\mathcal{C}$,
which includes Hamiltonian, momentum and Z4 constraints~\cite{Bernuzzi:2009ex}.
After the initial transient from the excision region, the norm stays bounded at
$\|\mathcal{C}\|_2\approx2$--$3\times10^{-2}$ without secular growth across merger and the
onset of disk refinement, and decreases to ${\sim}4\times10^{-3}$ at late times in the 120m run.

\section{Scaling relations for the MAD analysis}
\label{app:mad}

We collect the necessary definitions and scalings used for the argument in Sec.~\ref{sec:MAD}. We first
define the depletion time of the disk $t_\mathrm{dep}=M_\mathrm{disk}/|\dot{M}_\mathrm{disk}|$, i.e. the
lifetime of the disk at its current total mass-loss rate, and the accreted fraction
$f=\dot{M}_\mathrm{BH}/|\dot{M}_\mathrm{disk}|$, i.e. the fraction of the mass loss that is
accreted by the BH (the remainder leaves the disk as outflows). Writing
$\dot{M}_\mathrm{BH}=f|\dot{M}_\mathrm{disk}|=fM_\mathrm{disk}/t_\mathrm{dep}$ and squaring
Eq.~\eqref{equ:phi} gives
\be
  \phi^2=\frac{\Phi_\mathrm{BH}^2\,t_\mathrm{dep}}{f\,M_\mathrm{disk}\,r_g^2}.\label{equ:phi2}
\ee
Hence $\phi$ grows if the horizon flux or the depletion time grows, if the accreted fraction drops, or if
the disk empties. We parametrize the measured time dependencies as
\be
  \Phi_\mathrm{BH}\propto t^a,\qquad t_\mathrm{dep}\propto t^{1+b},\qquad f\propto t^c,
\ee
so that $b=0$ corresponds to a self-similarly draining disk, $t_\mathrm{dep}\propto t$, and $c=0$ to
a constant accreted fraction. Inserting these into Eq.~\eqref{equ:phi2} and anchoring at $(t_0,\phi_0,M_0)$
yields
\be
  \phi(M_\mathrm{disk},t)=\phi_0\left(\frac{M_0}{M_\mathrm{disk}}\right)^{1/2}\left(\frac{t}{t_0}\right)^p,
\ee
with $p=a+(1+b-c)/2$. Setting $\phi=\phi_\mathrm{MAD}$ gives the critical disk mass
\be
  M_\mathrm{crit}(t)=M_0\left(\frac{\phi_0}{\phi_\mathrm{MAD}}\right)^{2}\left(\frac{t}{t_0}\right)^{2p},
  \label{equ:mcrit}
\ee
below which the flux at the horizon would suffice for a MAD state. For a disk that drains as
$M_\mathrm{disk}=M_0(t/t_0)^{-\beta}$~\cite{Metzger:2008jt}, the trajectory becomes
\be
  \phi(t)=\phi_0\left(\frac{t}{t_0}\right)^q,
\ee
with $q=p+\beta/2$. Setting $\phi(t_\mathrm{MAD})=\phi_\mathrm{MAD}$ gives Eq.~\eqref{equ:tmad}. Since
$\dot{M}_\mathrm{BH}=fM_\mathrm{disk}/t_\mathrm{dep}\propto t^{c-\beta-1-b}$, the accretion-rate exponent
is $m=c-\beta-1-b$, and $q=a-m/2$ follows identically. The exponents measured in the three windows are listed
in Table~\ref{tab:mad}.

\begin{table*}[t]
  \centering
  \caption{Power-law exponents of the MAD extrapolation for the used and the bracketing fitting windows,
  and the resulting MAD time and disk mass (for $t_0=87.7\,\mathrm{ms}$, $\phi_0=0.27$, $M_0=0.094\,M_\odot$).}
  \label{tab:mad}
  \begin{tabular}{lccccccccc}
    \hline\hline
    window [ms] & $a$ & $m$ & $b$ & $c$ & $\beta$ & $p$ & $q$ & $t_\mathrm{MAD}$ [s] & $M_\mathrm{disk}(t_\mathrm{MAD})$ [$M_\odot$] \\
    \hline
    35--88 & $+0.15$ & $-2.25$ & $0.99$ & $0.13$ & $0.39$ & $1.08$ & $1.28$ & $5$   & $0.019$ \\
    35--55 & $-0.33$ & $-2.20$ & $0.76$ & $0.05$ & $0.47$ & $0.53$ & $0.76$ & $80$  & $0.004$ \\
    60--88 & $+0.74$ & $-2.13$ & $2.01$ & $1.17$ & $0.30$ & $1.67$ & $1.82$ & $1.5$ & $0.040$ \\
    \hline\hline
  \end{tabular}
\end{table*}

\section{Disk classification radii}
\label{app:diskcl}

We collect the definitions of the radii used as disk classification measures in
Sec.~\ref{sec:belo}. In addition to the CB07 radii, we define neutrino spheres following the literature.
These are the radii used in the main text. For completeness, and to make the comparison explicit, we also list the
CB07 opacity radii $r_{\nu,\bar\nu}$, which are not used in the main text (see the discussion at the end of
this appendix). As explained in the main text, CB07 uses a simplified prescription for the
angular velocity $\Omega$, and the half-thickness $H$ of the disk in the framework of the ``thin-disk''
approximation. For the derived radii below, we measure the profiles $\Omega(R)$ and $H(R)$
from the disk
instead and assume axisymmetry. The profiles use the definitions
\begin{align}
  \Omega(R) &= \left\langle\frac{xv^y - yv^x}{R^2}\right\rangle_{\mathcal{D},M},\label{equ:Om}\\
  H(R) &= \sqrt{\langle z^2\rangle_{\mathcal{D},M} - \langle z\rangle_{\mathcal{D},M}^2},\label{equ:H}
\end{align}
where $\langle q\rangle_{\mathcal{D},M}$ is the mass-weighted average
$\langle q \rangle_M=\sum_{c\in R}qdM/\sum_{c\in R}dM$ using logarithmically-spaced cylindrical
radii bins $R$ and sums over all cells $c$ in bin $R$ adhering to the disk mask $\mathcal{D}$
of Sec.~\ref{sec:dyn}. In the above definitions, $v^i$ is the local coordinate 3-velocity
$v^i=\alpha \tilde{u}^i/W - \beta^i$, where $\alpha$ is the lapse function, $\beta^i$ the shift-vector,
$W$ the Lorentz factor, and $\tilde{u}^i$ is the Lorentz-weighted 3-velocity in the fluid frame.

We start with the definitions of CB07:
\begin{itemize}
  \item $r_\alpha$ is defined as the radius where the free-proton fraction reaches
  \be
    f_p = \frac{Y_p}{Y_e} = 0.5,
  \ee
  with $Y_p$ and $Y_e$ being the proton- and electron-fraction, respectively.
  \item $r_\mathrm{ign}$ is defined as the radius where the flux ratio reaches
  \be
    \frac{F^-}{F^+}=\frac{1}{2},
  \ee
  with $F^-$ and $F^+$ being the escaping and heating flux, respectively. CB07 define the latter as
  \be
    F^+=\nu H\rho h \left(r\frac{\mathrm{d}\Omega}{\mathrm{d}r}\right)^2,
  \ee
  where $H(r)$ and $\Omega(r)$ are taken from Eqs.~\eqref{equ:H} \& \eqref{equ:Om}, $h$ is the specific
  enthalpy taken from the EOS, and the kinematic viscosity is
  \be
    \nu=\frac{2}{3}\alpha c_sH,
  \ee
  using the isothermal sound speed $c_s=\sqrt{\frac{P}{\rho}}$. For $\alpha$ we use $\alpha_{r\varphi}$ defined
  by Eq.~\eqref{equ:alphaRphi}, which only serves as an upper bound since heating depends on the signed mean.

  On the other hand, the flux $F^-$ is defined as $F^-=\sum_sF_s$ with
  \be
    F_s=\frac{\eta_s H}{\max(1, \tau_{a,s})\,(1+\tau_s)},\label{equ:Fs}
  \ee
  being the flux for species $s$, where $\eta_s$ is the volume emissivity, $\tau_{a,s}=\kappa_{a,s}H$
  is the optical depth for absorption processes with absorption opacity $\kappa_{a,s}$,
  and $\tau_s=(\kappa_{a,s}+\kappa_{\mathrm{sc},s})H$ is the total optical depth considering the absorption
  and scattering opacity $\kappa_{\mathrm{sc},s}$. The emissivities and opacities are provided by the
  \nurates library. Equation~\eqref{equ:Fs} generalizes the transparent/opaque distinction for the fluxes in CB07.
  \item $r_{\nu,\bar\nu}$ is defined as the radius where the transition factor between neutrino-transparent
  and -opaque regimes reaches
  \be
    x_s = \frac{\tau_{a,s}}{1 + \tau_{a,s}} = \frac{1}{2}.\label{equ:rnu}
  \ee
  This follows from CB07, who define
  \be
    x = \frac{U_s^\mathrm{transp}}{U_s^\mathrm{transp}+U_s^\mathrm{opaque}},
  \ee
  based on the neutrino energy density $U_s$ in the different regimes. For our case, $U_s^\mathrm{transp}=\eta_sH$,
  and $U_s^\mathrm{opaque}=\eta_s/\kappa_{a,s}$ (from Kirchhoff's law) which leads to Eq.~\eqref{equ:rnu}. On the
  same footing, Eq.~\eqref{equ:Fs} follows from there, since CB07 define $F_s$ in terms of $U_s$. Note that
  $x_s$ only involves absorption processes and the local column $\kappa_{a,s}H$. We therefore report these
  radii for comparison only and use the neutrino spheres defined below in the main text.
  \item $r_\mathrm{tr}$ is defined as the radius where the neutrino diffusion timescale $t_\mathrm{diff,s}=H\tau_s$
  becomes longer than the accretion timescale $t_\mathrm{acc}=r/|v_r|$:
  \be
    \frac{t_\mathrm{diff}}{t_\mathrm{acc}}=1.
  \ee
\end{itemize}

For the neutrino spheres used in the main text we follow~\cite{Raffelt:2001kv,Keil:2002in,Rybicki:2004hfl,Perego:2014fma,Perego:2015agy,Endrizzi:2019trv},
but
integrate the opacity vertically. For each column $(x,y)$ we define
\be
  \tau_{z,s}(x,y)=\frac{1}{2}\sum_{\pm}\left|\int_{0}^{\pm z_\mathrm{max}}\kappa_s\,\mathrm{d}z\right|,
\ee
i.e.\ the mean of the optical depths above and below the midplane, with
$z_\mathrm{max}\simeq185\,\mathrm{km}$ (contributions from larger heights are negligible). The
corresponding radii are defined via:
\begin{itemize}
  \item $r_\nu^\mathrm{t}$ (transport sphere): $\tau_{z,s}=2/3$ with the total opacity $\kappa_s=\kappa_{a,s}+\kappa_{\mathrm{sc},s}$.
  \item $r_\nu^{\mathrm{e}}$ (energy sphere): $\tau_{z,s}=2/3$ with the effective opacity
  $\kappa_s=\sqrt{\kappa_{a,s}(\kappa_{a,s}+\kappa_{\mathrm{sc},s})}$.
\end{itemize}
Along each azimuthal direction $\varphi$ around the BH we take the outermost cylindrical radius $R(\varphi)$
where $\tau_{z,s}>2/3$ and smooth $R(\varphi)$ with a running average over $\delta\varphi=10^\circ$. The
CB07 criteria are evaluated in the equatorial plane up to $R_\mathrm{max}\simeq738\,\mathrm{km}$.

The three definitions for the neutrino sphere, i.e. CB07, a radial (instead of vertical) integral over
the opacities, and the
definition adopted here, differ in three main points: the opacity used, the path length, and the
threshold. CB07's definition uses only absorption, $\tau_{a,s}=\kappa_{a,s}H$, and places $r_\nu$ at $\tau_{a,s}=1$.
This tracks thermal and reaction equilibrium, but neglects scattering off nucleons, which dominates the transport
opacity for all flavors and increases the probability for inelastic or absorption reactions to occur. It yields the most compact radius, $r_{\nu_e}\approx56\,\mathrm{km}$
(for the other species, no radius was found under this definition). The vertical integral includes the effect of
scattering and follows the shortest path of escape out of the disk, giving $r^\mathrm{e}_{\nu_e}\approx89\,\mathrm{km}$ and $r^\mathrm{t}_{\nu_e}\approx95\,\mathrm{km}$. A radial in-plane integral, as often used in the
literature for spherically symmetric systems, follows the longest path through the disk, overestimates the column and places the
spheres furthest out. Since it is cumulative along each ray it also averages out any remaining
non-axisymmetry in the disk.

\section{M1 neutrino transport}
\label{app:m1}

\subsection{The M1 equations}
\label{app:m1eqs}

The M1 equations can be summarized as~\cite{Shibata:2011kx,Radice:2021jtw}
\begin{equation}
  \label{equ:m1} \partial_t \mathbf{U}+ \partial_i \mathbf{F}^i
  (\mathbf{U}) =\mathbf{G} (\mathbf{U}) +\mathbf{S} (\mathbf{U}),
\end{equation}
where
\begin{equation}
  \mathbf{U}= \left(\begin{array}{c}
      \sqrt{\gamma} n  \Gamma \\
      \sqrt{\gamma} E         \\
      \sqrt{\gamma} F_k
    \end{array}\right)
\end{equation}
are the evolved fields, $n$, $E$, and $F_k$ are the neutrino number,
energy, and momentum densities, and $\Gamma$ is given by~\cite{Foucart:2016rxm}
\begin{equation}
  \Gamma = W \left( \frac{E - F_{\alpha} \upsilon^{\alpha}}{J} \right),
\end{equation}
$J$ being the comoving neutrino energy density (not to be confused with
the average intensity). The flux term on the LHS of Eq.~\eqref{equ:m1}
describes neutrino advection
\begin{equation}
  \mathbf{F}^i = \left(\begin{array}{c}
      \alpha \sqrt{\gamma} nf^i              \\
      \sqrt{\gamma} [\alpha F^i - \beta^i E] \\
      \sqrt{\gamma}  \left[ \alpha P^i_{\phantom{i} k} - \beta^i F_k \right]
    \end{array}\right),
\end{equation}
where $P^i_{\phantom{i}k}$ is the neutrino radiation pressure and the
other terms have their standard meaning. The source terms can be
split into a term describing coupling with matter
\begin{equation}\label{equ:m1_source}
  \mathbf{S}= \left(\begin{array}{c}
      \alpha \sqrt{\gamma}  [\eta^0 - \kappa_a^0 n]    \\
      - \alpha \sqrt{\gamma} \mathcal{S}^{\mu} n_{\mu} \\
      \alpha \sqrt{\gamma} \mathcal{S}^{\mu} \gamma_{k \mu}
    \end{array}\right),
\end{equation}
and one encoding geometric corrections in curved spacetimes:
\begin{equation}
  \mathbf{G}= \left(\begin{array}{c}
      0                                                                    \\
      \alpha \sqrt{\gamma}  [P^{i k} K_{i k} - F^i \partial_i \log \alpha] \\
      \sqrt{\gamma}  \left[ F_i \partial_k \beta^i - E \partial_k \alpha +
        \frac{\alpha}{2} P^{i j} \partial_k \gamma_{j i} \right]
    \end{array}\right) .
\end{equation}
The vector $\mathcal{S}$ appearing in Eq.~\eqref{equ:m1_source} describes
coupling with the fluid and can be written as~\cite{Shibata:2011kx}
\begin{equation}
  \label{equ:m1_matter} \mathcal{S}^{\mu} = (\eta - \kappa_a J)
  u^{\mu} - (\kappa_a + \kappa_s) H^{\mu},
\end{equation}
when considering only isotropic emission and absorption and elastic
scattering. In the previous equation, $\eta, \kappa_a,$ and $\kappa_s$
are the neutrino energy emissivity, and absorption and elastic scattering
coefficients, while $\eta^0$ and $\kappa_a^0$ are the corresponding
neutrino number emissivities and absorptivities. $H^\mu$ is the radiation
energy flux in the fluid frame.

\subsection{Radiation update}
\label{app:m1update}

\athenak employs the same semi-implicit time integration method
as \texttt{THC\_M1}, which is described in detail in
Ref.~\cite{Radice:2021jtw}. In brief, flux terms describing the advection of
neutrinos $\mathbf{F}$, as well as the geometric source term $\mathbf{G}$,
are treated explicitly, while coupling with matter, $\mathbf{S}$, is
treated implicitly. In this context, the implicit update is done
separately for each species. The neutrino number densities are solved at
the end of the timestep analytically, while a $4\times4$ implicit solver is
used to update energy and momentum variables. The need for an implicit
solver arises because $\mathcal{S}^\mu$ depends on the evolved variables
$E$ and $F_i$ in a complicated way~\cite{Radice:2021jtw}.

\subsection{Fluid coupling: the original \texttt{THC\_M1} scheme}
\label{app:m1thc}

It is important to remark that, while the neutrino fields are updated
implicitly, the fluid quantities, and in particular emissivities and
opacities, are kept fixed in the \texttt{THC\_M1} scheme we ported to
\athenak. This has several computational advantages, in particular
allowing us to decouple the solve for each neutrino species and avoid the
need for expensive conservative-to-primitive inversion in the fluid
sector and calculation of the opacities, which would be otherwise
required~\cite[e.g.,][]{2020ApJ...900...71A,Kuroda:2015bta,
Kuroda:2026obe, Wang:2026ytk}. On the other hand, the \texttt{THC\_M1} scheme is not
guaranteed to be numerically stable in situations in which matter fields
change by $\mathcal{O}(1)$ during a single timestep. To ensure
stability, \texttt{THC\_M1} employs a physically motivated
\textit{approximation} of the fluid state at the end of the timestep,
which is used instead of the thermodynamic state at the beginning of the
timestep to compute the neutrino emissivity.

To clarify this, we rewrite Eq.~\eqref{equ:m1_matter} as
\begin{equation}\label{equ:m1_matter2}
  \mathcal{S}^{\mu}_\times = \kappa_{a,\times} ({J}_{\times}^{\rm eq} - J_{\times})
  u^{\mu} - (\kappa_{a,\times} + \kappa_{s,\times}) H^{\mu}_{\times},
\end{equation}
where $\times \in \{ \nu_e, \bar\nu_e, \nu_x, \bar\nu_x \}$, ${J}_{\times}^{\rm eq} = {J}_{\times}^{\rm eq}(n_b, T, Y_e)$ is the neutrino blackbody function, e.g.,
\begin{equation}\label{equ:m1_Jeq}
  {J}_{\times}^{\rm eq} = g_\times \frac{4\pi}{(hc)^3}  (k_B T)^4 F_3(\eta_{\times}),
\end{equation}
$g_\times$ is the number of neutrino flavors represented by each species ($g_\times = 1$ for $\nu_e$ and $\bar\nu_e$, and $g_\times = 2$ for $\nu_x$ and $\bar\nu_x$, which include both $\mu$ and $\tau$ flavors), $\eta_\times = \mu_\times / (k_B T)$ is the neutrino degeneracy parameter, assumed to vanish for heavy-lepton neutrinos, and $F_3$ is the Fermi function of order 3:
\begin{equation}
  F_k (\eta) = \int_0^{\infty} \frac{x^k}{e^{x - \eta} + 1} \mathrm{d} x\,.
\end{equation}
If $\tau$ is the proper time in the fluid frame, Eq.~\eqref{equ:m1_matter2}
implies that the energy density of neutrinos evolves under the sole effect
of interaction with the medium as
\begin{equation}\label{equ:m1_energy_equil}
  \frac{\mathrm{d} J_{\times}}{\mathrm{d} \tau} = \kappa_{a,\times} ({J}_{\times}^{\rm eq}- J_{\times}).
\end{equation}
Similarly, the source term for the neutrino number equation can be written as (in the fluid frame)
\begin{equation}\label{equ:m1_number_equil}
  \frac{\mathrm{d} n_{\times}}{\mathrm{d} \tau} = \kappa_{a,\times}^0 ({n}_{\times}^{\rm eq} - n_{\times}),
\end{equation}
where
\begin{equation}
  {n}_{\times}^{\rm eq} = g_\times \frac{4 \pi}{(hc)^3}  (k_B T)^3 F_2 (\eta_{\times})\,.
\end{equation}
Note that these relations are exact, as long as only thermal neutrino
processes are considered. Corrections to handle nonthermal processes are
described in App. \ref{app:m1kirchhoff}.

The reason why solving implicitly for the neutrino update, while keeping
emissivities and opacities frozen, can be unstable is clear from Eqs.~\eqref{equ:m1_energy_equil} and \eqref{equ:m1_number_equil}: in
the strongly coupled limit $\Delta \tau \kappa_a \gg 1$, $n_\times \to
  {n}_\times^{\rm eq}$, $J_\times \to {J}_\times^{\rm eq}$, which is, in
general, the incorrect thermodynamic limit if the blackbody functions are
evaluated using data from the beginning of the timestep. To restore
numerical stability, \texttt{THC\_M1} \textit{replaces} $n_\times^{\rm
    eq}$, $J_\times^{\rm eq}$ with the values computed assuming optically
thick equilibrium. In particular, given the total energy density $E$ and
lepton number $N_L$ in a cell at the beginning of the timestep, we solve
for the equilibrium temperature $T^\ast$ and electron fraction $Y_e^\ast$
satisfying
\begin{align}
   & \label{equ:m1_econs} e_{\rm mat}(n_b, T^\ast, Y_e^\ast) + \sum_{\times} J^{\rm eq}_\times(n_b, T^\ast, Y_e^\ast) = E,                    \\
   & \label{equ:m1_ncons} n_b Y_e^\ast +  n^{\rm eq}_{\nu_e}(n_b, T^\ast, Y_e^\ast) - n_{\bar\nu_e}^{\rm eq}(n_b, T^\ast, Y_e^\ast) = N_L\, .
\end{align}
This procedure amounts to assuming that the temperature and electron
fraction at the end of the timestep $T^{(n+1)}, Y_e^{(n+1)}$ can be
approximated as being in thermodynamic equilibrium, subject to
conservation of energy and lepton number, as measured at the beginning of
the timestep $t^{(n)}$. This is only correct at high optical depth, so
\texttt{THC\_M1} interpolates the radiation sources between this
limit and the optically thin limit, as described in detail in
Ref.~\cite{Radice:2021jtw}. This approach is not formally convergent, but has
nevertheless been found to be accurate and robust. It was also
successfully adopted by other codes~\cite[e.g.,][]{Schianchi:2023uky}.

\subsection{Fluid coupling: improved treatment in \athenak}
\label{app:m1athenak}

In \athenak we implement a novel scheme that retains the
efficiency and simplicity of \texttt{THC\_M1}, while correctly solving
for the temperature and electron fraction at the end of the timestep,
$T^{(n+1)}, Y_e^{(n+1)}$, implicitly. The strategy is loosely based on the
method of~\cite{White:2023wxh} for photon radiation transport. In
particular, we solve equations for energy conservation and lepton number
in the fluid frame,
\begin{align}
   & \label{equ:m1_econs_diff} \frac{\mathrm{d}}{\mathrm{d}\tau} \left[ e_{\rm mat} + \sum_{\times} J_\times  \right] = 0\,, \\
   & \label{equ:m1_ncons_diff} \frac{\mathrm{d}}{\mathrm{d}\tau} \left[ n_b Y_e + n_{\nu_e} - n_{\bar\nu_e} \right] = 0\,,
\end{align}
together with Eqs.~\eqref{equ:m1_energy_equil} and
\eqref{equ:m1_number_equil}, as detailed below.

First, we note that $\mathrm{d} \tau = (\alpha/W) \mathrm{d} t$, so one timestep of
the global solver $\Delta t$ corresponds to a $\Delta \tau = (\alpha/W)
  \Delta t$ advance of the equations in the matter comoving frame. A single implicit-Euler update for the radiation energy density of a neutrino flavor is
\begin{equation}
  \frac{J_\times^{(n+1)} - J_\times^{(n)}}{\Delta \tau} = \kappa_{a,\times} [J^{\rm eq}_\times - J_\times^{(n+1)}]\,,
\end{equation}
which can be solved to yield
\begin{equation}
  J_{\times}^{(n+1)} = w^1_\times J^{\rm eq}_{\times} + (1 - w^1_\times) J_\times^{(n)}\,,
\end{equation}
where
\begin{equation}
  w^1_\times = \frac{\kappa_{a,\times} \Delta \tau}{1 + \kappa_{a,\times} \Delta \tau}\,.
\end{equation}
The neutrino number densities at the end of the timestep can be computed in an analogous way. These can be substituted into Eqs.~\eqref{equ:m1_econs_diff} and \eqref{equ:m1_ncons_diff} to obtain
\begin{align}
   & \label{equ:m1_econs_impl} e_{\rm mat}^{(n+1)} + \sum_{\times} w^1_{\times} J^{\rm eq}_\times =  e_{\rm mat}^{(n)} + \sum_{\times} w_{\times}^1 J_{\times}^{(n)}, \\
   & \label{equ:m1_ncons_impl} n_b Y_e^{(n+1)} + w^0_{\nu_e} n^{\rm eq}_{\nu_e} - w^0_{\bar\nu_e} n^{\rm eq}_{\bar\nu_e} =                                    \\
   & \qquad\qquad n_b Y_e^{(n)} + w_{\nu_e}^0 n_{\nu_e}^{(n)} - w_{\bar\nu_e}^0 n_{\bar\nu_e}^{(n)} \nonumber \, .
\end{align}
The quantities on the LHS depend only on the matter temperature and $Y_e$
at the end of the timestep, while all quantities on the RHS are known at
the beginning of the timestep. \athenak employs a $2\times2$
Newton-Raphson solver to solve these equations for $T^{(n+1)}$ and
$Y_e^{(n+1)}$. We remark in passing that these equations are very similar
to Eqs.~\eqref{equ:m1_econs} and
\eqref{equ:m1_ncons}, so codes implementing the
\texttt{THC\_M1} algorithm can be easily modified to implement the
improved algorithm we are proposing here. Once the fluid thermodynamic
state is known at the end of the timestep, we re-evaluate the equilibrium
energy and number densities $J_\times^{\rm eq}$ and $n_\times^{\rm eq}$
and employ them in the implicit solve for the full M1 state vector
$\mathbf{U}$. However, the opacities are not recomputed, since numerical
stability is guaranteed even if the opacities are evaluated at the
beginning of the timestep. Also, note that we do not modify the matter
state vector using the predicted $T$ and $Y_e$; instead, matter is
updated after the M1 implicit solve in such a way as to ensure exact
energy and lepton number conservation.

When solving Eqs.~\eqref{equ:m1_econs_impl} and \eqref{equ:m1_ncons_impl},
rather than evaluating $F_2(\pm\eta_{\nu_e})$ and $F_3(\pm\eta_{\nu_e})$ separately,
each weighted sum is decomposed into a mean and a half-difference:
\begin{equation}
  \bar w^c = \tfrac{1}{2}(w^c_{\nu_e} + w^c_{\bar\nu_e}),
  \qquad
  \delta w^c = \tfrac{1}{2}(w^c_{\nu_e} - w^c_{\bar\nu_e}),
\end{equation}
allowing us to rewrite
\begin{align}
  w_{\nu_e}^0 n_{\nu_e}^{\rm eq} - w_{\bar\nu_e}^0 n_{\bar\nu_e}^{\rm eq}
   & = \bar w^0\,(n_{\nu_e}^{\rm eq} - n_{\bar\nu_e}^{\rm eq}) + \delta w^0\,(n_{\nu_e}^{\rm eq} + n_{\bar\nu_e}^{\rm eq}), \\
  w_{\nu_e}^1 J_{\nu_e}^{\rm eq} + w_{\bar\nu_e}^1 J_{\bar\nu_e}^{\rm eq}
   & = \bar w^1\,(J_{\nu_e}^{\rm eq} + J_{\bar\nu_e}^{\rm eq}) + \delta w^1\,(J_{\nu_e}^{\rm eq} - J_{\bar\nu_e}^{\rm eq}).
\end{align}
The $\bar w^c$ terms multiply exactly the pair combinations that have closed forms,
\begin{align}
   & n_{\nu_e}^{\rm eq} - n_{\bar\nu_e}^{\rm eq} = \frac{\mu_{\nu_e}^{3} + \pi^2 (k_B T)^{2}\,\mu_{\nu_e}}
  {6\pi^2 (\hbar c)^3},                                                     \\
   & J_{\nu_e}^{\rm eq} + J_{\bar\nu_e}^{\rm eq} = \frac{4\pi}{(hc)^3} (k_B T)^{4}
  \Big(\frac{7\pi^4}{60} + \frac{1}{2}\pi^2\eta_{\nu_e}^2 + \frac{1}{4}\eta_{\nu_e}^4\Big), \\
   & J_{\nu_x}^{\rm eq} + J_{\bar\nu_x}^{\rm eq} = \frac{4\pi}{(hc)^3} (k_B T)^{4}\,\frac{7\pi^4}{30},
\end{align}
so those terms are treated analytically, while the terms entering through $\delta w^c$,
\begin{equation}
  S_2 \equiv F_2(\eta)+F_2(-\eta), \qquad
  D_3 \equiv F_3(\eta)-F_3(-\eta),
\end{equation}
are evaluated as one Fermi-Dirac integral at negative argument plus the
exact reflection polynomial, following~\cite{FUKUSHIMA2015708}. Note
that (i) $\delta w^c \equiv 0$ in the trapped limit, so any approximation
in the evaluation of the Fermi functions is suppressed; and (ii) the
Jacobian of the system can be computed analytically, since $F_k' =
kF_{k-1}$ gives $\mathrm{d}S_2/\mathrm{d}\eta = 2[F_1(\eta)-F_1(-\eta)]$
and $\mathrm{d}D_3/\mathrm{d}\eta = 3S_2$ exactly.

\subsection{Nonthermal corrections}
\label{app:m1kirchhoff}

Kirchhoff's law $\eta_\times = \kappa_{a,\times} J_\times^{\rm eq}$ and
$\eta_\times^0 = \kappa_{a,\times}^0 n_\times^{\rm eq}$ is valid for
thermal processes. However, there are two classes of neutrino processes
for which these relations are not valid. The first is concerned with pair
processes ($\nu + \bar\nu \leftrightarrow e^+ + e^-$) and nucleon
bremsstrahlung ($\nu + \bar\nu + N + N \leftrightarrow N +N$). In both
cases, assuming Kirchhoff's law for, e.g., $\nu$'s, implicitly assumes
that the pair neutrino $\bar\nu$ is in thermodynamic equilibrium with
matter. This is not valid at low optical depths, so \athenak disables the
$(T^{(n+1)}, Y_e^{(n+1)})$ predictor in optically thin cells. In
particular, given the proper physical time increment $\Delta\tau =
(\alpha/W)\Delta t$, we compute the effective optical depth of a cell as
\begin{equation}
  \tau_{{\rm eff},\times} = \Delta\tau
  \sqrt{\kappa_{a,\times}\left(\kappa_{a,\times} + \kappa_{s,\times}\right)},
  \quad \times \in \{\nu_e, \bar\nu_e\},
\end{equation}
and activate Kirchhoff's law and the $(T^{(n+1)}, Y_e^{(n+1)})$ predictor only if
\begin{equation}
  \max\!\left(\tau_{{\rm eff},\nu_e},\, \tau_{{\rm eff},\bar\nu_e}\right) > \tau_{\rm trap},
\end{equation}
where $\tau_{\rm trap}$ is set to $1$ by default.

The other class of processes for which Kirchhoff's law does not apply
is inelastic scattering reactions, which \texttt{bns\_nurates}
approximates as absorption/re-emission processes \cite{Chiesa:2024lnu,
Mezzacappa:1993gn}. These processes are always excluded when evaluating
the corrected emissivity at the end of the timestep.  Therefore, the
final emissivities
\begin{align}
  \eta_\times^0 &= \kappa_{a,\times}^0\, n_\times^{\rm eq}\!\left(n_b, T^{(n+1)}, Y_e^{(n+1)}\right), \\
  \eta_\times   &= \kappa_{a,\times}^{\rm th}\, J_\times^{\rm eq}\!\left(n_b, T^{(n+1)}, Y_e^{(n+1)}\right) + \eta_\times^{\rm non\text{-}th},
\end{align}
take in the nonthermal contribution $\eta_\times^{\rm non\text{-}th}$
separately. Note that, because these are neutrino number conserving
processes, the corresponding number rates vanish.

\subsection{Code tests}
\label{app:m1tests}

\subsubsection{Beam around a non-rotating black hole}
We test the correctness of the radiation solver in curved spacetimes with
the gravitational light bending test~\cite{Radice:2021jtw}. For this test,
a beam of radiation is injected close to a non-rotating black hole written
in Kerr-Schild coordinates with mass $M = 1$.
The numerical domain spans $0 \leq x \leq 5\,M$, $0 \leq y \leq 5\,M$ with $\Delta x = \Delta y = 0.025\,M$.
A CFL factor of $0.2$ and the Minerbo closure were chosen for this test.

The beam is injected from the $x = 0$ boundary at $3.25\,M \leq y \leq 3.75\,M$
and directed along the $x$-axis with
\begin{align}
  \label{equ:m1_beam_id}
  E = 1, && F^i = \frac{E}{\alpha} \left( a\, \delta^i_x + \beta^i \right),
\end{align}
where
\begin{align}
  a = \frac{-\beta_x + \sqrt{\beta_x^2 - \beta_k \beta^k + \alpha^2 (1 - \epsilon)}}{\gamma_{xx}},
\end{align}
and where we choose $\epsilon = 0.01$. This ensures that $F_i F^i \simeq (1 - \epsilon) E^2$.

\begin{figure}[t]
  \centering
  \includegraphics[width=\columnwidth]{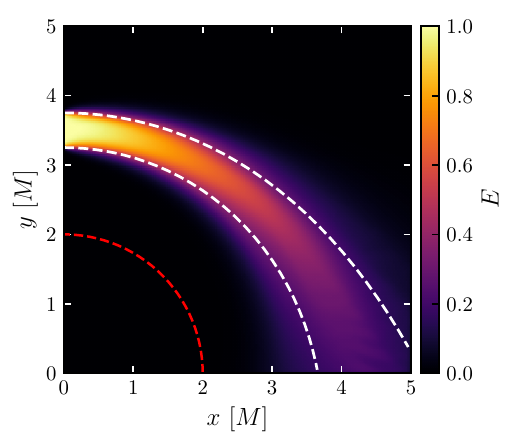}
  \caption{Energy density of a bending beam of radiation around a non-rotating black hole in Kerr-Schild coordinates ($M = 1$). The beam is injected at the $x =0$ boundary over $3.25 M \leq y \leq 3.75 M$. Reference geodesics are indicated with dashed white lines.}
  \label{fig:m1_beam}
\end{figure}

Figure~\ref{fig:m1_beam} shows the steady state energy density at $t = 20\,M$.
As a reference, the geodesic equation is solved at the top and bottom edges
of the beam and the solutions are shown by white dashed lines. The beam correctly
follows the path of the geodesics but also demonstrates some spreading beyond
them. This widening is due to numerical diffusion which decreases with resolution
and is also seen in other M1 codes~\cite{Radice:2021jtw,Schianchi:2023uky,Musolino:2024b}.

\begin{figure*}[t]
  \centering
  \includegraphics[width=\textwidth]{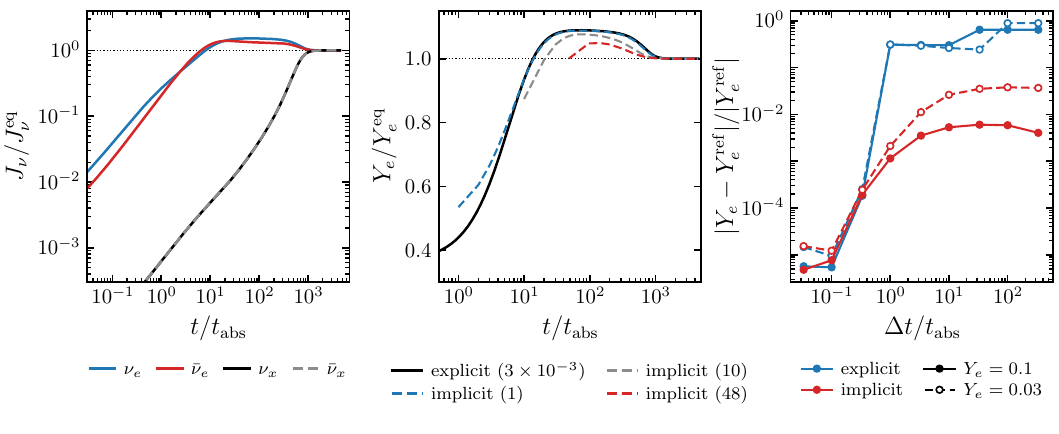}
  \caption{The single-zone equilibration test.
  Left: The four normalized neutrino energy densities with time in units of the $\nu_e$ absorption timescale $t_{\rm abs}$ using an explicit source update.
  Middle: Electron fraction for the explicit and implicit source update with $\Delta t/t_{\rm abs}$ given in brackets. The implicit updates with much larger time stepping reach the same $Y_e$ as the explicit update with $\Delta t/t_{\rm abs} = 3 \times 10^{-3}$.
  Right: Relative error of the electron fraction at $t = 10^3\,t_{\rm abs}$ with respect to the explicit reference for initial $Y_e = \{0.1,0.03\}$. The explicit update fails when $\Delta t \gtrsim t_{\rm abs}$.}
  \label{fig:m1_single_zone}
\end{figure*}

\subsubsection{Single-zone equilibration test}
We test the coupling between matter and neutrinos with the single zone
equilibration test. For this, we consider a uniform fluid at rest in
a flat spacetime, initialized with $\rho = 10^{13}~\mathrm{g\,cm^{-3}}$, $T = 50$~MeV and
$Y_e = 0.1$ using the DD2 EOS~\cite{Banik:2014qja} and with no neutrinos initially.
The boundary conditions are periodic and the evolution is driven by the
source terms alone. The final state is the weak equilibrium
calculated from the EOS table: $T = 42.4$~MeV and $Y_e = 0.278$.

The reference solution is computed using an explicit source update with
a very small timestep $\Delta t = 3 \times 10^{-3}\,t_{\rm abs}$ where
$t_{\rm abs} = 1/\kappa_{a,\nu_e} = 1.7 \times 10^{-9}$~s is the $\nu_e$
absorption timescale. The left panel of Fig.~\ref{fig:m1_single_zone} shows
the energy densities of $\nu_e$, $\bar{\nu}_e$, $\nu_x$ and $\bar{\nu}_x$
normalized with their equilibrium values. The electron neutrinos and
antineutrinos are produced within ${\sim}10t_{\rm abs}$ and overshoot their
equilibrium values while the heavy lepton neutrinos are produced more slowly.
All four species reach the correct equilibrium values after ${\sim}10^3\,t_{\rm abs}$.

The middle panel of Fig.~\ref{fig:m1_single_zone} compares the reference
solution with the implicit update at much larger timesteps $\Delta t = 1$, $10$ and $48~t_{\rm abs}$.
In all three cases, the same final $Y_e$ is reached as in the reference solution
with a relative difference of $ < 3 \times 10^{-5}$.

The right panel of Fig.~\ref{fig:m1_single_zone} plots the relative
error of $Y_e$ at $t = 10^3\,t_{\rm abs}$ with respect to the reference solution for
several values of $\Delta t$ and for initial $Y_e = 0.03$ and $0.1$. For all
cases of the implicit update, the error is below $6\%$ while the explicit
update has an error of less than $1\%$ for $\Delta t \leq 0.3\,t_{\rm abs}$ but fails
to reach the equilibrium solution for $\Delta t \gtrsim t_{\rm abs}$, as expected.
\subsubsection{Performance and scaling}
\label{app:scaling}

For the performance profiling study of \athenak with the M1 neutrino transport module, we refer the reader to Fig.~2 and the corresponding discussion in~\cite{Qiu:2026aop}. We report here the weak and strong parallel performance of a test problem that evolves a single Tolman--Oppenheimer--Volkoff (TOV) star in dynamical spacetime with GRMHD and M1 neutrino transport solvers with four neutrino species. The star is initialized with the DD2 EOS table using a $\beta$-equilibrium slice at $T = 0.1$~MeV. All runs use RK3 time integration, WENOZ reconstruction, and the HLLE Riemann solver. Each run advances $16$ cycles with file output disabled, so the reported numbers reflect the evolution kernels alone.

We measure throughput in zone-cycles per second (ZCPS), defined as the number of cell updates completed per second of wall-clock time. We run the tests on two exascale architectures with distinct GPU vendors and programming models: ALCF Aurora, whose nodes carry $12$ logical devices of Intel Ponte Vecchio GPUs, and NERSC Perlmutter, whose nodes carry $4$ logical devices of NVIDIA A100 GPUs. The \kokkos backend compiles to SYCL on Aurora and to CUDA on Perlmutter, so these tests additionally demonstrate the performance portability of the full NR$+$M1 stack across the two systems.

\begin{figure}[t]
  \centering
  \includegraphics[width=\columnwidth]{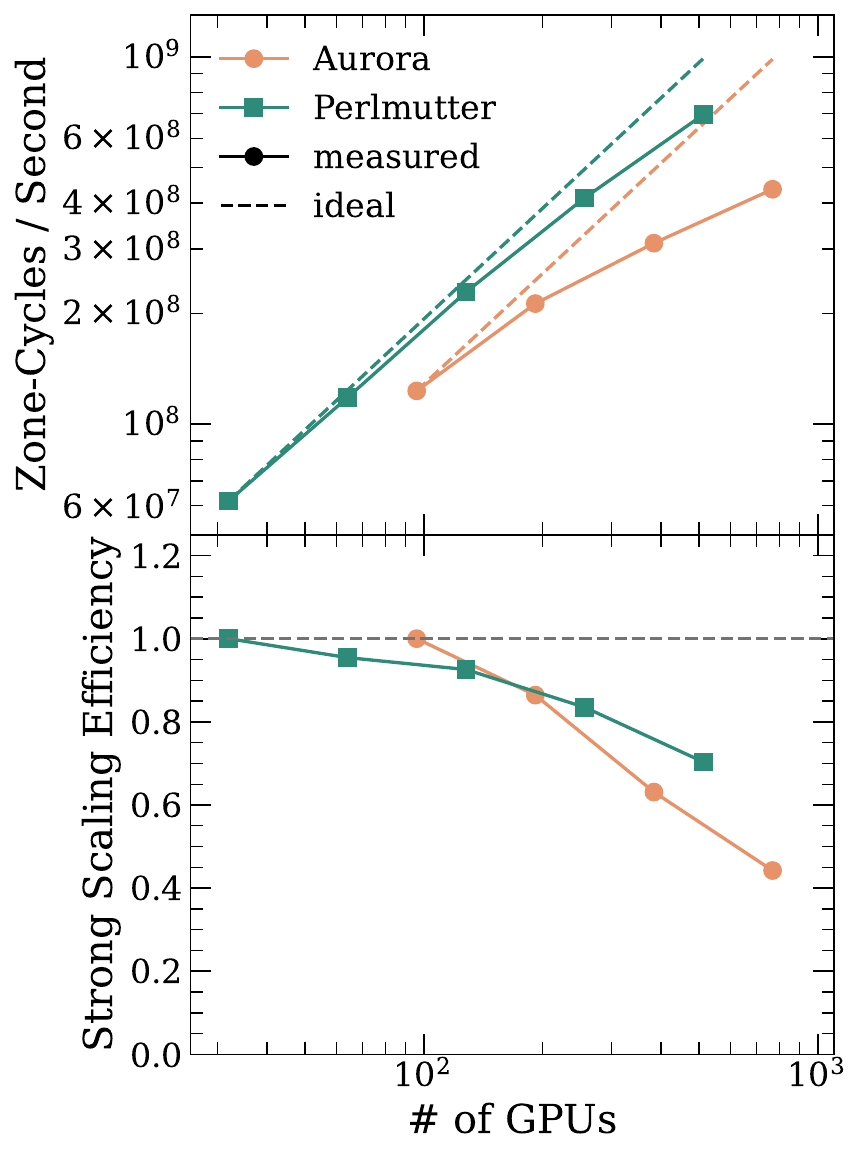}
  \caption{Strong scaling test speeds (upper panel) and efficiencies (lower panel) for evolving a single TOV star with GRMHD and M1 neutrino transport solvers on Aurora (Intel) and Perlmutter (NVIDIA) GPUs. Efficiency is normalized to the $8$-node run ($32$ GPUs for Perlmutter and $96$ GPUs for Aurora).}
  \label{fig:strong_scale}
\end{figure}

In a strong scaling test the problem size is fixed and spread over a growing number of devices. We fix a global size of $3648$ mesh blocks and vary the resource count. Each mesh block has $32^3$ cells. The base grid is $256^3$ over a domain of $[-2048, 2048]\,M_\odot$ in each direction, giving a root spacing of $\Delta x = 16\,M_\odot$. We use eight grid levels in total (seven static refinement levels above the root grid), so that the finest level has $\Delta x = 0.125\,M_\odot \approx 185$~m. The results are shown in Fig.~\ref{fig:strong_scale}. Efficiency is normalized to the $8$-node run ($32$ GPUs for Perlmutter and $96$ GPUs for Aurora, corresponding to $456$ mesh blocks per node on both machines). On Perlmutter, we test from $32$ to $512$ devices. The scaling holds $\geq 92.6\%$ efficiency for up to $128$ GPUs, falling to $70.4\%$ at $512$ GPUs, with a maximum throughput of $6.96\times10^8$~ZCPS. On Aurora, we test from $96$ to $768$ devices. The efficiency is $86.4\%$ at $192$ GPUs and  falls to $63.1\%$ at $384$ GPUs and $44.2\%$ at $768$ GPUs (where the workload drops to $4.75$ mesh blocks per GPU), reaching a maximum throughput of $4.36\times10^8$~ZCPS. As expected for GPUs, which require a relatively heavy per-device workload to stay saturated and hide communication latency, strong scaling degrades once the per-device block count becomes small. At the baseline workload, the measured throughput per logical device is roughly $1.5$--$1.6\times$ higher on Perlmutter than on Aurora, whereas per node Aurora achieves roughly $1.9$--$2.0\times$ higher throughput than Perlmutter ($1.23\times10^8$ vs.\ $6.18\times10^7$~ZCPS at $8$ nodes).

\begin{figure}[t]
  \centering
  \includegraphics[width=\columnwidth]{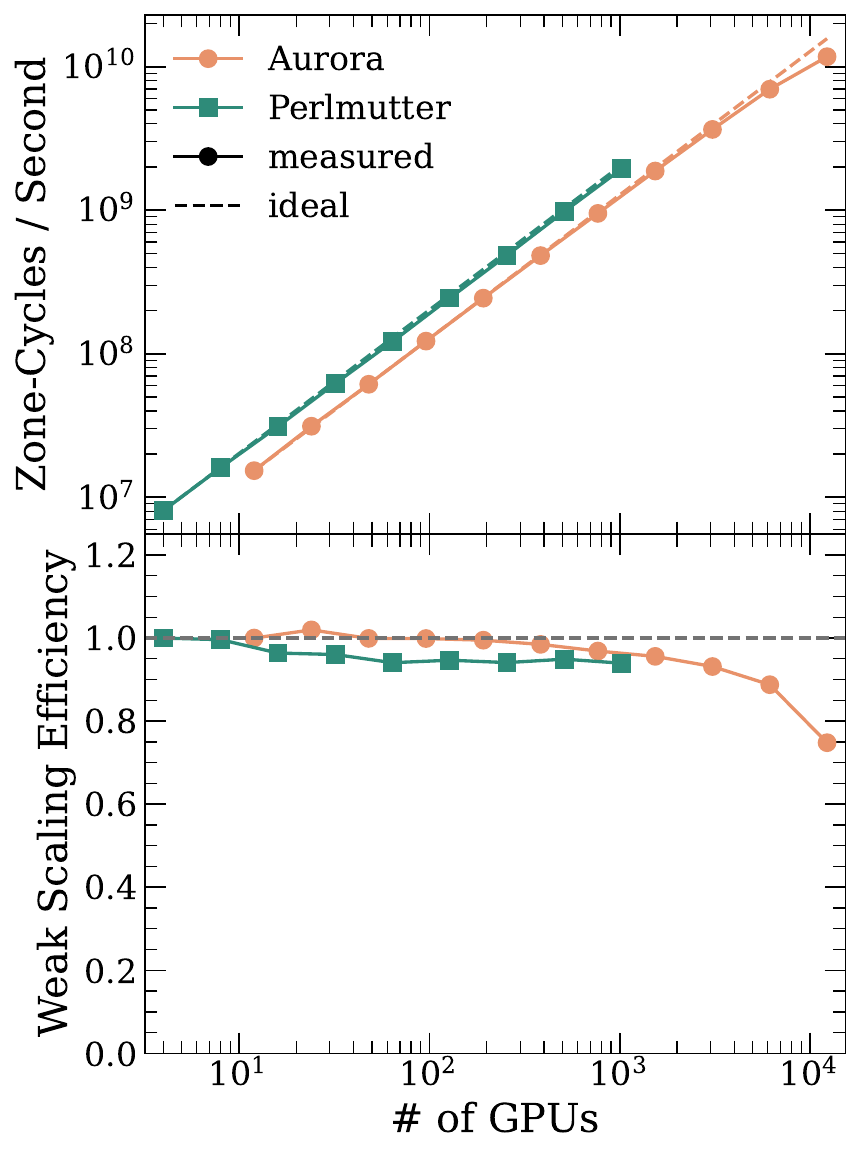}
  \caption{Weak scaling test speeds (upper panel) and efficiencies (lower panel) for evolving a single TOV star with GRMHD and M1 neutrino transport solvers on Aurora (Intel) and Perlmutter (NVIDIA) GPUs. Efficiency is normalized to a single-node run ($4$ GPUs for Perlmutter and $12$ GPUs for Aurora).}
  \label{fig:weak_scale}
\end{figure}

In the weak scaling test we fix the workload per node ($456$ mesh blocks per node) while the node count grows, so that the scaling is measured independently of GPU undersaturation. This corresponds to $114$ blocks per GPU on Perlmutter and $38$ blocks per GPU on Aurora over a domain of $[-2048, 2048]\,M_\odot$ in each direction, doubling the base-grid resolution (halving $\Delta x$) along one dimension every time we double the node count. On Perlmutter, we test from $4$ to $1024$ GPUs, while on Aurora, we test from $12$ to $12{,}288$ GPUs. Figure~\ref{fig:weak_scale} shows that on Perlmutter the code sustains $\geq 93.9\%$ efficiency up to $1024$ GPUs, reaching a speed of $1.94\times10^{9}$~ZCPS. Efficiency is normalized to the single-node case ($4$ GPUs for Perlmutter and $12$ for Aurora, at $8.08\times10^6$ and $1.53\times10^7$~ZCPS, respectively). Aurora retains $\geq 93.1\%$ efficiency up to $3072$ devices, $\geq 88.8\%$ up to $6144$ devices ($6.97\times10^9$~ZCPS), and $74.8\%$ at $12{,}288$ devices, reaching $1.17\times10^{10}$~ZCPS at the largest count. These results demonstrate great weak scaling performance across both GPU architectures and show that our code scales efficiently to exascale workloads such as high-resolution end-to-end BNS and BHNS mergers with GRMHD and M1 neutrino transport.

\end{document}